\documentclass[aps,twocolumn]{revtex4-2}

\usepackage{graphicx}
\usepackage{dcolumn}
\usepackage{bm}
\usepackage{bbm}

\usepackage[utf8]{inputenc}
\usepackage[english]{babel}
\usepackage[T1]{fontenc}
\usepackage{amsmath,amssymb,amsfonts}
\usepackage{mathtools}
\usepackage{amsthm}
\usepackage{comment}
\usepackage{tikz}
\usepackage{lipsum}

\usepackage{xcolor}
\definecolor{blueviolet}{rgb}{0.2, 0.2, 0.6}
\definecolor{webgreen}{rgb}{0,.5,0}
\definecolor{webbrown}{rgb}{.6,0,0}
\usepackage[pdftex,
	bookmarks=false,
	colorlinks=true,
	urlcolor=webbrown, 
	linkcolor=blueviolet, 
	citecolor=webgreen,
	pdfstartpage=1,
	pdfstartview={FitH},
	bookmarksopen=false
	]{hyperref}

\usepackage{orcidlink}
\usepackage{physics}
\usepackage{makecell}
\usepackage{booktabs}
\usepackage{siunitx}
\usepackage{multirow}
\usepackage[ruled]{algorithm2e}

\newtheorem{theorem}{Theorem}
\newtheorem{proposition}{Proposition}

\newtheorem{corollary}{Corollary}

\newcommand{\vct}[1]{\bm{#1}} 
\newcommand{\mtx}[1]{\bm{#1}}
\newcommand{\transp}{\mathrm{T}}
\newcommand{\id}{\mathbb{I}}

\SetCommentSty{annotfont}
\SetKwComment{tcp}{$\triangleright$\ }{}

\begin{document}

\preprint{APS/123-QED}

\title{Efficient Classical Simulation of Quantum Kernels Based on Instantaneous Quantum Polynomial Embeddings}

\author{Sebastian Egginger\,\orcidlink{0009-0003-3831-2253}$^{1}$}
\email{sebastian.egginger@jku.at}
\author{Alexander Mandl\,\orcidlink{0000-0003-4502-6119}$^{1,2}$}
\author{Richard Kueng\,\orcidlink{0000-0002-8291-648X}$^{1}$}
\author{Johannes Kofler\,\orcidlink{0009-0008-8676-7128}$^{1}$}

\affiliation{$^1$Department for Quantum Information and Computation at Kepler (QUICK), Johannes Kepler University Linz, Linz, Austria}
\affiliation{$^2$Software Competence Center Hagenberg GmbH, Hagenberg, Austria}
\date{December 2026}

\begin{abstract}
Instantaneous Quantum Polynomial (IQP) circuits are a prominent family of quantum circuits which are conjectured to be hard to simulate classically. As such, they form essential building blocks in the quest for quantum advantage. In quantum machine learning, IQP embeddings are widely used to encode classical data into $n$-qubit circuits and quantum states. In this work, we exploit the specific product form present in parametrized IQP embeddings, which makes them more structured than general IQP circuits. For quantum kernel methods based on these embeddings, we derive a provably efficient classical simulation protocol via Fourier-based Linear Combination of Unitaries. We subsequently use importance sampling to further improve resource requirements and complement these theoretical results with empirical evaluations of IQP kernel functions for up to 300 qubits. While our findings do put into question the widespread use of structured IQP embeddings (in their current form) in quantum machine learning, they do not threaten the classical hardness of general IQP circuits. 
\end{abstract}

\maketitle

\section{Introduction} 

The intersection between quantum computing and machine learning is a burgeoning research topic that has received widespread attention over the past years. 
Quantum Machine Learning (QML) strives to use quantum techniques in order to better learn functions from data. 
Quantum Kernel Methods (QKMs) are a core pillar of this endeavor that build upon inner products in high-dimensional feature spaces. And this conceptually aligns very well with (squared) overlaps of high-dimensional quantum state vectors. The connection between classical data points and $n$-qubit state vector embeddings is established by a suitably chosen parametrized unitary (and a designated initial state). Such quantum feature maps are called embeddings or encodings.

Since their inception in 2019~\cite{Havlicek2019, Schuld2019}, QKMs have received a lot of attention from the scientific community~\cite{Schuld2021_book, Cerezo2022}. This led to several pivotal insights, including existence proofs of (and conditions for) quantum learning advantages~\cite{Huang2021, kubler2021, Liu2021}, and to experiments on current Quantum Processing Units (QPUs)~\cite{Peters_2021, Glick2024}. Conversely, challenges such as exponential concentration~\cite{Thanasilp2024, Agliardi2025} or generalization issues~\cite{Jerbi2023, Canatar_2023} are also comparatively well understood by now.

Many of these results are fueled by the fact that QKMs are analytically quite tractable. This is both a blessing and a curse. On the positive side, analytical tractability has been vital for our current understanding of QKMs. However, on the negative side, analytical tractability also bears the risk of dequantization~\cite{Tang2022}, i.e.\ the discovery of a classical algorithm that also computes a target quantum kernel function efficiently. For example, standard amplitude embedding, basis embedding, or simple rotation embedding trivially simplify to classical functions that are efficient to compute~\cite{Huang2021, Schuld2019, Schuld2021_book}.

Other, more sophisticated data embeddings have been specifically developed to protect against this risk of dequantization. The most prominent example already comes from~\cite{Havlicek2019} and was later named the IQP embedding~\cite{pennylaneIQP} (or $ZZ$ Feature Map~\cite{qiskitZZ}).
General IQP circuits are highly structured, but can still be equipped with rigorous hardness assertions from computational complexity, especially in post-selection and sampling tasks~\cite{Shepherd2009, Bremner2010, Hangleiter2023, Giulio2026}. Motivated by these hardness assertions, IQP embeddings adopt this overall structure, but tailor it to the task of data embedding.
Over the past few years, IQP embeddings have seen widespread use in quantum machine learning, in large part due to their conjectured hardness. The following references are exemplary of more than a hundred publications overall:~\cite{Huang2021, Corcoles2022, Kyriienko_2022, Shaydulin_2022, Canatar_2023, Slattery_2023, Ballarin2023, bowles2024, tanner2026, repetto2026}.

In this work, we disprove the conjectured hardness of IQP embeddings by providing an efficient classical simulation algorithm that is based on a technique called \emph{Fourier-based Linear Combination of Unitaries (LCU)}~\cite{vazquez2026}. This technique is not new, as the same principles underlie the Hubbard-Stratonovich transformation~\cite{Stratonovich1957, Hubbard1959}, which has also become a tool outside of many-body physics~\cite{chowdhury2017, Taheridehkordi2023}.
Recently, Ref.~\cite{vazquez2026} has also used this mechanism in quantum computing to reduce connectivity and handle constraints.

\begin{figure*}
    \centering
    \includegraphics[width=\linewidth]{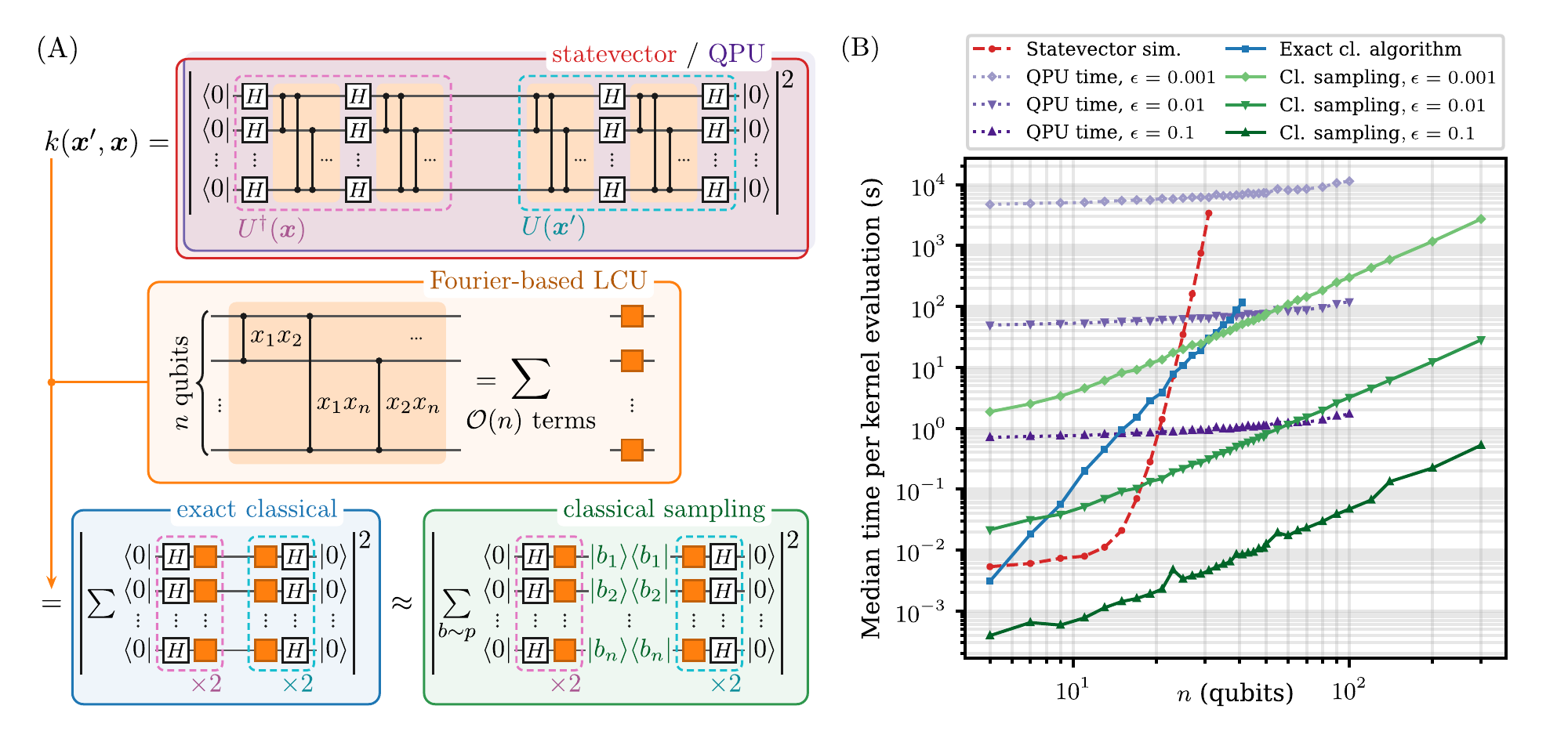}
    \caption{\textbf{Fourier-based LCU simulation of IQP-based kernel methods: illustration and empirical performance.} \newline
    \textbf{(A)} \emph{Caricature of main idea:} \emph{(Top)} 2-layer IQP embedding circuit with $n$ qubits for a quantum kernel function $k(\vct{x}',\vct{x})$. \emph{(Center)} Fourier-based LCU representation of an entangling IQP layer as a sum of $\mathcal{O}(n)$ single-qubit gate layers.
    \emph{(Bottom)} Resulting reformulation of the original circuit as a sum of $\mathrm{poly}(n)$ circuits that don't feature any entanglement (blue box), as well as an importance sampling approximation of the full sum (green box).  
 \textbf{(B)} \emph{Numerical studies of median runtime versus number of qubits $n$}. For each $n$, we created $20$ random data point pairs $(\vct{x}',\vct{x})$ with uniformly random features (entries) selected from $\left\{0,1,\ldots,10\right\}$. The original circuit was exactly simulated in time $\mathcal{O}(n^2 2^n)$ using statevectors.
Moreover, we executed the circuits on a QPU to measure their execution time and extrapolate the time required to $\epsilon$-approximate the kernel for $\epsilon\in\{0.1,0.01,0.001\}$ (the QPU data is timing-only; noise in the deep circuits makes their outputs too unreliable). For the same accuracies, we also evaluated the empirical runtime of our classical sampling algorithm for up to $n=300$ qubits. These plots are in agreement with our theoretical prediction of $\mathcal{O}(n^2/\epsilon^2)$. Finally, we also implemented our exact classical algorithm, which runs deterministically (i.e.\ without any statistical inaccuracies) in $\mathcal{O}(n^5)$.}
    \label{fig: 1}
\end{figure*}

We show that a Fourier-based LCU allows for rewriting the entangling layers in IQP embeddings as a linear combination of (polynomially many) single-qubit gate layers. Since these don't feature entanglement, an efficient classical simulation algorithm readily follows. We present a caricature of this approach in Figure~\ref{fig: 1}~(A). For bounded features, the deterministic classical simulation requires a total of $\mathcal{O}(n^5)$ operations (assuming discrete data) to exactly compute a 2-layer IQP kernel function.
Allowing for additive precision up to $\epsilon$, importance sampling can further reduce this resource count to $\mathcal{O}(n^3/\epsilon^3)$ for continuous data, or even $\mathcal{O}(n^2/\epsilon^2)$ for discrete data. This is comparable to the cost of estimating such kernel functions on a quantum device, which requires $\mathcal{O}(n)$ circuit depth and $\mathcal{O}(1/\epsilon^2)$ repetitions to sufficiently suppress shot noise. We complement these theoretical performance estimations with numerical studies involving up to 300 qubits. Figure~\ref{fig: 1} (B) summarizes our findings and highlights that Fourier-based LCU simulation for IQP kernels also performs well in practice. Moreover, our approach is not limited to this particular embedding, and we will highlight further embeddings that can be dequantized in Section~\ref{sec: further embeddings}. In our discussion, we further address other areas of quantum computing where conjectured hardness assertions should be revisited. 

We emphasize that our classical simulation method hinges on a particular product structure in the coupling terms of IQP embeddings.
So this structural constraint paired with our analysis may separate classes of general IQP circuits in terms of sampling hardness.

\section{Results}

We will build up to our dequantization by explaining how the Fourier-based LCU method can transform the entangling layer in the IQP embedding. This enables our primary objective, namely dequantizing QKMs for the IQP embedding. Promoting the method and bridging it from another field to the broader quantum computing community, like~\cite{vazquez2026} did, is a secondary purpose of this section.

\subsection{Core Mechanic -- Fourier-based LCU}
The classically challenging part of the IQP embedding is a layer of two-qubit $ZZ$ rotations. The dequantization works for common variations, but is easiest seen when, following~\cite{Huang2021}, we write the $ZZ$ interaction part of the IQP embedding as
\begin{align}
    L(\vct{x}\!\cdot\!\vct{Z})=\mathrm{e}^{\mathrm{i}\sum_{i,j}x_ix_jZ_iZ_j}=\mathrm{e}^{\mathrm{i}(\vct{x}\cdot\vct{Z})^2}. \label{eq:U_ZZ}
\end{align}
Here, $x_i$ are the components of the $n$-dimensional data point vector $\vct{x}$, and $Z_i$ denotes the Pauli $Z$ matrix acting on qubit $i$. In the exponent, we used the short-hand notation $\sum_{i,j}x_ix_{j}Z_iZ_{j}=(\sum_{i}x_iZ_i)^2= (\vct{x}\cdot\vct{Z})^2$. Note that Eq.~\eqref{eq:U_ZZ} rewrites the entangling layer as a simple function of an entirely separable expression $\sum_i x_i Z_i$, which can be compactly written as the inner product of the data point $\vct{x}$ and a vector $\vct{Z}$ whose elements are $Z_i$.
This reformulation is possible only because the matrix of coupling coefficients for each $Z_i Z_j$ has an (outer) product structure:\ $w_{ij}=x_i x_j$. This property of IQP embeddings is key to dequantization and distinguishes these circuits from a general IQP circuit, which features a general coupling matrix $\sum_{i,j=1}^n w_{ij}Z_i Z_j$ without product structure, i.e.\ $w_{ij} \ne x_i x_j$, and is therefore not affected by our dequantization.

As we show below, the fact that Eq.~\eqref{eq:U_ZZ} rewrites the entangling layer as $\exp\!\big( \mathrm{i}(\vct{x}\cdot\vct{Z})^2 \big)$ makes it ideal for dequantization via Fourier-based LCU. But the underlying idea is much more general and only requires rewriting the quantum circuit as a function of a separable circuit argument, e.g.\ $\left( \vct{x} \cdot \vct{Z}\right)$. In Appendix~\ref{app: generalization}, we show that such a function may take multiple inner products as arguments, and these inner products are not restricted to the Pauli $Z$ matrix as the generator.

In addition to this product structure, Fourier-based LCU requires one more condition. All features $x_i$ of the data points $\vct{x}$ must lie on a grid $x_i=\delta\, d_i$, with integer $d_i$. Continuous features must be rounded to the grid. We will later show that choosing $\delta$ such that the rounding error is as small as shot noise on a quantum computer, the approach remains efficient. For now, a consequence of this grid is that the eigenvalues $\vct{x} \cdot \vct{s}$ can take only $\mathcal{O}(n)$ values instead of $2^n$, enabling the following result.

\begin{theorem}[Fourier-based LCU for IQP embeddings]\label{thm: FB LCU main text}
Consider a parametrized $n$-qubit layer of the form $L(\vct{x} \cdot \vct{Z})$. Suppose also that each data vector $\vct{x} \in \mathbb{R}^n$ has entries $x_i=\delta d_i$ on a grid $\delta \mathbb{Z}$ with fineness $\delta >0$. Then,
\begin{equation*}
L(\vct{x} \cdot \vct{Z})=\frac{1}{M+1}\sum_{m=0}^M c_m \mathrm{e}^{\frac{\mathrm{i}\pi m}{\delta(M+1)}\, \vct{x} \cdot \vct{Z}} \quad \text{with}\quad M = \frac{\| \vct{x} \|_{\ell_1}}{\delta},
\end{equation*}
 and coefficients $c_m = \sum_{g=0}^M L( \delta (M\!-\!2g))\, \mathrm{e}^{-\frac{\mathrm{i}\pi m (M-2g)}{M+1}}$.
\end{theorem}

\begin{proof}[Proof sketch]
By construction, $L(\vct{x} \cdot \mtx{Z})$ is diagonal in the spin basis $|\vct{s} \rangle $ with $\vct{s} \in \left\{ \pm 1\right\}^n$:\ 
$L(\vct{x}  \cdot  \vct{Z})=\sum_{\vct{s}} L(\vct{x} \cdot \vct{s}) | \vct{s} \rangle \! \langle \vct{s}|$.
Notice that the function $L$ defined on matrices can also take scalar ($1\times 1$ matrices) arguments.
Now, fix any $\vct{s} \in \left\{ \pm 1\right\}^n$ and suggestively rewrite the associated eigenvalue as
$L(\vct{x} \cdot \vct{s}) = \sum_a L(a)\, \mathbbm{1}\{a=\vct{x} \cdot \vct{s}\},$
where $\mathbbm{1}\{ \cdot \}$ is the indicator function and the summation ranges over all possible values $\vct{x} \cdot \vct{s}=\sum_{i=1}^n s_i x_i$ can assume. Importantly, this range of possible values is much smaller than one might expect. The grid assumption $x_i \in \delta \mathbb{Z}$ ensures that $\vct{x} \cdot \vct{s}$ can only take on values in the set $\left\{\delta(M\!-\!2g)|\, g=0,\ldots,M\right\}$ with $M=\| \vct{x} \|_{\ell_1}/\delta$. The argument now follows from rewriting the indicator function as an inner product relation of mutually orthogonal Fourier vectors (`plane waves') with periodicity $(M+1)$: 
$\mathbbm{1} \{ a = \vct{x} \cdot \vct{s} \}=\frac{1}{M+1} \sum_{m=0}^M \mathrm{e}^{-\mathrm{i} \frac{\pi m}{\delta(M+1)}a} \mathrm{e}^{+\mathrm{i} \frac{\pi m}{\delta(M+1)} (\vct{x} \cdot \vct{s})}$. Rearranging the two sums now produces the advertised display for the coefficients associated with basis vector $|\vct{s} \rangle$. But since this relation holds for any $\vct{s}$, we can readily extend it to all $2^n$ coefficients simultaneously and linearity ensures equality on the full circuit level.
\end{proof}

Appendix~\ref{app: proof of thm 1} provides the proof details, and Figure~\ref{fig: 1}~(A) visualizes this decomposition. For the IQP embedding, we would use the structure we explained earlier:\ $L(a)=\mathrm{e}^{\mathrm{i}a^2}$. 

We remark that this embedding is closely connected to collective spin interactions, in particular one-axis twisting (OAT) \cite{Kitagawa1993} and the M{\o}lmer--S{\o}rensen (MS) interaction \cite{Molmer1999,Sorensen1999}. The OAT interaction is described by the collective Hamiltonian $\hat H_{\mathrm{OAT}} = \chi J_z^2$, with $\chi$ the interaction strength and $J_z=\frac{\hbar}{2}\sum Z_i$ the collective angular momentum operator along the $z$-axis. This generates an all-to-all $ZZ$ coupling.
Similarly, the MS interaction, widely employed in trapped-ion quantum computing, is described by an effective Hamiltonian of the form $\hat H_{\mathrm{MS}} = \chi J_x^2$ with $J_x=\frac{\hbar}{2}\sum X_i$ the collective spin along the $x$-axis, generating an all-to-all $XX$ coupling, which is locally equivalent to the $ZZ$ interaction up to single-qubit basis rotations. These connections establish a direct link between IQP-based quantum feature maps and experimentally relevant entangling interactions used for generating multipartite entanglement and spin-squeezed states \cite{Pezze2018}.

\subsection{Quantum Kernel Methods and an Exact, Classical Algorithm}\label{sec: QKM+exact}
Before we can connect this insight to QKMs and the IQP embedding, we first need to briefly introduce them. (Quantum) kernel methods are essentially a way of elevating classical ML models, such as support vector machines, by combining them with a kernel matrix. This matrix contains similarity measures $k(\vct{x}',\vct{x})$ between each pair of data points. This measure is called a kernel function and is usually interpreted as an overlap of high-dimensional states.

In QKMs, this interpretation becomes the recipe, which in practice means the following. We encode data points $\vct{x}$ into a parametrized quantum circuit $U(\vct{x})$. If we apply this circuit to a fixed initial state, say $|\mathbf{0}\rangle \coloneqq |0\rangle^{\otimes n}$, we get data-dependent pure states $|\phi (\vct{x}) \rangle=U(\vct{x})|\mathbf{0} \rangle$. Importantly, the squared overlap $k (\vct{x}',\vct{x})=\left| \langle \phi (\vct{x})| \phi (\vct{x}') \rangle \right|^2$ between two such states forms a valid kernel function. 
Access to a quantum computer enables us to approximate such kernel functions. Popular approaches either involve a (destructive) SWAP test to compute the fidelity between $|\phi (\vct{x})\rangle$ and $|\phi (\vct{x}') \rangle$, or estimating the probability of obtaining only zeroes when performing a computational basis measurement on the modified quantum state $U^\dagger (\vct{x}) U(\vct{x}') |\mathbf{0} \rangle.$

When sophisticated, entangling circuits are used as part of $U(\vct{x})$, the perspective is that such feature maps may not be efficiently realized classically.
As we introduced, a famous example of this conjectured hardness is the IQP embedding. There, the hardness is based on a diagonal operator $U_Z(\vct{x})$, for which there are multiple variations among which we chose 
\begin{align}\label{eq:diagonal_operators}
    U_Z(\vct{x}) = \mathrm{e}^{\mathrm{i}\,\left(\sum_{i=1}^nx_iZ_i+\sum_{i,j = 1}^nx_ix_jZ_iZ_j\right)} = \mathrm{e}^{\mathrm{i}\,\left(\vct{x}\cdot\vct{Z}+(\vct{x}\cdot\vct{Z})^2\right)}
\end{align}
from~\cite{Huang2021} and discuss related embeddings at a later point. The canonical way of the IQP embedding alternates twice between layers of Hadamard gates $H^{\otimes n}$ and $U_Z(\vct{x})$, which results in
\begin{align}
    k(\vct{x}',\vct{x}) &= \big|\!\bra{+}^{\otimes n}U_Z(\vct{x})^\dagger H^{\otimes n}U_Z(\vct{x})^\dagger\nonumber\\
    &\ \ \ \times U_Z(\vct{x}')H^{\otimes n}U_Z(\vct{x}')\ket{+}^{\otimes n}\!\big|^2. \label{eq: 2layersgeneral}
\end{align}

Assuming discrete features, we can use Fourier-based LCU, or more concretely,  we insert Theorem~\ref{thm: FB LCU main text} into this expression and derive the following theorem about complexity, showing that this kernel function can indeed also be calculated efficiently classically. We further give a detailed version of this theorem, including the construction as Theorem~\ref{thm: exact discrete app} in Appendix~\ref{app: efficient discrete}.

\begin{theorem}[Classical Complexity]~\label{thm: exact discrete main}
    Suppose that each data vector $\vct{x} \in \mathbb{R}^n$ has entries $x_i=\delta d_i$ on a grid $\delta \mathbb{Z}$ with fineness $\delta >0$ and extent $|d_i|\leq D$.
    Then, between any two such data points $\vct{x}$ and $\vct{x}'$, a quantum kernel function based on the standard 2-layer IQP embedding, Eq.~\eqref{eq: 2layersgeneral}, can be computed exactly with $\mathcal{O}(n^5D^4)$ operations on a classical computer.
\end{theorem}
\begin{proof}
    Starting from Eq.~\eqref{eq: 2layersgeneral}, we use Theorem~\ref{thm: FB LCU main text} in each $U_Z(\vct{x}) = \mathrm{e}^{\mathrm{i}\vct{x}\cdot\vct{Z}}\mathrm{e}^{\mathrm{i}(\vct{x}\cdot\vct{Z})^2}=\mathrm{e}^{\mathrm{i}\vct{x}\cdot\vct{Z}}\tfrac{1}{M+1}\sum_{m=0}^M c_m \mathrm{e}^{\frac{\mathrm{i}\pi m}{\delta(M+1)}\, \vct{x} \cdot \vct{Z}}$.
    The resulting structure completely factorizes over the different qubits, leaving mainly four nested sums with $(M+1)^2(M'+1)^2\leq (nD+1)^4$ summands ($M=\|\vct{d}\|_{\ell_1}$). In each, the product over $n$ single-qubit expectation values must be evaluated, leading to a total order of $\mathcal{O}(n^5D^4)$. Each replacement comes with coefficients $c_{m}$, which can be precomputed in time $\mathcal{O}(n^2D^2)$ and memory $\mathcal{O}(nD)$.
\end{proof}
With that, we have provided an efficient classical algorithm that computes the same kernel function as a quantum computer using the IQP embedding and infinitely many shots. We also note that this nested-sum structure indicates that the evaluation can be easily parallelized.

\subsection{Rounding Errors and Shot Noise}\label{sec: errors}
\subsubsection{Exact Approach for Rounded Features}\label{sec: exact cont}
Theorem~\ref{thm: exact discrete main} is only exact for discrete features.
So when applying it to continuous features, we need to round them to finite precision $x_i\approx\tilde x_i=\delta d_i$, using the same precision $\delta$ for each data point. By doing so, we fulfill the conditions $\delta>0$, $d_i\in\mathbb{Z}$ in Theorem~\ref{thm: exact discrete main} again. The number of possible rounded values further depends on $x_{\max}=\max(\|\vct{ x}\|_{\ell_{\infty}},\|\vct{ x}'\|_{\ell_{\infty}})$.
Accordingly, we approximate the continuous features using integers up to $D=\delta^{-1}x_{\max}$.

In Appendix~\ref{app: efficient cont} we propagate the maximal rounding error $|\tilde x_i- x_i|\leq \delta/2$ to a bound on the error of the kernel function $|\tilde k(\vct{x}',\vct{x})-k(\vct{x}',\vct{x})|\leq\epsilon=8\, n^2\delta x_{\max}$. This allows us to express the following:
\begin{corollary}\label{cor: exact cont}
    Suppose that each data vector $\vct{x} \in \mathbb{R}^n$ has entries $|x_i|\leq x_{\max}$.
    Then, between any two such data points $\vct{x}$ and $\vct{x}'$, a quantum kernel function based on the standard 2-layer IQP embedding, Eq.~\eqref{eq: 2layersgeneral}, can be computed on a classical computer up to additive error $\epsilon$ with $\mathcal{O}(n^{13}\epsilon^{-4}x_{\max}^8)$ operations.
\end{corollary}
\begin{proof}
    The main part of the proof can be found in Appendix~\ref{app: efficient cont}, where we show that for a maximal error $\epsilon$ in the kernel function, the real features need to be rounded to a precision $\delta=\frac{ \epsilon}{8\,n^2 x_{\max}}$. This precision increases the number of possible values $D=\delta^{-1}x_{\max}=\frac{8\,n^2 x_{\max}^2}{\epsilon}$, which lets us state the final complexity based on Theorem~\ref{thm: exact discrete main}.
\end{proof}

\subsubsection{Shot Noise on a Quantum Computer}\label{sec: shot noise quantum}

When considering quantum realizations of kernel functions, it is important to keep in mind that quantum computers don't provide direct access to the kernel function $k(\vct{x}',\vct{x})$. Instead, each round provides us with a Bernoulli random variable: $\hat{k}=1$ if all $n$ qubit readouts produce $0$ and $\hat{k}=0$ otherwise. Born's rule then ensures $\mathbb{E} [ \hat{k} ] = \left|\langle \phi (\vct{x})| \phi (\vct{x}') \rangle \right|^2= k(\vct{x}',\vct{x})$, which we will occasionally abbreviate with $k(\vct{x}',\vct{x})=k$ for compact notation. We can approximate this expectation by forming the empirical average of $T$ independent runs: $\hat{k}_{(T)} = (1/T) \sum_{t=1}^T \hat{k}_t$, where each $\hat{k}_t$ is an iid realization of $\hat{k}$. Concentration inequalities for sums of random variables then allow us to quantify convergence of $\hat{k}_{(T)}$ to $\mathbb{E} [\hat{k}]=k(\vct{x}',\vct{x})$ as a function of the sample size $T$. Here is a prominent example that quantifies convergence in terms of the variance $\sigma^2= \mathrm{Var} [ \hat{k}]=\mathbb{E} [ ( \hat{k}-\mathbb{E}[\hat{k}])^2]$ and an upper bound $B \geq |\hat{k}-k|$ on the largest deviation from the mean.

\begin{proposition}[Bernstein's inequality] \label{prop:bernstein-main-text}
Consider an empirical average $\hat{X}_{(T)}=(1/T)\sum_{t=1}^T \hat{X}_t$ of iid random variables $\hat{X}_t \overset{iid}{\sim} X$ with variance $\sigma^2 = \mathrm{Var}\left[X\right]$ and $|X- \mathbb{E}[X]| \leq B$ almost surely. Then, for $\epsilon >0$
(accuracy) and $\eta \in (0,1)$ (confidence),
\begin{equation*}
T \geq \left( \frac{2 \sigma^2}{\epsilon^2}+\frac{2B}{3\epsilon}\right) \log \left( \frac{2}{\eta}\right) \ \ \text{ensures} \ \ \big| \hat{X}_{(T)}-\mathbb{E} [X]\big| \leq \epsilon
\end{equation*}
with probability (at least) $1-\eta$.
\end{proposition}

This is a suggestive reformulation of the standard Bernstein inequality, see Appendix~\ref{app: bernstein}, in terms of sample complexity. 

For the quantum kernel approximation, we have $|\hat{k}-k| \leq 1=B$ and $\sigma^2 = k\left(1-k\right)$ (again compacting $k(\vct{x}',\vct{x})=k$). Inserting this into Proposition~\ref{prop:bernstein-main-text} implies that
$T \geq \big( \frac{2k(1-k)}{\epsilon^2}+\frac{2}{3 \epsilon}\big) \log \left(2/\eta\right)$
quantum circuit evaluations suffice to ensure an $\epsilon$-approximation of the quantum kernel $k(\vct{x}',\vct{x})$ with probability (at least) $1-\eta$.
Each IQP embedding circuit prepares the state $U^\dagger(\vct{x}) U(\vct{x}')|\vct{0}\rangle$ and measures it in the computational basis.
This requires executing $2n(n-1)$ two-qubit $ZZ$-rotations, which can be arranged in at most $4n$ layers (assuming all-to-all connectivity).
For example, using a round-robin tournament schedule: For odd $n$, add a dummy. Then, in round $r=2,...,n$, do the pairs $(1,r)$ and all $(i,j)$ such that $i+j=2r\text{ mod } n-1$.

It also requires $4$ layers of single-qubit $Z$-rotations and $4$ layers of Hadamard gates, as indicated in Figure~\ref{fig: 1}~(A). 
This yields a total of $4(n+2)$ gate layers. 
When put together, circuit depth and sample complexity yield an overall complexity of
\begin{equation}
8(n+2)\left( \frac{k(1-k)}{\epsilon^2}+\frac{1}{3 \epsilon}\right) \log \left(\frac{2}{\eta}\right)=\mathcal{O} (n/\epsilon^2)
\label{eq:quantum-scaling}
\end{equation}
to $\epsilon$-approximate a single kernel entry $k=k(\vct{x}',\vct{x})$ with probability (at least) $1-\eta$.

\subsubsection{Existing classical sampling strategy for 1-layer IQP embeddings}\label{sec: shot noise classical}

The quantum scaling in Eq.~\eqref{eq:quantum-scaling}, proportional to $1/\epsilon^2$, is an intrinsic feature of estimating kernel functions on a quantum computer via repeated measurements.
In stark contrast, the classical dequantization of IQP kernel evaluations presented above is exact up to machine precision. This contrast motivates the question whether better classical simulation algorithms become possible if we allow for classical sampling strategies instead.
For single-layer IQP embeddings, this is known to be possible. Note that we can rewrite
\begin{align}
k=&
\left| \langle \phi (\vct{x})|\phi(\vct{x}')\rangle \right|^2 =\big|\!\bra{\mathbf{0}}H^{\otimes n}U_Z(\vct{x})^\dagger U_Z(\vct{x}')H^{\otimes n}\ket{\mathbf{0}}\!\big|^2 \nonumber\\
    &=\Bigg|\frac{1}{2^n}\sum_{\vct{s}\in\{-1,1\}^n}\mathrm{e}^{\mathrm{i}\,\left(\vct{x}'\cdot\vct{s}+(\vct{x}'\cdot\vct{s})^2-\vct{x}\cdot\vct{s}-(\vct{x}\cdot\vct{s})^2\right)}\Bigg|^2, \label{eq: real imag}
\end{align}
which looks like the modulus squared of a uniform average of $2^n$ phases. We can now approximate this expression by uniformly subsampling $T \ll 2^n$ sign vectors 
$\hat{\vct{s}}_t \overset{\textit{iid}}{\sim} \mathrm{Unif}\left\{ \pm 1 \right\}^n$ and forming the empirical average of their associated phases:
\begin{equation*}
\hat{o}_{(T)}=\frac{1}{T}\sum_{t=1}^T
\mathrm{e}^{\mathrm{i}\,\left(\vct{x}'\cdot\hat{\vct{s}}_t+(\vct{x}'\cdot\hat{\vct{s}}_t)^2-\vct{x}\cdot\hat{\vct{s}}_t-(\vct{x}\cdot\hat{\vct{s}}_t)^2\right)}
\end{equation*}
This is now a sum of independent complex-valued random variables that converges to its expectation value $\mathbb{E} [\hat{o}_{(T)}]=\langle \phi (\vct{x})|\phi (\vct{x}')\rangle$ in the limit $T \to \infty$.
We can determine the sample complexity $T$ required to ensure $\left| \hat{o}_{(T)} - \langle \phi (\vct{x})|\phi (\vct{x}')\rangle\right|\leq \epsilon$ by applying real-valued concentration inequalities, like Proposition~\ref{prop:bernstein-main-text}, to both the real part and the imaginary part of this expression and forming a union bound over both branches. This produces a variant of Proposition~\ref{prop:bernstein-main-text} with slightly worse constants that is also valid for empirical averages of complex-valued random variables. 
What is important here is to note that if the empirical average and the expectation value are close, then their moduli squared must be as well. This readily follows from the following argument that is valid for any pair of complex numbers obeying $|a|,|b| \leq 1$: $| | a |^2 - |b|^2 |=\left( |a| + | b| \right) \left| | a | - |b | \right|\leq 2\left| a - b \right|$.
Applied to $a = \hat{o}_{(T)}$ and $b= \langle \phi (\vct{x})| \phi (\vct{x}') \rangle$ this ensures that
$\epsilon/2$-closeness of the (complex-valued) empirical average implies $\epsilon$-closeness of their squared moduli.
The following sample complexity assertion arises from optimizing this guiding intuition with respect to accuracy. 

\begin{corollary}\label{cor:squared-modulus-convergence}
Consider an empirical average $\hat{C}_{(T)}=(1/T)\sum_{t=1}^T \hat{C}_t$ of iid complex-valued random variables $\hat{C}_t \overset{iid}{\sim} C$ with variance $\sigma^2$ and a priori bound $\big|C-\mathbb{E}[C]\big| \leq B$ almost surely. Then, for $\epsilon,\,\eta>0$ setting
$
T \geq
\big(\frac{16\sigma^2}{\epsilon^{2}}(|\mathbb{E}[C]|^2+\epsilon)+\frac{2^{5/2}B}{3\epsilon}\sqrt{|\mathbb{E}[C]|^2+\epsilon}\big)\log\big(\frac{4}{\eta}\big)$
ensures $\big| | \hat{C}_{(T)}|^2 - |\mathbb{E}[C]|^2 \big| \leq \epsilon$
with probability (at least) $1-\eta$.
\end{corollary}
In our case, $\mathbb{E}[C]=\langle \phi (\vct{x})| \phi (\vct{x}') \rangle$ is the overlap, so $\big|\mathbb{E}[C]\big|^2= k$ becomes the kernel function and $\big| \hat{C}_{(T)}\big|^2= \hat k_{(T)}$ its estimate.
We refer to Appendix~\ref{app: proof cor} for a rigorous proof. This modified concentration inequality is designed to handle convergence
for classically sampling phases in Eq.~\eqref{eq: real imag} to get a good approximation of the squared modulus of the total sum. We can use $B=2$ and $\sigma^2= (1-k)$ to make this bound more explicit (see Appendix~\ref{app: one naive} for a quick derivation). Also, the cost of computing a single random phase involves computing $4$ (squared) inner products in $\mathbb{R}^n$. Combining this evaluation complexity with the sample complexity bound from Corollary~\ref{cor:squared-modulus-convergence} produces a total classical complexity of
\begin{equation}
64n \left( \frac{(1-k)(k+\epsilon)}{\epsilon^2}+\frac{ \sqrt{k+\epsilon}}{2^{1/2}3\epsilon}\right) \log \left( \frac{4}{\eta}\right)
\end{equation}
for $\epsilon$-approximating a single-layer IQP kernel entry $k(\vct{x}',\vct{x})$.
This reproduces the quantum complexity in Eq.~\eqref{eq:quantum-scaling} up to a multiplicative constant of (about) $8$.

So no fancy technique is required to classically approximate single-layer IQP kernels: uniform subsampling of an exponentially large sum of frequencies is enough.
We emphasize that this observation is not new, see e.g.~\cite{Havlicek2019, recioarmengol2026, nest2010, tekeli2026}.

For two layers, the situation changes. Interferences arise that render the resulting average of complex amplitudes chaotic. In Appendix~\ref{app: two naive} we support this, showing how the na\"{i}ve approach that worked for a single layer fails for two. The reason is, in essence, that the resulting averages include terms with magnitudes approaching $2^n$, which then propagates to the size of $B$ and $\sigma^2$. 
Hence, two layers were conjectured to be hard to approximate classically~\cite{Havlicek2019}. This contributed to the development of this embedding as a standard in QKMs. Using Fourier-based LCU, we have already provided an efficient classical approach also for two layers. In the following, we improve on this classical approach by using randomization (importance sampling) to reduce the polynomial degrees of $n$ and $D$ (or $x_{\max}$).

\subsection{Efficient Classical Approach}

We now have the statistics required for our importance sampling approach. We also need the ability to obtain amplitudes $\langle \vct{b}| \phi (\vct{x})\rangle$ of encoded states and, in turn, trace out subsystems and project onto bits. This later enables efficient importance sampling, which is done bit by bit. First, we turn to projected kernel functions, an alternative to the fidelity kernel function, which we dequantize too. In the process, these amplitudes, traces, and projections are introduced.

\subsubsection{Projected Kernel Functions}\label{sec: projected}

Projected kernel functions work with reduced states of the encoded data points. They were originally introduced~\cite{Huang2021} as
\begin{align}
    k(\vct{x}',\vct{x}) = \mathrm{e}^{-\gamma\sum_{i=1}^n\|\rho_i(\vct{x})-\rho_i(\vct{x}')\|_F^2},\label{eq: projected}
\end{align}
where $\rho_i(\vct{x})$ is the 1-particle reduced density matrix, obtained by tracing over all qubits except the $i$-th one.
To evaluate these reduced states, we first need to look at the encoded state $\ket{\phi(\vct{x})}\rightarrow\rho(\vct{x})=\ket{\phi(\vct{x})}\!\bra{\phi(\vct{x})}$, where we again use Theorem~\ref{thm: FB LCU main text} to rewrite the $U_Z(\vct{x})$ next to $\ket{+}^{\otimes n}$
\begin{align}\label{eq:phix_def}
    \ket{\phi(\vct{x})} &= U_Z(\vct{x})H^{\otimes n}U_Z(\vct{x})\ket{+}^{\otimes n}\\
    &= \tfrac{1}{M+1}\sum_{m=0}^Mc_{m}U_Z(\vct{x})\bigotimes_{i=1}^nH\mathrm{e}^{\mathrm{i}\left(\frac{\pi m}{\delta(M+1)}+1\right)x_i Z_i}\ket{+}.\nonumber
\end{align}
The remaining $U_Z(\vct{x})$ just becomes a phase when we project onto a basis state
\begin{align}
    \braket{\vct{b}}{\phi(\vct{x})} = \mathrm{e}^{\mathrm{i}\,\left(\vct{x}\cdot\vct{s}+(\vct{x}\cdot\vct{s})^2\right)}\tfrac{1}{M+1}\sum_{m=0}^Mc_{m}\prod_{i=1}^nA_{im}(b_i). \label{eq: overlap}
\end{align}
Here, we used $\vct{s}=\vct{1}-2\vct{b}$ ($Z\ket{b}=s\ket{b}$) as well as
\begin{align}\label{eq:A_imdef}
    A_{im}(b_i)&\coloneqq\bra{b_i}H\mathrm{e}^{\mathrm{i}\left(\frac{\pi m}{\delta(M+1)}+1\right)x_i Z_i}\ket{+}\nonumber\\
    &=\begin{cases}
        \cos\!\big(\big(\tfrac{\pi m}{\delta(M+1)}+1\big)x_i\big) &\text{ if }b_i=0\\
        \mathrm{i}\sin\!\big(\big(\tfrac{\pi m}{\delta(M+1)}+1\big)x_i\big) &\text{ if }b_i=1.
    \end{cases}
\end{align}

Knowing the overlap $\braket{\vct{b}}{\phi(\vct{x})}$ is the backbone for evaluating multiple things. For every qubit, we have 3 options: 1.\ Tracing it out: $\sum_{b_i}\bra{b_i}\rho\ket{b_i}$.
2.\ Keeping it: $\sum_{b_i,b_{i}'}\bra{b_i}\rho\ket{b_{i}'}\,\ket{b_i}\bra{b_{i}'}$. 3.\ Projecting it: $\bra{b_i}\rho\ket{b_i}$. Using these tools, we can state
\begin{proposition}\label{prop: projected}
    Suppose that each data vector $\vct{x} \in \mathbb{R}^n$ has entries $x_i=\delta d_i$ on a grid $\delta \mathbb{Z}$ with fineness $\delta >0$ and extent $|d_i|\leq D$. Then, between any two such data points $\vct{x}$ and $\vct{x}'$, a projected quantum kernel function based on the standard 2-layer IQP embedding (Eq.~\eqref{eq: projected}) can be computed exactly with $\mathcal{O}(n^4D^2)$ operations on a classical computer.
\end{proposition}
In Appendix~\ref{app: efficient proj}, we lay out the exact steps for this computation and prove this complexity. The essential aspect is that in the computation of the entries of $\rho_i(\vct{x})$, the phase $\mathrm{e}^{\mathrm{i}\,\left(\vct{x}\cdot\vct{s}+(\vct{x}\cdot\vct{s})^2\right)}$ cancels or the exponent becomes a linear function, so we can again write a product over the qubits, reducing $2^n$ to $2n$ iterations.
We note that the runtime of this algorithm is polynomial in $n$ and the values of the input features, as expressed in the extent $D$.
Like Theorem~\ref{thm: exact discrete main}, this dequantization is exact and does not yet use randomization. But it gave us the tools to do so next.

\subsubsection{Classical (Importance) Sampling Algorithm for 2-Layer IQP Embeddings}\label{sec:classical_sampling}

The classical 1-layer approximation strategy (Section~\ref{sec: shot noise classical}) was an example of a uniformly randomized algorithm: we choose samples uniformly at random and form their empirical average to approximate a (potentially complicated) target value to ever-increasing accuracy. Many quantum information processing approaches follow this mindset, prominent examples are randomized compiling~\cite{Wallman2016} and randomized measurements~\cite{Huang2020, paini2019, morris2020, Elben2023}. But uniform sampling approaches also have stringent limitations: they quickly become inefficient if the relevant information is concentrated on a (very) small subset of all possible instances. In this case, uniformly random samples are extremely unlikely to hit these important instances by mere chance and the sample complexity grows accordingly (see Appendix~\ref{app: sampling modes} for an example). Importance sampling bypasses this issue by choosing samples not uniformly at random, but according to a modified probability distribution that assigns higher probabilities to important entries. In quantum computing, QDRIFT~\cite{Campbell2019, chen2021} is a prominent example. 
We now present an importance-sampling variant that builds on the deterministic algorithm from Section~\ref{sec: QKM+exact}. This variant significantly reduces the classical complexity.

We start by inserting a resolution of the identity $\mathbb{I} = \sum_{\vct{b}}|\vct{b}\rangle \! \langle \vct{b}|$ (via the $n$-qubit computational basis) into the kernel definition:
\begin{align}
\left| \langle \phi (\vct{x})| \phi (\vct{x}') \rangle \right|^2 = \Bigg| \sum_{\vct{b}\in \left\{0,1\right\}^n}p(\vct{b}) \frac{1}{p(\vct{b})} \langle \phi (\vct{x})|\vct{b}\rangle \! \langle \vct{b}| \phi (\vct{x}')\rangle \Bigg|^2,
\label{eq:importance-sampling}
\end{align}
where we have already suggestively rewritten $1$ as $p(\vct{b})/p(\vct{b})$ for a probability distribution $p(\vct{b})$ over all $2^n$ computational basis states.
Note that we have already discussed how to efficiently compute each $\langle \vct{b}|\phi (\vct{x}') \rangle$ and $\langle \phi (\vct{x})| \vct{b}\rangle$ (see Eq.~\eqref{eq: overlap}).

The remaining question now is which probability distribution $p(\vct{b})$ to use? An obvious first idea is the uniform distribution $p(\vct{b})=1/2^n$ for every $\vct{b}$. This choice does, however, also yield $1/p(\vct{b})=2^n$ which amplifies the size of each sample exponentially -- with dire consequences for statistical convergence (variance and a priori bound become exponentially large in the worst case). 
This is exactly the main issue with uniform sampling strategies, and it can be completely bypassed by switching to an importance sampling distribution. Concretely, we choose each $\vct{b}$ with probability
\begin{equation}
p(\vct{b})=\frac{1}{2}\left(\left| \langle \phi (\vct{x}')|\vct{b}\rangle \right|^2 + \left| \langle \vct{b}| \phi (\vct{x}) \rangle \right|^2 \right).
\label{eq:importance-sampling-distribution}
\end{equation}
Clearly, each such probability is non-negative and normalization of the states $|\phi (\vct{x})\rangle$ and $|\phi (\vct{x}') \rangle$ ensures that all these probabilities add up to one. Crucially, this importance sampling distribution assigns a higher probability to basis states where one of the two states involved or both have large amplitudes. An immediate consequence of this effect is that each re-normalized sample stays bounded. Indeed, the AM-GM inequality ensures $|\langle \phi (\vct{x})|\vct{b}\rangle \! \langle \vct{b}| \phi (\vct{x}')\rangle| \leq p(\vct{b})$ such that all contributions in Eq.~\eqref{eq:importance-sampling} remain bounded by 1 (in modulus). This in turn ensures that the overall modulus of these random variables can be bounded by $B=2$ and their variance by $\sigma^2=1-k$ (see Appendix~\ref{app: efficient sampling} for a detailed derivation). In turn, the empirical importance sample average, i.e.\ the estimated overlap $\hat{o}_{(T)} = (1/T) \sum_{t=1}^T  \frac{1}{p(\hat{\vct{b}}_t)}\langle \phi (\vct{x})|\hat{\vct{b}}_t \rangle \! \langle \hat{\vct{b}}_t| \phi (\vct{x}')\rangle$, where each $\hat{\vct{b}}_t$ is independently sampled from Eq.~\eqref{eq:importance-sampling-distribution}, rapidly converges to its expectation value $\langle \phi (\vct{x})| \phi (\vct{x}') \rangle$. Instantiating Corollary~\ref{cor:squared-modulus-convergence} for the case at hand yields the following sample complexity bound:
\begin{align}
T \geq \left( \frac{16(1-k)(k+\epsilon)}{\epsilon^2}+\frac{2^{7/2}\sqrt{k+\epsilon}}{3 \epsilon}\right) \log \left( \frac{4}{\eta}\right)
\end{align}
suffices to ensure that the estimated overlap $\hat{o}_{(T)}$ obeys $\big| | \hat{o}_{(T)}|^2 - k \big| \leq \epsilon$ with probability (at least) $1-\eta$. With the sample complexity resolved, the only remaining question is how expensive it is to classically draw and evaluate a single sample.
To answer it, we outline the rationale here and refer to Appendix~\ref{app: efficient sampling} for the details:
\begin{enumerate}
    \item Flip a fair coin and either go with $\tilde p(\vct{b})=\left| \langle \vct{b}| \phi (\vct{x}) \rangle \right|^2$ or $\tilde p(\vct{b})=\left| \langle \vct{b}| \phi (\vct{x}') \rangle \right|^2$.
    \item Aim for bit-by-bit sampling using the chain rule $\tilde p(\vct{b}) = \tilde p(b_1)\, \tilde p(b_2|b_1) \dots \tilde p(b_n|b_{1},\dots b_{n-1})$.
    \item Decompose conditional probabilities $\tilde p(b_l|b_1,\dots b_{l-1})=\tilde p(b_1,\dots b_{l-1}, b_l)/\tilde p(b_1,\dots b_{l-1})$.
    \item Get $\tilde p(b_1,\dots b_l)=\bra{b_1,\dots b_l}\Tr_{i>l}[\rho(\vct{x})]\ket{b_1,\dots b_l}$ using the projections and partial traces introduced in Section~\ref{sec: projected}. As in our exact algorithm, the efficiency arises from factorization over qubits.
    \item Optimize this computation via dynamic programming (find a recursive structure, precompute parts, and speed up each step by looking them up).
\end{enumerate}
This efficient classical approach to handle $\tilde p(\vct{b})=\left| \langle \vct{b}| \phi (\vct{x}) \rangle \right|^2$ allows us to draw a bit string $\hat{\vct{b}}_t$ with $\mathcal{O}(n^2D)$ operations. Subsequent computation of the corresponding sample is conceptually simpler. The overlaps $\langle \phi (\vct{x})|\hat{\vct{b}}_t \rangle \langle \hat{\vct{b}}_t| \phi (\vct{x}')\rangle$ readily follow from Eq.~\eqref{eq: overlap} and together also yield $1/p(\hat{\vct{b}}_t)$.
However, in Appendix~\ref{app: efficient sampling}, we also sketch how to perform this step more cheaply by reusing cached values from the sampling step. Thus, evaluating the sample is $\mathcal{O}(n^2D)$ too, which, multiplied by the number of samples $T$, yields the total complexity to obtain $\hat{k}_{(T)}\coloneqq| \hat{o}_{(T)}|^2$.

\begin{proposition}\label{prop: sample discrete}
    Suppose that each data vector $\vct{x} \in \mathbb{R}^n$ has entries $x_i=\delta d_i$ on a grid $\delta \mathbb{Z}$ with fineness $\delta >0$ and extent $|d_i|\leq D$. Then, between any two such data points $\vct{x}$ and $\vct{x}'$, any $\epsilon>0$ and any $\eta\in(0,1)$, a fidelity quantum kernel function based on the standard 2-layer IQP embedding, Eq.~\eqref{eq: 2layersgeneral}, can be estimated with $\mathcal{O}\big(n^2D\big(\frac{k(1-k)}{\epsilon^2}+\frac{1-k+\sqrt{k+\epsilon}}{\epsilon}\big)\log\frac{1}{\eta}\big)$  classical operations.~With probability (at least) $1-\eta$, this approximation obeys $|\hat{k}_{(T)}-k|\leq \epsilon$.
\end{proposition}

As in the deterministic approach, we need additional considerations for continuous features. Those must again be rounded whenever we want to use Theorem~\ref{thm: FB LCU main text}, which introduces errors. Recall that we only need to do this twice (instead of four times in the exact approach), because two of the entangling layers act on the newly introduced $\ket{\vct{b}}\!\bra{\vct{b}}$ and become a phase (referring back to Eq.~\eqref{eq: overlap}). We choose the grid resolution $\delta$ fine enough that the rounding error is bounded by $\epsilon/2$. Similarly, we set the sampling error to $\epsilon/2$ (increasing $T$) so the two errors add up to at most $\epsilon$. In Appendix~\ref{app: efficient sampling} we derive what this implies for the classical complexity. 

Rounding increases the cost from $\mathcal{O}(n^2/\epsilon^2)$ (keeping all other variables fixed) to $\mathcal{O}(n^3/\epsilon^3)$. Recall that the polynomial degree in $n$ had to increase from $5$ to $13$ when rounding in our deterministic approach (Theorem~\ref{thm: exact discrete main} and Corollary~\ref{cor: exact cont}). So, with randomization, we only have to increase the power of $n$ by $1$ instead of $8$ to account for rounding. 
The reason for this is twofold. First, we only round and transform two of the entangling layers instead of all four. Second, the rounded outer layers act on the outer states (uniform superposition), e.g., $\tilde U_Z(\vct{x})\ket{+}^{\otimes n}$, allowing us to take the difference between the rounded and ideal state $\|\big(\tilde U_Z(\vct{x})- U_Z(\vct{x})\big)\ket{+}^{\otimes n}\|_{\ell_2}^2$. Previously, in the exact approach (Eq.~\eqref{eq: 2layersgeneral}), the inner $U_Z(\vct{x})$ was acting on parametrized states, which is not as straightforward. So instead, we looked at the Schatten-$\infty$ norm $\|\tilde U_Z(\vct{x})- U_Z(\vct{x})\|_{\infty}$. Conceptually, this is the maximal difference across all states, rather than a fixed $\ket{+}^{\otimes n}$.
We formalize the exact complexity for continuous features in the following result.
\begin{corollary}\label{cor: sample cont}
    Suppose that each data vector $\vct{x} \in \mathbb{R}^n$ has entries $|x_i|\leq x_{\max}$. Then, between any two such data points $\vct{x}$ and $\vct{x}'$, any $\epsilon>0$ and any $\eta\in(0,1)$, a fidelity quantum kernel function $k$ based on the standard 2-layer IQP embedding, Eq.~\eqref{eq: 2layersgeneral}, can be estimated with $\mathcal{O}\big(n^3x_{\max}^2\big(\frac{k(1-k)}{\epsilon^3}+\frac{1-k+\sqrt{k+\epsilon/2}}{\epsilon^2}\big)\log\frac{1}{\eta}\big)$ classical operations. With probability (at least) $1-\eta$, this approximation obeys $|\hat{k}_{(T)}-k|\leq \epsilon$.
\end{corollary}
For a proof, we refer to Appendix~\ref{app: efficient sampling}. Table~\ref{tab: complexity} summarizes all complexities we have discussed and derived in this work. 
\begin{table}[h]
\caption{\textbf{Summary of Required Operations.}\newline For the QPU, we only accounted for shot noise, i.e.\ the additive error exceeds $\epsilon$ only with probability $\eta$. Here, we give the number of gates for the IQP embedding on such hardware, which is quadratic in the number of qubits $n$, but can be arranged in a linear number of layers. For both the QPU and an exponentially costly statevector simulation thereof, the operations do not distinguish between discrete (scaled integer features up to $D$) and continuous data (real features up to $x_{\max}$). This distinction matters for our dequantization, where we propose a deterministic (exact) approach and an importance sampling version.
}
\label{tab: complexity}
\centering
\small
\setlength{\aboverulesep}{0pt}
\setlength{\belowrulesep}{0pt}
\renewcommand{\arraystretch}{1.3}
\begin{tabular}{@{}l|c|c@{}}
\toprule
 & Discrete & Continuous \\
\midrule
QPU & \multicolumn{2}{c}{$\mathcal{O}(n^2\epsilon^{-2}\log(1/\eta))$} \\
Statevector sim. & \multicolumn{2}{c}{$\mathcal{O}(n^2 2^n)$} \\
\midrule
Deterministic & $\mathcal{O}(n^5D^4)$ & $\mathcal{O}(n^{13}x_{\max}^8\epsilon^{-4})$ \\
Sampling & $\mathcal{O}(n^2D\epsilon^{-2}\log(1/\eta))$ & $\mathcal{O}(n^3x_{\max}^2\epsilon^{-3}\log(1/\eta))$ \\
\bottomrule
\end{tabular}
\end{table}

\subsection{Further Dequantized Embeddings}\label{sec: further embeddings}
Now that we have thoroughly introduced classical approaches for the version of IQP embedding we chose, we discuss variations and additional embeddings that can be dequantized.

\textit{Pairing.} In practice, going over $i\!<\!j$ instead of all $i,j$ is more commonly adopted~\cite{qiskitZZ, pennylaneIQP}. However, that is only a minor change in our algorithms due to $\sum_{i<j = 1}^nx_ix_jZ_iZ_j=\frac{1}{2}(\vct{x}\!\cdot\!\vct{Z})^2-\frac{1}{2}\sum_{i = 1}^nx_i^2\,\id$, which pulls through to each $c_m$, where we may even ignore the $\mathrm{e}^{-\mathrm{i}\frac{1}{2}\sum_{i = 1}^nx_i^2}$ since it is only a global phase. So this variation is an example of the more general type of adaptations below.

\textit{Variations of $L(\vct{x}\cdot\vct{Z})$.}
In the exact approach, the fact that we come from $L(\vct{x}\cdot\vct{Z})=\mathrm{e}^{\mathrm{i}(\vct{x}\cdot\vct{Z})^2}$ only enters the computation of the Fourier coefficients $c_m$. So to address a variation like $U_Z(\vct{x}) = \mathrm{e}^{\mathrm{i}\,\sum_{i,j,k = 1}^nx_ix_jx_kZ_iZ_jZ_k}= \mathrm{e}^{\mathrm{i}(\vct{x}\cdot\vct{Z})^3}$, we would only need to use a cubic function inside $L$ when computing $c_m$. Likewise, any other variation that is expressible as $L(\vct{x}\cdot\vct{Z})$ can be converted using Theorem~\ref{thm: FB LCU main text}.

\textit{Preprocessing.} The initial Ref.~\cite{Havlicek2019} used $U_Z(\vct{x}) = \mathrm{e}^{\mathrm{i}\,\left(\sum_{i=1}^nx_iZ_i+\sum_{i<j = 1}^n(\pi-x_i)(\pi-x_j)Z_iZ_j\right)}$ due to $x_j\in(0,2\pi]$. Taking also the variation $i\!<\!j$ into account, this fits our formulation when we subtract $\pi$ from each feature value for the two-qubit layers. So this is an example of altering the data before evaluating a kernel function, which can affect the runtime of our algorithms but not their applicability.

\textit{Number of Layers.} We focused on the embedding with $2$ layers, which is the standard in \textit{Qiskit}~\cite{qiskitZZ, javadiabhari2024} and the most broadly used version. \textit{PennyLane}~\cite{pennylaneIQP,bergholm2022} defaults to $1$, but both allow setting any number of layers. Our exact approach straightforwardly extends to any number of layers $N_L$. Replacing each of the $2N_L$ many $U_Z$ terms still yields a product structure, but with additional nested sums. This increases the runtime to $\mathcal{O}(n^{2N_L+1}D^{2N_L})$, remaining polynomial in $n$ for a fixed $N_L$. How our sampling approach extends to $N_L>2$ is left for future work, but we are confident that, as for $N_L=2$, the complexity can be significantly reduced.

\textit{Generators.}
Previously, we discussed the MS interaction, whose main distinction from the IQP entangling layer is the exchange of Pauli $Z$ for $X$. Using $Z=HXH$, we can address this by inserting two layers of Hadamard gates (which do not affect the resulting product structure) and still use Theorem~\ref{thm: FB LCU main text}. Another standard feature map in \textit{Qiskit}, the \textit{Pauli expansion circuit}, when using only a single Pauli, follows suit~\cite{qiskitPauli}. For additional variations of the generators, we refer to Appendix~\ref{app: generalization}, which generalizes Theorem~\ref{thm: FB LCU main text}.

\subsection{Numerics}

This work proposes two approaches for evaluating IQP embedding kernel functions: the exact approach (Theorem~\ref{thm: exact discrete main}) and the sampling algorithm (Proposition~\ref{prop: sample discrete}).
As opposed to simple statevector simulations of the quantum circuits, both of these approaches have runtimes polynomial in $n$ and $D$.
To highlight this fact and to further examine the scaling behavior of these algorithms based on the number of qubits $n$, and on the error bound $\epsilon$, we perform numerical evaluations of their runtime and accuracy on synthetic data and on existing datasets.
The details of our prototypical implementations are provided in Appendix~\ref{app:numerics} and the code is available online~\cite{Repo}.

\subsubsection{Runtime and Errors}

Figure~\ref{fig: 1}~(B) shows the wall-clock time needed for classical simulation of the kernel function for the 2-layer IQP embedding (Eq.~\eqref{eq: 2layersgeneral}) both using existing methods and the two novel approaches in this work. For this study, qubit numbers up to $n=300$ were considered. We use $20$ sample pairs $\vct{x}, \vct{x'}$ containing integer features drawn uniformly at random from $x_i \in [0,10]$, and we plot the median time per kernel evaluation for these pairs.

As expected, the standard statevector simulation exhibits exponential runtime in $n$.
Furthermore, the plot shows that, although both have polynomial runtime in $n$, the exact algorithm takes $\mathcal{O}(n^5)$ steps while the sampling-based algorithm only requires $\mathcal{O}(n^2)$ steps.
Lastly, for the sampling algorithm (green), the number of required samples is chosen according to Proposition~\ref{prop: sample discrete} for the kernel value of highest variance $k=1/2$ for $95\%$ confidence ($\eta = 0.05$).
While the per-sample time stays relatively small, the quadratic dependence on the error target $\epsilon$ affects the overall runtime considerably.
This can be seen in the plot for the smallest error target $\epsilon=0.001$.
However, a quantum algorithm for the computation of the kernel function exhibits the same $1/\epsilon^2$-scaling in accuracy (see Table~\ref{tab: complexity}).

To highlight this, we estimate the time needed to evaluate the kernel function on a quantum device.
We first obtain the on-machine time required to execute the quantum circuit in Eq.~\eqref{eq: 2layersgeneral} for $1024$ shots and extrapolate the total runtime of the kernel evaluation for the number of shots required according to Proposition~\ref{prop:bernstein-main-text} with $\eta=0.05$.
The plot shows an offset and linear circuit depth of the IQP circuits. 
However, since it only shows the time required on the QPU, it omits the (quadratic) classical preprocessing that is required to construct the circuits.
This overhead would in practice be noticeable for larger $n$.

\begin{figure}
    \centering
    \includegraphics[width=1\linewidth]{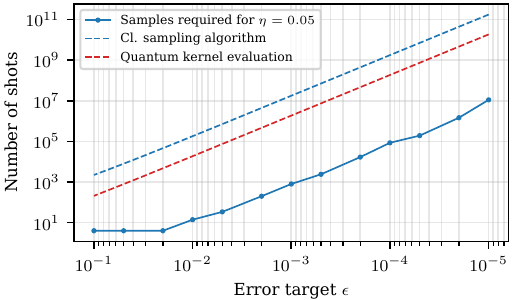}
    \caption{
    \textbf{Theoretical sample complexity versus empirical performance.}
    \newline
    For $200$ randomly sampled pairs of integer vectors with $n=20$, the markers indicate the number of shots after which $|\hat{k}_{(T)} - k| < \epsilon$ for $95\%$ of pairs.
    The dashed lines show the predicted thresholds for $95\%$ confidence based on the shot noise on a quantum computer (red, Section ~\ref{sec: shot noise quantum}) and for the classical stochastic algorithm (blue, Proposition~\ref{prop: sample discrete}), which both scale with $\frac{1}{\epsilon^2}$.}
    \label{fig:shots_required}
\end{figure}
In addition to the efficiency of the classical sampling algorithm, we also evaluate its accuracy.
Figure~\ref{fig:shots_required} compares the number of samples that are required to estimate the kernel function within a given error target $\epsilon$ with $95\%$ probability.
The two dashed lines show the bounds presented for sampling from a quantum computer (red) and for sampling using the classical sampling algorithm (blue). 
Furthermore, we experimentally evaluate the latter bound for the test cases containing random integer features described above. 
The blue markers indicate the number of samples required for the kernel function to be within error $\epsilon$ in $95\%$ of the evaluated input pairs.
Since the theoretical bound is a worst-case guarantee, the experimentally evaluated number was consistently lower in this test.

\subsubsection{Dataset Evaluations}

\begin{table}
\caption{\textbf{Comparison table for different datasets.}\newline
From each dataset, we chose $200$ random pairs of data points. We show the number of qubits $n$ used, the number of shots $T$, a shot-based simulation error of the quantum circuit, the error of our classical sampling algorithm, as well as the runtime per kernel evaluation.
}
\label{tab:comparison}
\begingroup
\renewcommand{\arraystretch}{1.8}
\begin{tabular}{l|c|c|c|S[table-format=1.3]|S[table-format=1.3]|S[table-format=3.1]}
\toprule
\makecell[l]{Dataset} & \makecell{Ref.} & \makecell{$n$}
  & \multicolumn{1}{c|}{\makecell{$T$}}
  & \multicolumn{1}{c}{\makecell{Sim.\\Error\\$\times 10^{-3}$}}
  & \multicolumn{1}{|c|}{\makecell{Our\\Error\\$\times 10^{-3}$}}
  & \multicolumn{1}{c}{\makecell{Run-\\time\\(ms)}} \\
\hline
MNIST& \cite{bowles2024}& 20 & 1024 & 0.147 & 0.202 & 25.2 \\
\makecell[l]{Hidden manifold} & \cite{bowles2024} & 20 & 1024 & 2.402 & 1.632 & 8.0 \\
Two curves & \cite{bowles2024} & 20 & 1024 & 3.892 & 3.741 & 6.7 \\ 
\makecell[l]{Linearly\\separable} & \cite{bowles2024} & 20 & 1024 & 2.928 & 1.800 & 7.4 \\
\makecell[l]{Fashion MNIST } &
\makecell[c]{\cite{Huang2021, Shaydulin_2022}\\ \cite{Canatar_2023, Slattery_2023}}& 28 & 5000 & 0.035 & 0.021 & 172.3 \\
\makecell[l]{Kuzushiji MNIST} & \cite{Shaydulin_2022, Canatar_2023} & 22 & 5000 & 0.078 & 0.053 & 139.0 \\
\makecell[l]{Supernova\\classification} & \makecell[c]{\cite{Shaydulin_2022, Canatar_2023}\\ \cite{Slattery_2023}} & 22 & 5000 & 0.655 & 0.358 & 26.3\\
Checkerboard & \cite{Shastry_2023} & 2 & $2^{16}$ & 0.857 & 0.995 & 7.2 \\
Moons & \cite{Shastry_2023} & 2 & $2^{16}$ & 1.220 & 1.408 & 7.5\\ 
\makecell[l]{Credit card\\fraud detection} & \cite{Germain_2026, Kyriienko_2022} & 20 & 1024 & 2.518 & 1.516 & 4.7 \\ \bottomrule
\end{tabular}
\endgroup
\end{table}

The IQP embedding is used in a number of studies in QKMs in conjunction with common machine learning methods such as Support Vector Machines (SVMs)~\cite{Huang2021, bowles2024, Shaydulin_2022}, or Kernel Ridge Regression~\cite{Huang2021, Canatar_2023}. 
In these methods, the quantum computer is solely responsible for the evaluation of the kernel function, and this study highlights that this quantum kernel can be replaced by its classical counterpart while preserving solution quality.
We do this by comparing the shot-noise-induced error for a simulation of the IQP kernel function (Eq.~\eqref{eq: 2layersgeneral}) with the error of our classical sampling algorithm (Section~\ref{sec:classical_sampling}).

Table~\ref{tab:comparison} lists a selection of machine learning datasets together with references to works that study the IQP embedding using these datasets.
The datasets and further information on required preprocessing steps are available in Appendix~\ref{app:numerics}.
We compare the error of a shot-based simulator $|\hat k_{(T),\text{sim}}-k|$ (``Sim.\ Error'') and the error of the classical sampling algorithm $|\hat k_{(T),\text{cl}}-k|$ (``Our Error''), when evaluated using the exact result $k$ obtained by the statevector simulation of the kernel function.
The table prints the average error for both methods over $200$ input pairs from the respective datasets.
If available, we take the shot numbers $T$ reported in the referenced works for this evaluation, and we set $\delta=0.02$ for the rounding grid resolution. 
The table shows that in most cases, the error of the classical sampling algorithm is even lower than for the shot-based simulation.
Furthermore, in all other cases, it stays close to the error of the shot-based simulation.
Crucially, these results were obtained in runtimes of at most $\sim 170$ms per sample, even for the largest instances of $n=28$, again highlighting the efficiency of the classical sampling algorithm proposed in this work.

\section{Discussion}
In this work, we have demonstrated that the entangling layer of the IQP embedding belongs to a class of unitaries that can be rewritten as a linear combination of only single-qubit gate layers via Fourier-based LCU. This reformulation paved the way for dequantizing the fidelity kernel function and its projected variants based on IQP and related embeddings. To that end, we proposed a deterministic classical algorithm that produces the corresponding kernel functions efficiently. Allowing for the same statistical errors that occur on a quantum computer, we further reduced the complexity of our algorithm by using random sampling. We have also complemented these findings with empirical evaluations.
(To do this, we analyzed kernel functions and their complexity. In practice, QKMs always come with an additional quadratic dependence on the number of data points to compute all pairwise combinations required for the kernel matrix. This amount of kernel function evaluations is the same for every quantum/classical approach. Thus, our conclusions rest directly on the kernel function rather than the kernel matrix.)

Our dequantization hinges on a simple structural property: the fact that the angles in IQP embeddings factorize as $x_i x_j$. General IQP circuits don't have this property, but a significant amount of QML contributions have used data embeddings that fall into this category. For the field as a whole, it is thus imperative to refocus efforts on embeddings with no known dequantization. To facilitate this shift, we now present three important characteristics of two-qubit layers that would disable Fourier-based LCU or render it inefficient:
\begin{itemize}
    \item \emph{Coefficients.} Focus on coupling coefficients $\gamma_{ij}$ that don't factor into products $\gamma_i \gamma_j$. Adding any $\gamma_{ij}\neq\gamma_i\gamma_j$ such that  $U(\vct{x}) = \mathrm{e}^{\mathrm{i}\sum_{i,j = 1}^n\gamma_{ij}\,x_ix_jZ_iZ_j}$ prevents the form $\vct{x}\!\cdot\!\vct{Z}$. Concretely, the rank of $\mtx{\gamma}$ needs to grow with $n$ (see Appendix~\ref{app: rank 1}).
    \item \emph{Non-commuting generators.} Consider, for example $U(\vct{x}) = \mathrm{e}^{\mathrm{i}\sum_{i,j = 1}^nx_ix_j(X_iX_j+Z_iZ_j)}\neq L(\vct{x}\!\cdot\!\vct{X})\times L(\vct{x}\!\cdot\!\vct{Z})$. That is, factorization is not possible.
    \item \emph{Layers.} With our initial approach, the classical cost grows exponentially in the number of layers $N_L$ while the complexity on a quantum computer increases linearly. So if $N_L$ grows with $n$ -- causing deep circuits -- the separation may re-emerge. However, the classical cost can certainly be improved upon, so this separation is not proven.
\end{itemize}

Moving to embeddings with these or similar traits is particularly necessary for QKMs, which are almost exclusively determined by this choice. Quantum neural networks may include additional layers that cannot be rewritten. But if all parametrized layers admit appropriate structures and there is only a constant number of them, these approaches can be dequantized as well.

The same is true for the Quantum Approximate Optimization Algorithm (QAOA), where~\cite {vazquez2026} already applied Fourier-based LCU and bridged this method to quantum computing. Assuming, for example, the standard $H_M=\sum_{i=1}^n X_i$ mixer Hamiltonian, the applicability of this approach depends on the cost Hamiltonian and the number of layers. We discuss this further in Appendix~\ref{app: rank 1} and future work.

We also expect this work to be of great interest to studies that look at the overall hardness of sampling IQP circuits, which relates to our Eq.~\eqref{eq: overlap}. Likewise, whenever designing circuits based on the OAT or MS gate, Fourier-based LCU should be kept in mind. Any circuit with only $N_L$ of these gates, arbitrary single-qubit rotations, and measurements in a product basis can also be dequantized in at most $\mathcal{O}(n^{2N_L+1})$. This is especially relevant for quantum hardware where these may be the only entangling operations, such as computers~\cite{Ransford2026}, sensors~\cite{Marciniak2022}, or microscopes~\cite{Pescoller2026} involving trapped ions.

In the context of quantum hardware, we only focused on shot noise and didn't consider other error sources, most notably gate-dependent noise.
Thus, our complexities for the quantum computer (Table~\ref{tab: complexity}) are optimistic in the sense that they assume perfect gates and do not depend on traits of the data such as $D$ or $x_{\max}$. However, rotation precision is not arbitrary in practice and may be limited to $\approx10^{-4}\,\text{rad}$ on near-term devices. Moving on to fault-tolerant circuits is likely to incur extra overheads, because parametrized quantum gates need to be decomposed into (potentially long) sequences of elementary digital gates with a substantial $T$-gate count. This, however, is a general issue for moving existing QML techniques into the fault-tolerant regime and therefore would go beyond the scope of this work.

In summary, we expect that Fourier-based LCU may broadly impact many areas of quantum technologies. It can take away a conjectured quantum advantage, as in this work, but it can also make useful quantum algorithms more efficient to implement. For instance, it can reduce connectivity requirements or handle constraints~\cite{vazquez2026} in the near term. We plan to address this potential in the future.

\section*{AI Declaration}
\textit{Claude Opus 5.5 (Anthropic)} was key in the development of this project. In fact, when S.E. was discussing related ideas about Quantum Kernel Methods with that model, it suggested this dequantization as a more promising path. So, the original idea came from AI. After re-deriving and internalizing the model's derivation, we wrote, structured, and conceptualized all text, equations, and numerical experiments in this article. \textit{Claude} was also used to check derivations and proofread, and \textit{Qwen} was used for prototyping and data curation for numerics. We take full responsibility for this work.

\section*{Acknowledgments}

We thank Dominik Hangleiter for inspiring discussions and helpful feedback. This work was supported by the Cluster of Excellence ``quantum Austria'' (quantA) funded by the Austrian Science Fund (FWF) via the core project no.\ 324, the Gordon and Betty Moore Foundation Grant GBMF12992, and the Austrian Research Promotion Agency (FFG) within the COMET module Quantum Algorithm Engineering (FFG grant no.\ 923923).

\bibliography{references}

\begin{thebibliography}{70}%
\makeatletter
\providecommand \@ifxundefined [1]{%
 \@ifx{#1\undefined}
}%
\providecommand \@ifnum [1]{%
 \ifnum #1\expandafter \@firstoftwo
 \else \expandafter \@secondoftwo
 \fi
}%
\providecommand \@ifx [1]{%
 \ifx #1\expandafter \@firstoftwo
 \else \expandafter \@secondoftwo
 \fi
}%
\providecommand \natexlab [1]{#1}%
\providecommand \enquote  [1]{``#1''}%
\providecommand \bibnamefont  [1]{#1}%
\providecommand \bibfnamefont [1]{#1}%
\providecommand \citenamefont [1]{#1}%
\providecommand \href@noop [0]{\@secondoftwo}%
\providecommand \href [0]{\begingroup \@sanitize@url \@href}%
\providecommand \@href[1]{\@@startlink{#1}\@@href}%
\providecommand \@@href[1]{\endgroup#1\@@endlink}%
\providecommand \@sanitize@url [0]{\catcode `\\12\catcode `\$12\catcode `\&12\catcode `\#12\catcode `\^12\catcode `\_12\catcode `\%12\relax}%
\providecommand \@@startlink[1]{}%
\providecommand \@@endlink[0]{}%
\providecommand \url  [0]{\begingroup\@sanitize@url \@url }%
\providecommand \@url [1]{\endgroup\@href {#1}{\urlprefix }}%
\providecommand \urlprefix  [0]{URL }%
\providecommand \Eprint [0]{\href }%
\providecommand \doibase [0]{https://doi.org/}%
\providecommand \selectlanguage [0]{\@gobble}%
\providecommand \bibinfo  [0]{\@secondoftwo}%
\providecommand \bibfield  [0]{\@secondoftwo}%
\providecommand \translation [1]{[#1]}%
\providecommand \BibitemOpen [0]{}%
\providecommand \bibitemStop [0]{}%
\providecommand \bibitemNoStop [0]{.\EOS\space}%
\providecommand \EOS [0]{\spacefactor3000\relax}%
\providecommand \BibitemShut  [1]{\csname bibitem#1\endcsname}%
\let\auto@bib@innerbib\@empty
\bibitem [{\citenamefont {Havl{\'\i}{\v{c}}ek}\ \emph {et~al.}(2019)\citenamefont {Havl{\'\i}{\v{c}}ek}, \citenamefont {C{\'o}rcoles}, \citenamefont {Temme}, \citenamefont {Harrow}, \citenamefont {Kandala}, \citenamefont {Chow},\ and\ \citenamefont {Gambetta}}]{Havlicek2019}%
  \BibitemOpen
  \bibfield  {author} {\bibinfo {author} {\bibfnamefont {V.}~\bibnamefont {Havl{\'\i}{\v{c}}ek}}, \bibinfo {author} {\bibfnamefont {A.~D.}\ \bibnamefont {C{\'o}rcoles}}, \bibinfo {author} {\bibfnamefont {K.}~\bibnamefont {Temme}}, \bibinfo {author} {\bibfnamefont {A.~W.}\ \bibnamefont {Harrow}}, \bibinfo {author} {\bibfnamefont {A.}~\bibnamefont {Kandala}}, \bibinfo {author} {\bibfnamefont {J.~M.}\ \bibnamefont {Chow}},\ and\ \bibinfo {author} {\bibfnamefont {J.~M.}\ \bibnamefont {Gambetta}},\ }\bibfield  {title} {\bibinfo {title} {Supervised learning with quantum-enhanced feature spaces},\ }\href {https://doi.org/10.1038/s41586-019-0980-2} {\bibfield  {journal} {\bibinfo  {journal} {Nature}\ }\textbf {\bibinfo {volume} {567}},\ \bibinfo {pages} {209} (\bibinfo {year} {2019})}\BibitemShut {NoStop}%
\bibitem [{\citenamefont {Schuld}\ and\ \citenamefont {Killoran}(2019)}]{Schuld2019}%
  \BibitemOpen
  \bibfield  {author} {\bibinfo {author} {\bibfnamefont {M.}~\bibnamefont {Schuld}}\ and\ \bibinfo {author} {\bibfnamefont {N.}~\bibnamefont {Killoran}},\ }\bibfield  {title} {\bibinfo {title} {Quantum machine learning in feature {Hilbert} spaces},\ }\href {https://doi.org/10.1103/PhysRevLett.122.040504} {\bibfield  {journal} {\bibinfo  {journal} {Phys. Rev. Lett.}\ }\textbf {\bibinfo {volume} {122}},\ \bibinfo {pages} {040504} (\bibinfo {year} {2019})}\BibitemShut {NoStop}%
\bibitem [{\citenamefont {Schuld}\ and\ \citenamefont {Petruccione}(2021)}]{Schuld2021_book}%
  \BibitemOpen
  \bibfield  {author} {\bibinfo {author} {\bibfnamefont {M.}~\bibnamefont {Schuld}}\ and\ \bibinfo {author} {\bibfnamefont {F.}~\bibnamefont {Petruccione}},\ }\href {https://doi.org/10.1007/978-3-030-83098-4} {\emph {\bibinfo {title} {Machine Learning with Quantum Computers}}},\ \bibinfo {edition} {2nd}\ ed.,\ Quantum Science and Technology\ (\bibinfo  {publisher} {Springer},\ \bibinfo {address} {Cham},\ \bibinfo {year} {2021})\BibitemShut {NoStop}%
\bibitem [{\citenamefont {Cerezo}\ \emph {et~al.}(2022)\citenamefont {Cerezo}, \citenamefont {Verdon}, \citenamefont {Huang}, \citenamefont {Cincio},\ and\ \citenamefont {Coles}}]{Cerezo2022}%
  \BibitemOpen
  \bibfield  {author} {\bibinfo {author} {\bibfnamefont {M.}~\bibnamefont {Cerezo}}, \bibinfo {author} {\bibfnamefont {G.}~\bibnamefont {Verdon}}, \bibinfo {author} {\bibfnamefont {H.-Y.}\ \bibnamefont {Huang}}, \bibinfo {author} {\bibfnamefont {L.}~\bibnamefont {Cincio}},\ and\ \bibinfo {author} {\bibfnamefont {P.~J.}\ \bibnamefont {Coles}},\ }\bibfield  {title} {\bibinfo {title} {Challenges and opportunities in quantum machine learning},\ }\href {https://doi.org/10.1038/s43588-022-00311-3} {\bibfield  {journal} {\bibinfo  {journal} {Nature Computational Science}\ }\textbf {\bibinfo {volume} {2}},\ \bibinfo {pages} {567} (\bibinfo {year} {2022})}\BibitemShut {NoStop}%
\bibitem [{\citenamefont {Huang}\ \emph {et~al.}(2021)\citenamefont {Huang}, \citenamefont {Broughton}, \citenamefont {Mohseni}, \citenamefont {Babbush}, \citenamefont {Boixo}, \citenamefont {Neven},\ and\ \citenamefont {McClean}}]{Huang2021}%
  \BibitemOpen
  \bibfield  {author} {\bibinfo {author} {\bibfnamefont {H.-Y.}\ \bibnamefont {Huang}}, \bibinfo {author} {\bibfnamefont {M.}~\bibnamefont {Broughton}}, \bibinfo {author} {\bibfnamefont {M.}~\bibnamefont {Mohseni}}, \bibinfo {author} {\bibfnamefont {R.}~\bibnamefont {Babbush}}, \bibinfo {author} {\bibfnamefont {S.}~\bibnamefont {Boixo}}, \bibinfo {author} {\bibfnamefont {H.}~\bibnamefont {Neven}},\ and\ \bibinfo {author} {\bibfnamefont {J.~R.}\ \bibnamefont {McClean}},\ }\bibfield  {title} {\bibinfo {title} {Power of data in quantum machine learning},\ }\href {https://doi.org/10.1038/s41467-021-22539-9} {\bibfield  {journal} {\bibinfo  {journal} {Nature Communications}\ }\textbf {\bibinfo {volume} {12}},\ \bibinfo {pages} {2631} (\bibinfo {year} {2021})}\BibitemShut {NoStop}%
\bibitem [{\citenamefont {K\"{u}bler}\ \emph {et~al.}(2021)\citenamefont {K\"{u}bler}, \citenamefont {Buchholz},\ and\ \citenamefont {Sch\"{o}lkopf}}]{kubler2021}%
  \BibitemOpen
  \bibfield  {author} {\bibinfo {author} {\bibfnamefont {J.}~\bibnamefont {K\"{u}bler}}, \bibinfo {author} {\bibfnamefont {S.}~\bibnamefont {Buchholz}},\ and\ \bibinfo {author} {\bibfnamefont {B.}~\bibnamefont {Sch\"{o}lkopf}},\ }\bibfield  {title} {\bibinfo {title} {The inductive bias of quantum kernels},\ }in\ \href {https://proceedings.neurips.cc/paper_files/paper/2021/file/69adc1e107f7f7d035d7baf04342e1ca-Paper.pdf} {\emph {\bibinfo {booktitle} {Advances in Neural Information Processing Systems}}},\ Vol.~\bibinfo {volume} {34},\ \bibinfo {editor} {edited by\ \bibinfo {editor} {\bibfnamefont {M.}~\bibnamefont {Ranzato}}, \bibinfo {editor} {\bibfnamefont {A.}~\bibnamefont {Beygelzimer}}, \bibinfo {editor} {\bibfnamefont {Y.}~\bibnamefont {Dauphin}}, \bibinfo {editor} {\bibfnamefont {P.}~\bibnamefont {Liang}},\ and\ \bibinfo {editor} {\bibfnamefont {J.~W.}\ \bibnamefont {Vaughan}}}\ (\bibinfo  {publisher} {Curran Associates, Inc.},\ \bibinfo {year} {2021})\ pp.\ \bibinfo {pages} {12661--12673}\BibitemShut
  {NoStop}%
\bibitem [{\citenamefont {Liu}\ \emph {et~al.}(2021)\citenamefont {Liu}, \citenamefont {Arunachalam},\ and\ \citenamefont {Temme}}]{Liu2021}%
  \BibitemOpen
  \bibfield  {author} {\bibinfo {author} {\bibfnamefont {Y.}~\bibnamefont {Liu}}, \bibinfo {author} {\bibfnamefont {S.}~\bibnamefont {Arunachalam}},\ and\ \bibinfo {author} {\bibfnamefont {K.}~\bibnamefont {Temme}},\ }\bibfield  {title} {\bibinfo {title} {A rigorous and robust quantum speed-up in supervised machine learning},\ }\href {https://doi.org/10.1038/s41567-021-01287-z} {\bibfield  {journal} {\bibinfo  {journal} {Nature Physics}\ }\textbf {\bibinfo {volume} {17}},\ \bibinfo {pages} {1013} (\bibinfo {year} {2021})}\BibitemShut {NoStop}%
\bibitem [{\citenamefont {Peters}\ \emph {et~al.}(2021)\citenamefont {Peters}, \citenamefont {Caldeira}, \citenamefont {Ho}, \citenamefont {Leichenauer}, \citenamefont {Mohseni}, \citenamefont {Neven}, \citenamefont {Spentzouris}, \citenamefont {Strain},\ and\ \citenamefont {Perdue}}]{Peters_2021}%
  \BibitemOpen
  \bibfield  {author} {\bibinfo {author} {\bibfnamefont {E.}~\bibnamefont {Peters}}, \bibinfo {author} {\bibfnamefont {J.}~\bibnamefont {Caldeira}}, \bibinfo {author} {\bibfnamefont {A.}~\bibnamefont {Ho}}, \bibinfo {author} {\bibfnamefont {S.}~\bibnamefont {Leichenauer}}, \bibinfo {author} {\bibfnamefont {M.}~\bibnamefont {Mohseni}}, \bibinfo {author} {\bibfnamefont {H.}~\bibnamefont {Neven}}, \bibinfo {author} {\bibfnamefont {P.}~\bibnamefont {Spentzouris}}, \bibinfo {author} {\bibfnamefont {D.}~\bibnamefont {Strain}},\ and\ \bibinfo {author} {\bibfnamefont {G.~N.}\ \bibnamefont {Perdue}},\ }\bibfield  {title} {\bibinfo {title} {Machine learning of high dimensional data on a noisy quantum processor},\ }\href {https://doi.org/10.1038/s41534-021-00498-9} {\bibfield  {journal} {\bibinfo  {journal} {npj Quantum Information}\ }\textbf {\bibinfo {volume} {7}},\ \bibinfo {pages} {161} (\bibinfo {year} {2021})}\BibitemShut {NoStop}%
\bibitem [{\citenamefont {Glick}\ \emph {et~al.}(2024)\citenamefont {Glick}, \citenamefont {Gujarati}, \citenamefont {C{\'o}rcoles}, \citenamefont {Kim}, \citenamefont {Kandala}, \citenamefont {Gambetta},\ and\ \citenamefont {Temme}}]{Glick2024}%
  \BibitemOpen
  \bibfield  {author} {\bibinfo {author} {\bibfnamefont {J.~R.}\ \bibnamefont {Glick}}, \bibinfo {author} {\bibfnamefont {T.~P.}\ \bibnamefont {Gujarati}}, \bibinfo {author} {\bibfnamefont {A.~D.}\ \bibnamefont {C{\'o}rcoles}}, \bibinfo {author} {\bibfnamefont {Y.}~\bibnamefont {Kim}}, \bibinfo {author} {\bibfnamefont {A.}~\bibnamefont {Kandala}}, \bibinfo {author} {\bibfnamefont {J.~M.}\ \bibnamefont {Gambetta}},\ and\ \bibinfo {author} {\bibfnamefont {K.}~\bibnamefont {Temme}},\ }\bibfield  {title} {\bibinfo {title} {Covariant quantum kernels for data with group structure},\ }\href {https://doi.org/10.1038/s41567-023-02340-9} {\bibfield  {journal} {\bibinfo  {journal} {Nature Physics}\ }\textbf {\bibinfo {volume} {20}},\ \bibinfo {pages} {479} (\bibinfo {year} {2024})}\BibitemShut {NoStop}%
\bibitem [{\citenamefont {Thanasilp}\ \emph {et~al.}(2024)\citenamefont {Thanasilp}, \citenamefont {Wang}, \citenamefont {Cerezo},\ and\ \citenamefont {Holmes}}]{Thanasilp2024}%
  \BibitemOpen
  \bibfield  {author} {\bibinfo {author} {\bibfnamefont {S.}~\bibnamefont {Thanasilp}}, \bibinfo {author} {\bibfnamefont {S.}~\bibnamefont {Wang}}, \bibinfo {author} {\bibfnamefont {M.}~\bibnamefont {Cerezo}},\ and\ \bibinfo {author} {\bibfnamefont {Z.}~\bibnamefont {Holmes}},\ }\bibfield  {title} {\bibinfo {title} {Exponential concentration in quantum kernel methods},\ }\href {https://doi.org/10.1038/s41467-024-49287-w} {\bibfield  {journal} {\bibinfo  {journal} {Nature Communications}\ }\textbf {\bibinfo {volume} {15}},\ \bibinfo {pages} {5200} (\bibinfo {year} {2024})}\BibitemShut {NoStop}%
\bibitem [{\citenamefont {Agliardi}\ \emph {et~al.}(2026)\citenamefont {Agliardi}, \citenamefont {Cortiana}, \citenamefont {Dekusar}, \citenamefont {Ghosh}, \citenamefont {Mohseni}, \citenamefont {O'Meara}, \citenamefont {Valls}, \citenamefont {Yogaraj},\ and\ \citenamefont {Zhuk}}]{Agliardi2025}%
  \BibitemOpen
  \bibfield  {author} {\bibinfo {author} {\bibfnamefont {G.}~\bibnamefont {Agliardi}}, \bibinfo {author} {\bibfnamefont {G.}~\bibnamefont {Cortiana}}, \bibinfo {author} {\bibfnamefont {A.}~\bibnamefont {Dekusar}}, \bibinfo {author} {\bibfnamefont {K.}~\bibnamefont {Ghosh}}, \bibinfo {author} {\bibfnamefont {N.}~\bibnamefont {Mohseni}}, \bibinfo {author} {\bibfnamefont {C.}~\bibnamefont {O'Meara}}, \bibinfo {author} {\bibfnamefont {V.}~\bibnamefont {Valls}}, \bibinfo {author} {\bibfnamefont {K.}~\bibnamefont {Yogaraj}},\ and\ \bibinfo {author} {\bibfnamefont {S.}~\bibnamefont {Zhuk}},\ }\bibfield  {title} {\bibinfo {title} {Mitigating exponential concentration in covariant quantum kernels for subspace and real-world data},\ }\href {https://doi.org/10.1038/s41534-025-01154-2} {\bibfield  {journal} {\bibinfo  {journal} {npj Quantum Information}\ }\textbf {\bibinfo {volume} {12}},\ \bibinfo {pages} {12} (\bibinfo {year} {2026})}\BibitemShut {NoStop}%
\bibitem [{\citenamefont {Jerbi}\ \emph {et~al.}(2023)\citenamefont {Jerbi}, \citenamefont {Fiderer}, \citenamefont {Poulsen~Nautrup}, \citenamefont {K{\"u}bler}, \citenamefont {Briegel},\ and\ \citenamefont {Dunjko}}]{Jerbi2023}%
  \BibitemOpen
  \bibfield  {author} {\bibinfo {author} {\bibfnamefont {S.}~\bibnamefont {Jerbi}}, \bibinfo {author} {\bibfnamefont {L.~J.}\ \bibnamefont {Fiderer}}, \bibinfo {author} {\bibfnamefont {H.}~\bibnamefont {Poulsen~Nautrup}}, \bibinfo {author} {\bibfnamefont {J.~M.}\ \bibnamefont {K{\"u}bler}}, \bibinfo {author} {\bibfnamefont {H.~J.}\ \bibnamefont {Briegel}},\ and\ \bibinfo {author} {\bibfnamefont {V.}~\bibnamefont {Dunjko}},\ }\bibfield  {title} {\bibinfo {title} {Quantum machine learning beyond kernel methods},\ }\href {https://doi.org/10.1038/s41467-023-36159-y} {\bibfield  {journal} {\bibinfo  {journal} {Nature Communications}\ }\textbf {\bibinfo {volume} {14}},\ \bibinfo {pages} {517} (\bibinfo {year} {2023})}\BibitemShut {NoStop}%
\bibitem [{\citenamefont {Canatar}\ \emph {et~al.}(2023)\citenamefont {Canatar}, \citenamefont {Peters}, \citenamefont {Pehlevan}, \citenamefont {Wild},\ and\ \citenamefont {Shaydulin}}]{Canatar_2023}%
  \BibitemOpen
  \bibfield  {author} {\bibinfo {author} {\bibfnamefont {A.}~\bibnamefont {Canatar}}, \bibinfo {author} {\bibfnamefont {E.}~\bibnamefont {Peters}}, \bibinfo {author} {\bibfnamefont {C.}~\bibnamefont {Pehlevan}}, \bibinfo {author} {\bibfnamefont {S.~M.}\ \bibnamefont {Wild}},\ and\ \bibinfo {author} {\bibfnamefont {R.}~\bibnamefont {Shaydulin}},\ }\bibfield  {title} {\bibinfo {title} {Bandwidth {Enables} {Generalization} in {Quantum} {Kernel} {Models}},\ }\href {https://arxiv.org/abs/2206.06686} {\bibfield  {journal} {\bibinfo  {journal} {arXiv:2206.06686}\ } (\bibinfo {year} {2023})}\BibitemShut {NoStop}%
\bibitem [{\citenamefont {Tang}(2022)}]{Tang2022}%
  \BibitemOpen
  \bibfield  {author} {\bibinfo {author} {\bibfnamefont {E.}~\bibnamefont {Tang}},\ }\bibfield  {title} {\bibinfo {title} {Dequantizing algorithms to understand quantum advantage in machine learning},\ }\href {https://doi.org/10.1038/s42254-022-00511-w} {\bibfield  {journal} {\bibinfo  {journal} {Nature Reviews Physics}\ }\textbf {\bibinfo {volume} {4}},\ \bibinfo {pages} {692} (\bibinfo {year} {2022})}\BibitemShut {NoStop}%
\bibitem [{\citenamefont {{Xanadu / PennyLane}}(2026)}]{pennylaneIQP}%
  \BibitemOpen
  \bibfield  {author} {\bibinfo {author} {\bibnamefont {{Xanadu / PennyLane}}},\ }\href {https://docs.pennylane.ai/en/stable/code/api/pennylane.IQPEmbedding.html} {\bibinfo {title} {qml.iqpembedding, pennylane 0.45.1 documentation}} (\bibinfo {year} {2026}),\ \bibinfo {note} {accessed 15 December 2026}\BibitemShut {NoStop}%
\bibitem [{\citenamefont {{IBM / Qiskit}}(2026{\natexlab{a}})}]{qiskitZZ}%
  \BibitemOpen
  \bibfield  {author} {\bibinfo {author} {\bibnamefont {{IBM / Qiskit}}},\ }\href {https://quantum.cloud.ibm.com/docs/en/api/qiskit/qiskit.circuit.library.zz_feature_map} {\bibinfo {title} {qiskit.circuit.library.zz\_feature\_map, qiskit sdk 2.6.2 documentation}} (\bibinfo {year} {2026}{\natexlab{a}}),\ \bibinfo {note} {accessed 15 December 2026}\BibitemShut {NoStop}%
\bibitem [{\citenamefont {Shepherd}\ and\ \citenamefont {Bremner}(2009)}]{Shepherd2009}%
  \BibitemOpen
  \bibfield  {author} {\bibinfo {author} {\bibfnamefont {D.}~\bibnamefont {Shepherd}}\ and\ \bibinfo {author} {\bibfnamefont {M.~J.}\ \bibnamefont {Bremner}},\ }\bibfield  {title} {\bibinfo {title} {Temporally unstructured quantum computation},\ }\href {https://doi.org/10.1098/rspa.2008.0443} {\bibfield  {journal} {\bibinfo  {journal} {Proceedings of the Royal Society A: Mathematical, Physical and Engineering Sciences}\ }\textbf {\bibinfo {volume} {465}},\ \bibinfo {pages} {1413} (\bibinfo {year} {2009})}\BibitemShut {NoStop}%
\bibitem [{\citenamefont {Bremner}\ \emph {et~al.}(2010)\citenamefont {Bremner}, \citenamefont {Jozsa},\ and\ \citenamefont {Shepherd}}]{Bremner2010}%
  \BibitemOpen
  \bibfield  {author} {\bibinfo {author} {\bibfnamefont {M.~J.}\ \bibnamefont {Bremner}}, \bibinfo {author} {\bibfnamefont {R.}~\bibnamefont {Jozsa}},\ and\ \bibinfo {author} {\bibfnamefont {D.~J.}\ \bibnamefont {Shepherd}},\ }\bibfield  {title} {\bibinfo {title} {Classical simulation of commuting quantum computations implies collapse of the polynomial hierarchy},\ }\href {https://doi.org/10.1098/rspa.2010.0301} {\bibfield  {journal} {\bibinfo  {journal} {Proceedings of the Royal Society A: Mathematical, Physical and Engineering Sciences}\ }\textbf {\bibinfo {volume} {467}},\ \bibinfo {pages} {459} (\bibinfo {year} {2010})}\BibitemShut {NoStop}%
\bibitem [{\citenamefont {Hangleiter}\ and\ \citenamefont {Eisert}(2023)}]{Hangleiter2023}%
  \BibitemOpen
  \bibfield  {author} {\bibinfo {author} {\bibfnamefont {D.}~\bibnamefont {Hangleiter}}\ and\ \bibinfo {author} {\bibfnamefont {J.}~\bibnamefont {Eisert}},\ }\bibfield  {title} {\bibinfo {title} {Computational advantage of quantum random sampling},\ }\href {https://doi.org/10.1103/RevModPhys.95.035001} {\bibfield  {journal} {\bibinfo  {journal} {Rev. Mod. Phys.}\ }\textbf {\bibinfo {volume} {95}},\ \bibinfo {pages} {035001} (\bibinfo {year} {2023})}\BibitemShut {NoStop}%
\bibitem [{\citenamefont {Crognaletti}\ \emph {et~al.}(2026)\citenamefont {Crognaletti}, \citenamefont {Favre}, \citenamefont {Robbiano}, \citenamefont {Tüysüz}, \citenamefont {Herrero-Gonzalez}, \citenamefont {Rudolph}, \citenamefont {Puig}, \citenamefont {Zimborás},\ and\ \citenamefont {Holmes}}]{Giulio2026}%
  \BibitemOpen
  \bibfield  {author} {\bibinfo {author} {\bibfnamefont {G.}~\bibnamefont {Crognaletti}}, \bibinfo {author} {\bibfnamefont {J.}~\bibnamefont {Favre}}, \bibinfo {author} {\bibfnamefont {M.}~\bibnamefont {Robbiano}}, \bibinfo {author} {\bibfnamefont {C.}~\bibnamefont {Tüysüz}}, \bibinfo {author} {\bibfnamefont {M.}~\bibnamefont {Herrero-Gonzalez}}, \bibinfo {author} {\bibfnamefont {M.~S.}\ \bibnamefont {Rudolph}}, \bibinfo {author} {\bibfnamefont {R.}~\bibnamefont {Puig}}, \bibinfo {author} {\bibfnamefont {Z.}~\bibnamefont {Zimborás}},\ and\ \bibinfo {author} {\bibfnamefont {Z.}~\bibnamefont {Holmes}},\ }\bibfield  {title} {\bibinfo {title} {Train classically, deploy classically: spoofing quantum generative modeling?},\ }\href {https://arxiv.org/abs/2612.00529} {\bibfield  {journal} {\bibinfo  {journal} {arXiv:2612.00529}\ } (\bibinfo {year} {2026})}\BibitemShut {NoStop}%
\bibitem [{\citenamefont {Corcoles-Gonzalez}\ \emph {et~al.}(2022)\citenamefont {Corcoles-Gonzalez}, \citenamefont {Temme},\ and\ \citenamefont {Gambetta}}]{Corcoles2022}%
  \BibitemOpen
  \bibfield  {author} {\bibinfo {author} {\bibfnamefont {A.}~\bibnamefont {Corcoles-Gonzalez}}, \bibinfo {author} {\bibfnamefont {P.~K.}\ \bibnamefont {Temme}},\ and\ \bibinfo {author} {\bibfnamefont {J.~M.}\ \bibnamefont {Gambetta}},\ }\href {https://patents.google.com/patent/US11295223/en} {\bibinfo {title} {Quantum feature kernel estimation using an alternating two layer quantum circuit}},\ \bibinfo {howpublished} {U.S. Patent 11,295,223 B2} (\bibinfo {year} {2022}),\ \bibinfo {note} {assignee: International Business Machines Corporation. Filed Nov. 9, 2018}\BibitemShut {NoStop}%
\bibitem [{\citenamefont {Kyriienko}\ and\ \citenamefont {Magnusson}(2022)}]{Kyriienko_2022}%
  \BibitemOpen
  \bibfield  {author} {\bibinfo {author} {\bibfnamefont {O.}~\bibnamefont {Kyriienko}}\ and\ \bibinfo {author} {\bibfnamefont {E.~B.}\ \bibnamefont {Magnusson}},\ }\bibfield  {title} {\bibinfo {title} {Unsupervised quantum machine learning for fraud detection},\ }\href {https://arxiv.org/abs/2208.01203} {\bibfield  {journal} {\bibinfo  {journal} {arXiv:2208.01203}\ } (\bibinfo {year} {2022})}\BibitemShut {NoStop}%
\bibitem [{\citenamefont {Shaydulin}\ and\ \citenamefont {Wild}(2022)}]{Shaydulin_2022}%
  \BibitemOpen
  \bibfield  {author} {\bibinfo {author} {\bibfnamefont {R.}~\bibnamefont {Shaydulin}}\ and\ \bibinfo {author} {\bibfnamefont {S.~M.}\ \bibnamefont {Wild}},\ }\bibfield  {title} {\bibinfo {title} {Importance of kernel bandwidth in quantum machine learning},\ }\href {https://doi.org/10.1103/PhysRevA.106.042407} {\bibfield  {journal} {\bibinfo  {journal} {Phys. Rev. A}\ }\textbf {\bibinfo {volume} {106}},\ \bibinfo {pages} {042407} (\bibinfo {year} {2022})}\BibitemShut {NoStop}%
\bibitem [{\citenamefont {Slattery}\ \emph {et~al.}(2023)\citenamefont {Slattery}, \citenamefont {Shaydulin}, \citenamefont {Chakrabarti}, \citenamefont {Pistoia}, \citenamefont {Khairy},\ and\ \citenamefont {Wild}}]{Slattery_2023}%
  \BibitemOpen
  \bibfield  {author} {\bibinfo {author} {\bibfnamefont {L.}~\bibnamefont {Slattery}}, \bibinfo {author} {\bibfnamefont {R.}~\bibnamefont {Shaydulin}}, \bibinfo {author} {\bibfnamefont {S.}~\bibnamefont {Chakrabarti}}, \bibinfo {author} {\bibfnamefont {M.}~\bibnamefont {Pistoia}}, \bibinfo {author} {\bibfnamefont {S.}~\bibnamefont {Khairy}},\ and\ \bibinfo {author} {\bibfnamefont {S.~M.}\ \bibnamefont {Wild}},\ }\bibfield  {title} {\bibinfo {title} {Numerical evidence against advantage with quantum fidelity kernels on classical data},\ }\href {https://doi.org/10.1103/PhysRevA.107.062417} {\bibfield  {journal} {\bibinfo  {journal} {Physical Review A}\ }\textbf {\bibinfo {volume} {107}},\ \bibinfo {pages} {062417} (\bibinfo {year} {2023})}\BibitemShut {NoStop}%
\bibitem [{\citenamefont {Ballarin}\ \emph {et~al.}(2023)\citenamefont {Ballarin}, \citenamefont {Mangini}, \citenamefont {Montangero}, \citenamefont {Macchiavello},\ and\ \citenamefont {Mengoni}}]{Ballarin2023}%
  \BibitemOpen
  \bibfield  {author} {\bibinfo {author} {\bibfnamefont {M.}~\bibnamefont {Ballarin}}, \bibinfo {author} {\bibfnamefont {S.}~\bibnamefont {Mangini}}, \bibinfo {author} {\bibfnamefont {S.}~\bibnamefont {Montangero}}, \bibinfo {author} {\bibfnamefont {C.}~\bibnamefont {Macchiavello}},\ and\ \bibinfo {author} {\bibfnamefont {R.}~\bibnamefont {Mengoni}},\ }\bibfield  {title} {\bibinfo {title} {Entanglement entropy production in {Q}uantum {N}eural {N}etworks},\ }\href {https://doi.org/10.22331/q-2023-05-31-1023} {\bibfield  {journal} {\bibinfo  {journal} {{Quantum}}\ }\textbf {\bibinfo {volume} {7}},\ \bibinfo {pages} {1023} (\bibinfo {year} {2023})}\BibitemShut {NoStop}%
\bibitem [{\citenamefont {Bowles}\ \emph {et~al.}(2024)\citenamefont {Bowles}, \citenamefont {Ahmed},\ and\ \citenamefont {Schuld}}]{bowles2024}%
  \BibitemOpen
  \bibfield  {author} {\bibinfo {author} {\bibfnamefont {J.}~\bibnamefont {Bowles}}, \bibinfo {author} {\bibfnamefont {S.}~\bibnamefont {Ahmed}},\ and\ \bibinfo {author} {\bibfnamefont {M.}~\bibnamefont {Schuld}},\ }\bibfield  {title} {\bibinfo {title} {Better than classical? the subtle art of benchmarking quantum machine learning models},\ }\href {https://arxiv.org/abs/2403.07059} {\bibfield  {journal} {\bibinfo  {journal} {arXiv:2403.07059}\ } (\bibinfo {year} {2024})}\BibitemShut {NoStop}%
\bibitem [{\citenamefont {Tanner}\ \emph {et~al.}(2026)\citenamefont {Tanner}, \citenamefont {Kam},\ and\ \citenamefont {Wang}}]{tanner2026}%
  \BibitemOpen
  \bibfield  {author} {\bibinfo {author} {\bibfnamefont {J.}~\bibnamefont {Tanner}}, \bibinfo {author} {\bibfnamefont {C.-F.}\ \bibnamefont {Kam}},\ and\ \bibinfo {author} {\bibfnamefont {J.}~\bibnamefont {Wang}},\ }\bibfield  {title} {\bibinfo {title} {Non-variational supervised quantum kernel methods: a review},\ }\href {https://arxiv.org/abs/2604.07896} {\bibfield  {journal} {\bibinfo  {journal} {arXiv:2604.07896}\ } (\bibinfo {year} {2026})}\BibitemShut {NoStop}%
\bibitem [{\citenamefont {Repetto}\ \emph {et~al.}(2026)\citenamefont {Repetto}, \citenamefont {Melchionna},\ and\ \citenamefont {D'Aurizio}}]{repetto2026}%
  \BibitemOpen
  \bibfield  {author} {\bibinfo {author} {\bibfnamefont {V.}~\bibnamefont {Repetto}}, \bibinfo {author} {\bibfnamefont {S.}~\bibnamefont {Melchionna}},\ and\ \bibinfo {author} {\bibfnamefont {R.}~\bibnamefont {D'Aurizio}},\ }\bibfield  {title} {\bibinfo {title} {Expressivity of {IQP} feature-map quantum kernels via reproducing kernel {Hilbert} spaces},\ }\href {https://arxiv.org/abs/2610.23692} {\bibfield  {journal} {\bibinfo  {journal} {arXiv:2610.23692}\ } (\bibinfo {year} {2026})}\BibitemShut {NoStop}%
\bibitem [{\citenamefont {{Carrera Vazquez}}\ \emph {et~al.}(2026)\citenamefont {{Carrera Vazquez}}, \citenamefont {Egger},\ and\ \citenamefont {Woerner}}]{vazquez2026}%
  \BibitemOpen
  \bibfield  {author} {\bibinfo {author} {\bibfnamefont {A.}~\bibnamefont {{Carrera Vazquez}}}, \bibinfo {author} {\bibfnamefont {D.~J.}\ \bibnamefont {Egger}},\ and\ \bibinfo {author} {\bibfnamefont {S.}~\bibnamefont {Woerner}},\ }\bibfield  {title} {\bibinfo {title} {Efficient fourier-based linear combination of unitaries and applications in quantum optimization},\ }\href {https://arxiv.org/abs/2605.18985} {\bibfield  {journal} {\bibinfo  {journal} {arXiv:2605.18985}\ } (\bibinfo {year} {2026})}\BibitemShut {NoStop}%
\bibitem [{\citenamefont {{Stratonovich}}(1957)}]{Stratonovich1957}%
  \BibitemOpen
  \bibfield  {author} {\bibinfo {author} {\bibfnamefont {R.~L.}\ \bibnamefont {{Stratonovich}}},\ }\bibfield  {title} {\bibinfo {title} {{On a Method of Calculating Quantum Distribution Functions}},\ }\href@noop {} {\bibfield  {journal} {\bibinfo  {journal} {Soviet Physics Doklady}\ }\textbf {\bibinfo {volume} {2}},\ \bibinfo {pages} {416} (\bibinfo {year} {1957})}\BibitemShut {NoStop}%
\bibitem [{\citenamefont {Hubbard}(1959)}]{Hubbard1959}%
  \BibitemOpen
  \bibfield  {author} {\bibinfo {author} {\bibfnamefont {J.}~\bibnamefont {Hubbard}},\ }\bibfield  {title} {\bibinfo {title} {Calculation of partition functions},\ }\href {https://doi.org/10.1103/PhysRevLett.3.77} {\bibfield  {journal} {\bibinfo  {journal} {Phys. Rev. Lett.}\ }\textbf {\bibinfo {volume} {3}},\ \bibinfo {pages} {77} (\bibinfo {year} {1959})}\BibitemShut {NoStop}%
\bibitem [{\citenamefont {Chowdhury}\ and\ \citenamefont {Somma}(2017)}]{chowdhury2017}%
  \BibitemOpen
  \bibfield  {author} {\bibinfo {author} {\bibfnamefont {A.~N.}\ \bibnamefont {Chowdhury}}\ and\ \bibinfo {author} {\bibfnamefont {R.~D.}\ \bibnamefont {Somma}},\ }\bibfield  {title} {\bibinfo {title} {Quantum algorithms for {Gibbs} sampling and hitting-time estimation},\ }\href@noop {} {\bibfield  {journal} {\bibinfo  {journal} {Quantum Information and Computation}\ }\textbf {\bibinfo {volume} {17}},\ \bibinfo {pages} {0041} (\bibinfo {year} {2017})}\BibitemShut {NoStop}%
\bibitem [{\citenamefont {Taheridehkordi}\ \emph {et~al.}(2023)\citenamefont {Taheridehkordi}, \citenamefont {Schlipf}, \citenamefont {Sukurma}, \citenamefont {Humer}, \citenamefont {Grüneis},\ and\ \citenamefont {Kresse}}]{Taheridehkordi2023}%
  \BibitemOpen
  \bibfield  {author} {\bibinfo {author} {\bibfnamefont {A.}~\bibnamefont {Taheridehkordi}}, \bibinfo {author} {\bibfnamefont {M.}~\bibnamefont {Schlipf}}, \bibinfo {author} {\bibfnamefont {Z.}~\bibnamefont {Sukurma}}, \bibinfo {author} {\bibfnamefont {M.}~\bibnamefont {Humer}}, \bibinfo {author} {\bibfnamefont {A.}~\bibnamefont {Grüneis}},\ and\ \bibinfo {author} {\bibfnamefont {G.}~\bibnamefont {Kresse}},\ }\bibfield  {title} {\bibinfo {title} {Phaseless auxiliary field quantum monte carlo with projector-augmented wave method for solids},\ }\href {https://doi.org/10.1063/5.0156657} {\bibfield  {journal} {\bibinfo  {journal} {The Journal of Chemical Physics}\ }\textbf {\bibinfo {volume} {159}},\ \bibinfo {pages} {044109} (\bibinfo {year} {2023})}\BibitemShut {NoStop}%
\bibitem [{\citenamefont {Kitagawa}\ and\ \citenamefont {Ueda}(1993)}]{Kitagawa1993}%
  \BibitemOpen
  \bibfield  {author} {\bibinfo {author} {\bibfnamefont {M.}~\bibnamefont {Kitagawa}}\ and\ \bibinfo {author} {\bibfnamefont {M.}~\bibnamefont {Ueda}},\ }\bibfield  {title} {\bibinfo {title} {Squeezed spin states},\ }\href {https://doi.org/10.1103/PhysRevA.47.5138} {\bibfield  {journal} {\bibinfo  {journal} {Physical Review A}\ }\textbf {\bibinfo {volume} {47}},\ \bibinfo {pages} {5138} (\bibinfo {year} {1993})}\BibitemShut {NoStop}%
\bibitem [{\citenamefont {M{\o{}}lmer}\ and\ \citenamefont {S{\o{}}rensen}(1999)}]{Molmer1999}%
  \BibitemOpen
  \bibfield  {author} {\bibinfo {author} {\bibfnamefont {K.}~\bibnamefont {M{\o{}}lmer}}\ and\ \bibinfo {author} {\bibfnamefont {A.}~\bibnamefont {S{\o{}}rensen}},\ }\bibfield  {title} {\bibinfo {title} {Multiparticle entanglement of hot trapped ions},\ }\href {https://doi.org/10.1103/PhysRevLett.82.1835} {\bibfield  {journal} {\bibinfo  {journal} {Phys. Rev. Lett.}\ }\textbf {\bibinfo {volume} {82}},\ \bibinfo {pages} {1835} (\bibinfo {year} {1999})}\BibitemShut {NoStop}%
\bibitem [{\citenamefont {S{\o}rensen}\ and\ \citenamefont {M{\o}lmer}(1999)}]{Sorensen1999}%
  \BibitemOpen
  \bibfield  {author} {\bibinfo {author} {\bibfnamefont {A.}~\bibnamefont {S{\o}rensen}}\ and\ \bibinfo {author} {\bibfnamefont {K.}~\bibnamefont {M{\o}lmer}},\ }\bibfield  {title} {\bibinfo {title} {Quantum computation with ions in thermal motion},\ }\href {https://doi.org/10.1103/PhysRevLett.82.1971} {\bibfield  {journal} {\bibinfo  {journal} {Physical Review Letters}\ }\textbf {\bibinfo {volume} {82}},\ \bibinfo {pages} {1971} (\bibinfo {year} {1999})}\BibitemShut {NoStop}%
\bibitem [{\citenamefont {Pezz{\`e}}\ \emph {et~al.}(2018)\citenamefont {Pezz{\`e}}, \citenamefont {Smerzi}, \citenamefont {Oberthaler}, \citenamefont {Schmied},\ and\ \citenamefont {Treutlein}}]{Pezze2018}%
  \BibitemOpen
  \bibfield  {author} {\bibinfo {author} {\bibfnamefont {L.}~\bibnamefont {Pezz{\`e}}}, \bibinfo {author} {\bibfnamefont {A.}~\bibnamefont {Smerzi}}, \bibinfo {author} {\bibfnamefont {M.~K.}\ \bibnamefont {Oberthaler}}, \bibinfo {author} {\bibfnamefont {R.}~\bibnamefont {Schmied}},\ and\ \bibinfo {author} {\bibfnamefont {P.}~\bibnamefont {Treutlein}},\ }\bibfield  {title} {\bibinfo {title} {Quantum metrology with nonclassical states of atomic ensembles},\ }\href {https://doi.org/10.1103/RevModPhys.90.035005} {\bibfield  {journal} {\bibinfo  {journal} {Reviews of Modern Physics}\ }\textbf {\bibinfo {volume} {90}},\ \bibinfo {pages} {035005} (\bibinfo {year} {2018})}\BibitemShut {NoStop}%
\bibitem [{\citenamefont {Recio-Armengol}\ \emph {et~al.}(2026)\citenamefont {Recio-Armengol}, \citenamefont {Ahmed},\ and\ \citenamefont {Bowles}}]{recioarmengol2026}%
  \BibitemOpen
  \bibfield  {author} {\bibinfo {author} {\bibfnamefont {E.}~\bibnamefont {Recio-Armengol}}, \bibinfo {author} {\bibfnamefont {S.}~\bibnamefont {Ahmed}},\ and\ \bibinfo {author} {\bibfnamefont {J.}~\bibnamefont {Bowles}},\ }\bibfield  {title} {\bibinfo {title} {Train on classical, deploy on quantum: scaling generative quantum machine learning to a thousand qubits},\ }\href {https://arxiv.org/abs/2503.02934} {\bibfield  {journal} {\bibinfo  {journal} {arXiv:2503.02934}\ } (\bibinfo {year} {2026})}\BibitemShut {NoStop}%
\bibitem [{\citenamefont {{Van den Nest}}(2010)}]{nest2010}%
  \BibitemOpen
  \bibfield  {author} {\bibinfo {author} {\bibfnamefont {M.}~\bibnamefont {{Van den Nest}}},\ }\bibfield  {title} {\bibinfo {title} {Simulating quantum computers with probabilistic methods},\ }\href {https://arxiv.org/abs/0911.1624} {\bibfield  {journal} {\bibinfo  {journal} {arXiv:0911.1624}\ } (\bibinfo {year} {2010})}\BibitemShut {NoStop}%
\bibitem [{\citenamefont {Tekeli}(2026)}]{tekeli2026}%
  \BibitemOpen
  \bibfield  {author} {\bibinfo {author} {\bibfnamefont {E.}~\bibnamefont {Tekeli}},\ }\bibfield  {title} {\bibinfo {title} {The zz feature map induces a signless laplacian metric: a closed-form classical surrogate for quantum kernel regression},\ }\href {https://arxiv.org/abs/2608.29422} {\bibfield  {journal} {\bibinfo  {journal} {arXiv:2608.29422}\ } (\bibinfo {year} {2026})}\BibitemShut {NoStop}%
\bibitem [{\citenamefont {Wallman}\ and\ \citenamefont {Emerson}(2016)}]{Wallman2016}%
  \BibitemOpen
  \bibfield  {author} {\bibinfo {author} {\bibfnamefont {J.~J.}\ \bibnamefont {Wallman}}\ and\ \bibinfo {author} {\bibfnamefont {J.}~\bibnamefont {Emerson}},\ }\bibfield  {title} {\bibinfo {title} {Noise tailoring for scalable quantum computation via randomized compiling},\ }\href {https://doi.org/10.1103/PhysRevA.94.052325} {\bibfield  {journal} {\bibinfo  {journal} {Phys. Rev. A}\ }\textbf {\bibinfo {volume} {94}},\ \bibinfo {pages} {052325} (\bibinfo {year} {2016})}\BibitemShut {NoStop}%
\bibitem [{\citenamefont {Huang}\ \emph {et~al.}(2020)\citenamefont {Huang}, \citenamefont {Kueng},\ and\ \citenamefont {Preskill}}]{Huang2020}%
  \BibitemOpen
  \bibfield  {author} {\bibinfo {author} {\bibfnamefont {H.-Y.}\ \bibnamefont {Huang}}, \bibinfo {author} {\bibfnamefont {R.}~\bibnamefont {Kueng}},\ and\ \bibinfo {author} {\bibfnamefont {J.}~\bibnamefont {Preskill}},\ }\bibfield  {title} {\bibinfo {title} {Predicting many properties of a quantum system from very few measurements},\ }\href {https://doi.org/10.1038/s41567-020-0932-7} {\bibfield  {journal} {\bibinfo  {journal} {Nature Physics}\ }\textbf {\bibinfo {volume} {16}},\ \bibinfo {pages} {1050} (\bibinfo {year} {2020})}\BibitemShut {NoStop}%
\bibitem [{\citenamefont {Paini}\ and\ \citenamefont {Kalev}(2019)}]{paini2019}%
  \BibitemOpen
  \bibfield  {author} {\bibinfo {author} {\bibfnamefont {M.}~\bibnamefont {Paini}}\ and\ \bibinfo {author} {\bibfnamefont {A.}~\bibnamefont {Kalev}},\ }\bibfield  {title} {\bibinfo {title} {An approximate description of quantum states},\ }\href {https://arxiv.org/abs/1910.10543} {\bibfield  {journal} {\bibinfo  {journal} {arXiv:1910.10543}\ } (\bibinfo {year} {2019})}\BibitemShut {NoStop}%
\bibitem [{\citenamefont {Morris}\ and\ \citenamefont {Dakić}(2020)}]{morris2020}%
  \BibitemOpen
  \bibfield  {author} {\bibinfo {author} {\bibfnamefont {J.}~\bibnamefont {Morris}}\ and\ \bibinfo {author} {\bibfnamefont {B.}~\bibnamefont {Dakić}},\ }\bibfield  {title} {\bibinfo {title} {Selective quantum state tomography},\ }\href {https://arxiv.org/abs/1909.05880} {\bibfield  {journal} {\bibinfo  {journal} {arXiv:1909.05880}\ } (\bibinfo {year} {2020})}\BibitemShut {NoStop}%
\bibitem [{\citenamefont {Elben}\ \emph {et~al.}(2023)\citenamefont {Elben}, \citenamefont {Flammia}, \citenamefont {Huang}, \citenamefont {Kueng}, \citenamefont {Preskill}, \citenamefont {Vermersch},\ and\ \citenamefont {Zoller}}]{Elben2023}%
  \BibitemOpen
  \bibfield  {author} {\bibinfo {author} {\bibfnamefont {A.}~\bibnamefont {Elben}}, \bibinfo {author} {\bibfnamefont {S.~T.}\ \bibnamefont {Flammia}}, \bibinfo {author} {\bibfnamefont {H.-Y.}\ \bibnamefont {Huang}}, \bibinfo {author} {\bibfnamefont {R.}~\bibnamefont {Kueng}}, \bibinfo {author} {\bibfnamefont {J.}~\bibnamefont {Preskill}}, \bibinfo {author} {\bibfnamefont {B.}~\bibnamefont {Vermersch}},\ and\ \bibinfo {author} {\bibfnamefont {P.}~\bibnamefont {Zoller}},\ }\bibfield  {title} {\bibinfo {title} {The randomized measurement toolbox},\ }\href {https://doi.org/10.1038/s42254-022-00535-2} {\bibfield  {journal} {\bibinfo  {journal} {Nature Reviews Physics}\ }\textbf {\bibinfo {volume} {5}},\ \bibinfo {pages} {9} (\bibinfo {year} {2023})}\BibitemShut {NoStop}%
\bibitem [{\citenamefont {Campbell}(2019)}]{Campbell2019}%
  \BibitemOpen
  \bibfield  {author} {\bibinfo {author} {\bibfnamefont {E.}~\bibnamefont {Campbell}},\ }\bibfield  {title} {\bibinfo {title} {Random compiler for fast hamiltonian simulation},\ }\href {https://doi.org/10.1103/PhysRevLett.123.070503} {\bibfield  {journal} {\bibinfo  {journal} {Phys. Rev. Lett.}\ }\textbf {\bibinfo {volume} {123}},\ \bibinfo {pages} {070503} (\bibinfo {year} {2019})}\BibitemShut {NoStop}%
\bibitem [{\citenamefont {Chen}\ \emph {et~al.}(2021)\citenamefont {Chen}, \citenamefont {Huang}, \citenamefont {Kueng},\ and\ \citenamefont {Tropp}}]{chen2021}%
  \BibitemOpen
  \bibfield  {author} {\bibinfo {author} {\bibfnamefont {C.-F.}\ \bibnamefont {Chen}}, \bibinfo {author} {\bibfnamefont {H.-Y.}\ \bibnamefont {Huang}}, \bibinfo {author} {\bibfnamefont {R.}~\bibnamefont {Kueng}},\ and\ \bibinfo {author} {\bibfnamefont {J.~A.}\ \bibnamefont {Tropp}},\ }\bibfield  {title} {\bibinfo {title} {Concentration for random product formulas},\ }\href {https://doi.org/10.1103/PRXQuantum.2.040305} {\bibfield  {journal} {\bibinfo  {journal} {PRX Quantum}\ }\textbf {\bibinfo {volume} {2}},\ \bibinfo {pages} {040305} (\bibinfo {year} {2021})}\BibitemShut {NoStop}%
\bibitem [{\citenamefont {Javadi-Abhari}\ \emph {et~al.}(2024)\citenamefont {Javadi-Abhari}, \citenamefont {Treinish}, \citenamefont {Krsulich}, \citenamefont {Wood}, \citenamefont {Lishman}, \citenamefont {Gacon}, \citenamefont {Martiel}, \citenamefont {Nation}, \citenamefont {Bishop}, \citenamefont {Cross}, \citenamefont {Johnson},\ and\ \citenamefont {Gambetta}}]{javadiabhari2024}%
  \BibitemOpen
  \bibfield  {author} {\bibinfo {author} {\bibfnamefont {A.}~\bibnamefont {Javadi-Abhari}}, \bibinfo {author} {\bibfnamefont {M.}~\bibnamefont {Treinish}}, \bibinfo {author} {\bibfnamefont {K.}~\bibnamefont {Krsulich}}, \bibinfo {author} {\bibfnamefont {C.~J.}\ \bibnamefont {Wood}}, \bibinfo {author} {\bibfnamefont {J.}~\bibnamefont {Lishman}}, \bibinfo {author} {\bibfnamefont {J.}~\bibnamefont {Gacon}}, \bibinfo {author} {\bibfnamefont {S.}~\bibnamefont {Martiel}}, \bibinfo {author} {\bibfnamefont {P.~D.}\ \bibnamefont {Nation}}, \bibinfo {author} {\bibfnamefont {L.~S.}\ \bibnamefont {Bishop}}, \bibinfo {author} {\bibfnamefont {A.~W.}\ \bibnamefont {Cross}}, \bibinfo {author} {\bibfnamefont {B.~R.}\ \bibnamefont {Johnson}},\ and\ \bibinfo {author} {\bibfnamefont {J.~M.}\ \bibnamefont {Gambetta}},\ }\bibfield  {title} {\bibinfo {title} {Quantum computing with qiskit},\ }\href {https://arxiv.org/abs/2405.08810} {\bibfield  {journal} {\bibinfo  {journal} {arXiv:2405.08810}\ } (\bibinfo {year}
  {2024})}\BibitemShut {NoStop}%
\bibitem [{\citenamefont {Bergholm}\ \emph {et~al.}(2022)\citenamefont {Bergholm} \emph {et~al.}}]{bergholm2022}%
  \BibitemOpen
  \bibfield  {author} {\bibinfo {author} {\bibfnamefont {V.}~\bibnamefont {Bergholm}} \emph {et~al.},\ }\bibfield  {title} {\bibinfo {title} {Pennylane: Automatic differentiation of hybrid quantum-classical computations},\ }\href {https://arxiv.org/abs/1811.04968} {\bibfield  {journal} {\bibinfo  {journal} {arXiv:1811.04968}\ } (\bibinfo {year} {2022})}\BibitemShut {NoStop}%
\bibitem [{\citenamefont {{IBM / Qiskit}}(2026{\natexlab{b}})}]{qiskitPauli}%
  \BibitemOpen
  \bibfield  {author} {\bibinfo {author} {\bibnamefont {{IBM / Qiskit}}},\ }\href {https://quantum.cloud.ibm.com/docs/en/api/qiskit/qiskit.circuit.library.pauli_feature_map} {\bibinfo {title} {qiskit.circuit.library.pauli\_feature\_map, qiskit sdk 2.6.2 documentation}} (\bibinfo {year} {2026}{\natexlab{b}}),\ \bibinfo {note} {accessed 15 December 2026}\BibitemShut {NoStop}%
\bibitem [{Rep(2026)}]{Repo}%
  \BibitemOpen
  \href {https://github.com/QUICK-JKU/FB-LCU_for_QKMs} {\bibinfo {title} {Repository: Efficient classical simulation of quantum kernels based on instantaneous quantum polynomial embeddings}},\ \bibinfo {howpublished} {GitHub repository} (\bibinfo {year} {2026})\BibitemShut {NoStop}%
\bibitem [{\citenamefont {Shastry}\ \emph {et~al.}(2023)\citenamefont {Shastry}, \citenamefont {Jayakumar}, \citenamefont {Patel},\ and\ \citenamefont {Bhattacharyya}}]{Shastry_2023}%
  \BibitemOpen
  \bibfield  {author} {\bibinfo {author} {\bibfnamefont {A.}~\bibnamefont {Shastry}}, \bibinfo {author} {\bibfnamefont {A.}~\bibnamefont {Jayakumar}}, \bibinfo {author} {\bibfnamefont {A.}~\bibnamefont {Patel}},\ and\ \bibinfo {author} {\bibfnamefont {C.}~\bibnamefont {Bhattacharyya}},\ }\bibfield  {title} {\bibinfo {title} {Shot-frugal and robust quantum kernel classifiers},\ }\href {https://arxiv.org/abs/2210.06971} {\bibfield  {journal} {\bibinfo  {journal} {arXiv:2210.06971}\ } (\bibinfo {year} {2023})}\BibitemShut {NoStop}%
\bibitem [{\citenamefont {Germain}\ \emph {et~al.}(2026)\citenamefont {Germain}, \citenamefont {Goldweber}, \citenamefont {Rodriguez},\ and\ \citenamefont {Rhinehardt}}]{Germain_2026}%
  \BibitemOpen
  \bibfield  {author} {\bibinfo {author} {\bibfnamefont {D.~R.}\ \bibnamefont {Germain}}, \bibinfo {author} {\bibfnamefont {B.}~\bibnamefont {Goldweber}}, \bibinfo {author} {\bibfnamefont {K.~J.}\ \bibnamefont {Rodriguez}},\ and\ \bibinfo {author} {\bibfnamefont {K.}~\bibnamefont {Rhinehardt}},\ }\bibfield  {title} {\bibinfo {title} {Resource-efficient fidelity quantum kernel methods for one-class anomaly detection},\ }\href {https://arxiv.org/abs/2610.04190} {\bibfield  {journal} {\bibinfo  {journal} {arXiv:2610.04190}\ } (\bibinfo {year} {2026})}\BibitemShut {NoStop}%
\bibitem [{\citenamefont {Ransford}\ \emph {et~al.}(2026)\citenamefont {Ransford}, \citenamefont {Allman}, \citenamefont {Arkinstall} \emph {et~al.}}]{Ransford2026}%
  \BibitemOpen
  \bibfield  {author} {\bibinfo {author} {\bibfnamefont {A.}~\bibnamefont {Ransford}}, \bibinfo {author} {\bibfnamefont {M.~S.}\ \bibnamefont {Allman}}, \bibinfo {author} {\bibfnamefont {J.}~\bibnamefont {Arkinstall}}, \emph {et~al.},\ }\bibfield  {title} {\bibinfo {title} {A 98-qubit trapped-ion quantum computer with all-to-all connectivity},\ }\bibfield  {journal} {\bibinfo  {journal} {Nature}\ }\href {https://doi.org/10.1038/s41586-026-10676-4} {10.1038/s41586-026-10676-4} (\bibinfo {year} {2026})\BibitemShut {NoStop}%
\bibitem [{\citenamefont {Marciniak}\ \emph {et~al.}(2022)\citenamefont {Marciniak}, \citenamefont {Feldker}, \citenamefont {Pogorelov}, \citenamefont {Kaubruegger}, \citenamefont {Vasilyev}, \citenamefont {van Bijnen}, \citenamefont {Schindler}, \citenamefont {Zoller}, \citenamefont {Blatt},\ and\ \citenamefont {Monz}}]{Marciniak2022}%
  \BibitemOpen
  \bibfield  {author} {\bibinfo {author} {\bibfnamefont {C.~D.}\ \bibnamefont {Marciniak}}, \bibinfo {author} {\bibfnamefont {T.}~\bibnamefont {Feldker}}, \bibinfo {author} {\bibfnamefont {I.}~\bibnamefont {Pogorelov}}, \bibinfo {author} {\bibfnamefont {R.}~\bibnamefont {Kaubruegger}}, \bibinfo {author} {\bibfnamefont {D.~V.}\ \bibnamefont {Vasilyev}}, \bibinfo {author} {\bibfnamefont {R.}~\bibnamefont {van Bijnen}}, \bibinfo {author} {\bibfnamefont {P.}~\bibnamefont {Schindler}}, \bibinfo {author} {\bibfnamefont {P.}~\bibnamefont {Zoller}}, \bibinfo {author} {\bibfnamefont {R.}~\bibnamefont {Blatt}},\ and\ \bibinfo {author} {\bibfnamefont {T.}~\bibnamefont {Monz}},\ }\bibfield  {title} {\bibinfo {title} {Optimal metrology with programmable quantum sensors},\ }\href {https://doi.org/10.1038/s41586-022-04435-4} {\bibfield  {journal} {\bibinfo  {journal} {Nature}\ }\textbf {\bibinfo {volume} {603}},\ \bibinfo {pages} {604} (\bibinfo {year} {2022})}\BibitemShut {NoStop}%
\bibitem [{\citenamefont {Pescoller}\ \emph {et~al.}(2026)\citenamefont {Pescoller}, \citenamefont {Beltr{\'a}n-Romero}, \citenamefont {Egginger}, \citenamefont {Jungwirth}, \citenamefont {Zanetti}, \citenamefont {Hornof}, \citenamefont {Seifner}, \citenamefont {B{\ifmmode \check{r}\else \v{r}\fi{}}ezinov{\'a}}, \citenamefont {Haslinger}, \citenamefont {Juffmann}, \citenamefont {Kofler}, \citenamefont {R{\"a}tzel},\ and\ \citenamefont {Schindler}}]{Pescoller2026}%
  \BibitemOpen
  \bibfield  {author} {\bibinfo {author} {\bibfnamefont {E.}~\bibnamefont {Pescoller}}, \bibinfo {author} {\bibfnamefont {S.}~\bibnamefont {Beltr{\'a}n-Romero}}, \bibinfo {author} {\bibfnamefont {S.}~\bibnamefont {Egginger}}, \bibinfo {author} {\bibfnamefont {N.}~\bibnamefont {Jungwirth}}, \bibinfo {author} {\bibfnamefont {M.}~\bibnamefont {Zanetti}}, \bibinfo {author} {\bibfnamefont {D.}~\bibnamefont {Hornof}}, \bibinfo {author} {\bibfnamefont {M.~S.}\ \bibnamefont {Seifner}}, \bibinfo {author} {\bibfnamefont {I.}~\bibnamefont {B{\ifmmode \check{r}\else \v{r}\fi{}}ezinov{\'a}}}, \bibinfo {author} {\bibfnamefont {P.}~\bibnamefont {Haslinger}}, \bibinfo {author} {\bibfnamefont {T.}~\bibnamefont {Juffmann}}, \bibinfo {author} {\bibfnamefont {J.}~\bibnamefont {Kofler}}, \bibinfo {author} {\bibfnamefont {D.}~\bibnamefont {R{\"a}tzel}},\ and\ \bibinfo {author} {\bibfnamefont {P.}~\bibnamefont {Schindler}},\ }\bibfield  {title} {\bibinfo {title} {Coupling free electrons to a trapped-ion quantum computer},\ }\href
  {https://doi.org/10.1103/w6t7-9txs} {\bibfield  {journal} {\bibinfo  {journal} {Phys. Rev. Lett.}\ }\textbf {\bibinfo {volume} {137}},\ \bibinfo {pages} {150804} (\bibinfo {year} {2026})}\BibitemShut {NoStop}%
\bibitem [{\citenamefont {Farhi}\ \emph {et~al.}(2014)\citenamefont {Farhi}, \citenamefont {Goldstone},\ and\ \citenamefont {Gutmann}}]{Farhi_2014}%
  \BibitemOpen
  \bibfield  {author} {\bibinfo {author} {\bibfnamefont {E.}~\bibnamefont {Farhi}}, \bibinfo {author} {\bibfnamefont {J.}~\bibnamefont {Goldstone}},\ and\ \bibinfo {author} {\bibfnamefont {S.}~\bibnamefont {Gutmann}},\ }\bibfield  {title} {\bibinfo {title} {A quantum approximate optimization algorithm},\ }\href {https://arxiv.org/abs/1411.4028} {\bibfield  {journal} {\bibinfo  {journal} {arXiv:1411.4028}\ } (\bibinfo {year} {2014})}\BibitemShut {NoStop}%
\bibitem [{\citenamefont {Foucart}\ and\ \citenamefont {Rauhut}(2013)}]{Rauhut2013}%
  \BibitemOpen
  \bibfield  {author} {\bibinfo {author} {\bibfnamefont {S.}~\bibnamefont {Foucart}}\ and\ \bibinfo {author} {\bibfnamefont {H.}~\bibnamefont {Rauhut}},\ }\href {https://books.google.at/books?id=zb28BAAAQBAJ} {\emph {\bibinfo {title} {A Mathematical Introduction to Compressive Sensing}}},\ Applied and Numerical Harmonic Analysis\ (\bibinfo  {publisher} {Springer New York},\ \bibinfo {year} {2013})\BibitemShut {NoStop}%
\bibitem [{\citenamefont {Bellman}(1966)}]{Bellman1966}%
  \BibitemOpen
  \bibfield  {author} {\bibinfo {author} {\bibfnamefont {R.}~\bibnamefont {Bellman}},\ }\bibfield  {title} {\bibinfo {title} {Dynamic programming},\ }\href {https://doi.org/10.1126/science.153.3731.34} {\bibfield  {journal} {\bibinfo  {journal} {Science}\ }\textbf {\bibinfo {volume} {153}},\ \bibinfo {pages} {34} (\bibinfo {year} {1966})}\BibitemShut {NoStop}%
\bibitem [{\citenamefont {Wilde}(2017)}]{Wilde_2017}%
  \BibitemOpen
  \bibfield  {author} {\bibinfo {author} {\bibfnamefont {M.~M.}\ \bibnamefont {Wilde}},\ }\href@noop {} {\emph {\bibinfo {title} {Quantum {Information} {Theory}}}},\ \bibinfo {edition} {2nd}\ ed.\ (\bibinfo  {publisher} {Cambridge University Press},\ \bibinfo {year} {2017})\BibitemShut {NoStop}%
\bibitem [{\citenamefont {Dagum}\ and\ \citenamefont {Menon}(1998)}]{Dagum_1998}%
  \BibitemOpen
  \bibfield  {author} {\bibinfo {author} {\bibfnamefont {L.}~\bibnamefont {Dagum}}\ and\ \bibinfo {author} {\bibfnamefont {R.}~\bibnamefont {Menon}},\ }\bibfield  {title} {\bibinfo {title} {{OpenMP}: an industry standard {API} for shared-memory programming},\ }\href {https://doi.org/10.1109/99.660313} {\bibfield  {journal} {\bibinfo  {journal} {IEEE Computational Science and Engineering}\ }\textbf {\bibinfo {volume} {5}},\ \bibinfo {pages} {46} (\bibinfo {year} {1998})}\BibitemShut {NoStop}%
\bibitem [{\citenamefont {{IBM Quantum}}(2026{\natexlab{a}})}]{IBMQuantum_2026}%
  \BibitemOpen
  \bibfield  {author} {\bibinfo {author} {\bibnamefont {{IBM Quantum}}},\ }\href {https://quantum.cloud.ibm.com/} {\bibinfo {title} {{IBM} {Quantum} platform}} (\bibinfo {year} {2026}{\natexlab{a}}),\ \bibinfo {note} {accessed 15 December 2026}\BibitemShut {NoStop}%
\bibitem [{\citenamefont {{IBM Quantum}}(2026{\natexlab{b}})}]{Qiskit_2026_initialization}%
  \BibitemOpen
  \bibfield  {author} {\bibinfo {author} {\bibnamefont {{IBM Quantum}}},\ }\href {https://quantum.cloud.ibm.com/docs/en/ibm-quantum-compute/repetition-rate-execution} {\bibinfo {title} {Documentation on ``{Qubit} initialization''}} (\bibinfo {year} {2026}{\natexlab{b}}),\ \bibinfo {note} {accessed 15 December 2026}\BibitemShut {NoStop}%
\bibitem [{\citenamefont {Pedregosa}\ \emph {et~al.}(2011)\citenamefont {Pedregosa}, \citenamefont {Varoquaux}, \citenamefont {Gramfort}, \citenamefont {Michel}, \citenamefont {Thirion}, \citenamefont {Grisel}, \citenamefont {Blondel}, \citenamefont {Prettenhofer}, \citenamefont {Weiss}, \citenamefont {Dubourg}, \citenamefont {Vanderplas}, \citenamefont {Passos}, \citenamefont {Cournapeau}, \citenamefont {Brucher}, \citenamefont {Perrot},\ and\ \citenamefont {Duchesnay}}]{Scikit_2011}%
  \BibitemOpen
  \bibfield  {author} {\bibinfo {author} {\bibfnamefont {F.}~\bibnamefont {Pedregosa}}, \bibinfo {author} {\bibfnamefont {G.}~\bibnamefont {Varoquaux}}, \bibinfo {author} {\bibfnamefont {A.}~\bibnamefont {Gramfort}}, \bibinfo {author} {\bibfnamefont {V.}~\bibnamefont {Michel}}, \bibinfo {author} {\bibfnamefont {B.}~\bibnamefont {Thirion}}, \bibinfo {author} {\bibfnamefont {O.}~\bibnamefont {Grisel}}, \bibinfo {author} {\bibfnamefont {M.}~\bibnamefont {Blondel}}, \bibinfo {author} {\bibfnamefont {P.}~\bibnamefont {Prettenhofer}}, \bibinfo {author} {\bibfnamefont {R.}~\bibnamefont {Weiss}}, \bibinfo {author} {\bibfnamefont {V.}~\bibnamefont {Dubourg}}, \bibinfo {author} {\bibfnamefont {J.}~\bibnamefont {Vanderplas}}, \bibinfo {author} {\bibfnamefont {A.}~\bibnamefont {Passos}}, \bibinfo {author} {\bibfnamefont {D.}~\bibnamefont {Cournapeau}}, \bibinfo {author} {\bibfnamefont {M.}~\bibnamefont {Brucher}}, \bibinfo {author} {\bibfnamefont {M.}~\bibnamefont {Perrot}},\ and\ \bibinfo {author} {\bibfnamefont
  {E.}~\bibnamefont {Duchesnay}},\ }\bibfield  {title} {\bibinfo {title} {Scikit-learn: {Machine} {Learning} in {Python}},\ }\href@noop {} {\bibfield  {journal} {\bibinfo  {journal} {J. Mach. Learn. Res.}\ }\textbf {\bibinfo {volume} {12}},\ \bibinfo {pages} {2825} (\bibinfo {year} {2011})}\BibitemShut {NoStop}%
\bibitem [{\citenamefont {Lecun}\ \emph {et~al.}(1998)\citenamefont {Lecun}, \citenamefont {Bottou}, \citenamefont {Bengio},\ and\ \citenamefont {Haffner}}]{Lecun_1998}%
  \BibitemOpen
  \bibfield  {author} {\bibinfo {author} {\bibfnamefont {Y.}~\bibnamefont {Lecun}}, \bibinfo {author} {\bibfnamefont {L.}~\bibnamefont {Bottou}}, \bibinfo {author} {\bibfnamefont {Y.}~\bibnamefont {Bengio}},\ and\ \bibinfo {author} {\bibfnamefont {P.}~\bibnamefont {Haffner}},\ }\bibfield  {title} {\bibinfo {title} {Gradient-based learning applied to document recognition},\ }\href {https://doi.org/10.1109/5.726791} {\bibfield  {journal} {\bibinfo  {journal} {Proceedings of the IEEE}\ }\textbf {\bibinfo {volume} {86}},\ \bibinfo {pages} {2278} (\bibinfo {year} {1998})}\BibitemShut {NoStop}%
\bibitem [{\citenamefont {Xiao}\ \emph {et~al.}(2017)\citenamefont {Xiao}, \citenamefont {Rasul},\ and\ \citenamefont {Vollgraf}}]{Xiao_2017}%
  \BibitemOpen
  \bibfield  {author} {\bibinfo {author} {\bibfnamefont {H.}~\bibnamefont {Xiao}}, \bibinfo {author} {\bibfnamefont {K.}~\bibnamefont {Rasul}},\ and\ \bibinfo {author} {\bibfnamefont {R.}~\bibnamefont {Vollgraf}},\ }\bibfield  {title} {\bibinfo {title} {Fashion-mnist: a novel image dataset for benchmarking machine learning algorithms},\ }\href {https://arxiv.org/abs/1708.07747} {\bibfield  {journal} {\bibinfo  {journal} {arXiv:1708.07747}\ } (\bibinfo {year} {2017})}\BibitemShut {NoStop}%
\bibitem [{\citenamefont {Clanuwat}\ \emph {et~al.}(2018)\citenamefont {Clanuwat}, \citenamefont {Bober-Irizar}, \citenamefont {Kitamoto}, \citenamefont {Lamb}, \citenamefont {Yamamoto},\ and\ \citenamefont {Ha}}]{Clanuwat_2018}%
  \BibitemOpen
  \bibfield  {author} {\bibinfo {author} {\bibfnamefont {T.}~\bibnamefont {Clanuwat}}, \bibinfo {author} {\bibfnamefont {M.}~\bibnamefont {Bober-Irizar}}, \bibinfo {author} {\bibfnamefont {A.}~\bibnamefont {Kitamoto}}, \bibinfo {author} {\bibfnamefont {A.}~\bibnamefont {Lamb}}, \bibinfo {author} {\bibfnamefont {K.}~\bibnamefont {Yamamoto}},\ and\ \bibinfo {author} {\bibfnamefont {D.}~\bibnamefont {Ha}},\ }\bibfield  {title} {\bibinfo {title} {Deep {Learning} for {Classical} {Japanese} {Literature}},\ }\href {https://arxiv.org/abs/1812.01718} {\bibfield  {journal} {\bibinfo  {journal} {arXiv:1812.01718}\ } (\bibinfo {year} {2018})}\BibitemShut {NoStop}%
\bibitem [{\citenamefont {{The PLAsTiCC team}}\ \emph {et~al.}(2018)\citenamefont {{The PLAsTiCC team}}, \citenamefont {{Allam Jr.}}, \citenamefont {Bahmanyar}, \citenamefont {Biswas}, \citenamefont {Dai}, \citenamefont {Galbany}, \citenamefont {Hložek}, \citenamefont {Ishida}, \citenamefont {Jha}, \citenamefont {Jones} \emph {et~al.}}]{Plasticc_2018}%
  \BibitemOpen
  \bibfield  {author} {\bibinfo {author} {\bibnamefont {{The PLAsTiCC team}}}, \bibinfo {author} {\bibfnamefont {T.}~\bibnamefont {{Allam Jr.}}}, \bibinfo {author} {\bibfnamefont {A.}~\bibnamefont {Bahmanyar}}, \bibinfo {author} {\bibfnamefont {R.}~\bibnamefont {Biswas}}, \bibinfo {author} {\bibfnamefont {M.}~\bibnamefont {Dai}}, \bibinfo {author} {\bibfnamefont {L.}~\bibnamefont {Galbany}}, \bibinfo {author} {\bibfnamefont {R.}~\bibnamefont {Hložek}}, \bibinfo {author} {\bibfnamefont {E.~E.~O.}\ \bibnamefont {Ishida}}, \bibinfo {author} {\bibfnamefont {S.~W.}\ \bibnamefont {Jha}}, \bibinfo {author} {\bibfnamefont {D.~O.}\ \bibnamefont {Jones}}, \emph {et~al.},\ }\bibfield  {title} {\bibinfo {title} {The photometric lsst astronomical time-series classification challenge (plasticc): Data set},\ }\href {https://arxiv.org/abs/1810.00001} {\bibfield  {journal} {\bibinfo  {journal} {arXiv:1810.00001}\ } (\bibinfo {year} {2018})}\BibitemShut {NoStop}%
\bibitem [{\citenamefont {Hubregtsen}\ \emph {et~al.}(2022)\citenamefont {Hubregtsen}, \citenamefont {Wierichs}, \citenamefont {Gil-Fuster}, \citenamefont {Derks}, \citenamefont {Faehrmann},\ and\ \citenamefont {Meyer}}]{Hubregtsen_2022}%
  \BibitemOpen
  \bibfield  {author} {\bibinfo {author} {\bibfnamefont {T.}~\bibnamefont {Hubregtsen}}, \bibinfo {author} {\bibfnamefont {D.}~\bibnamefont {Wierichs}}, \bibinfo {author} {\bibfnamefont {E.}~\bibnamefont {Gil-Fuster}}, \bibinfo {author} {\bibfnamefont {P.-J. H.~S.}\ \bibnamefont {Derks}}, \bibinfo {author} {\bibfnamefont {P.~K.}\ \bibnamefont {Faehrmann}},\ and\ \bibinfo {author} {\bibfnamefont {J.~J.}\ \bibnamefont {Meyer}},\ }\bibfield  {title} {\bibinfo {title} {Training quantum embedding kernels on near-term quantum computers},\ }\href {https://doi.org/10.1103/PhysRevA.106.042431} {\bibfield  {journal} {\bibinfo  {journal} {Phys. Rev. A}\ }\textbf {\bibinfo {volume} {106}},\ \bibinfo {pages} {042431} (\bibinfo {year} {2022})}\BibitemShut {NoStop}%
\bibitem [{\citenamefont {{Machine Learning Group, Université Libre de Bruxelles}}(2018)}]{ULBcredit_2018}%
  \BibitemOpen
  \bibfield  {author} {\bibinfo {author} {\bibnamefont {{Machine Learning Group, Université Libre de Bruxelles}}},\ }\href {https://www.kaggle.com/datasets/mlg-ulb/creditcardfraud} {\bibinfo {title} {Credit {Card} {Fraud} {Detection}}} (\bibinfo {year} {2018})\BibitemShut {NoStop}%
\end{thebibliography}%
\onecolumngrid
\appendix

\section{Detailed Explanation of Fourier-based LCUs}\label{app: FB LCU}

We will start this Appendix by proving Theorem~\ref{thm: FB LCU main text} constructively. Then, we will show that Theorem~\ref{thm: FB LCU main text} is a special case of a more general theorem that covers a much broader family of circuits addressable using Fourier-based LCU.
Then, we turn to cost functions of optimization problems. Whenever they map to Hamiltonians that admit the required form, Fourier-based LCU also affects them -- and downstream solution strategies such as the Quantum Approximate Optimization Algorithm (QAOA)~\cite{Farhi_2014, vazquez2026}.

\subsection{Proof of Theorem~\ref{thm: FB LCU main text}}\label{app: proof of thm 1}
Let us, for this proof, go from the computational basis states $\ket{\vct{b}}$ to the spin basis $\ket{\vct{s}}$, which is effectively just a renaming $\vct{s}=\vct{1}-2\vct{b}$.
For any data vector $\vct{x} \in \mathbb{R}^n$, we define the following layer of single-qubit $Z$-rotations:
\begin{align}
\exp \left( \mathrm{i}\, \vct{x} \cdot \vct{Z} \right) &= \exp \left( \mathrm{i} \sum_{i=1}^n x_i Z_i \right) = \sum_{\vct{s} \in \left\{ \pm 1 \right\}^n} | \vct{s} \rangle \langle \vct{s}| \exp \left( \mathrm{i} \sum_{i=1}^n x_i Z_i \right) | \vct{s} \rangle \langle \vct{s}| \nonumber\\
&= \sum_{\vct{s} \in \left\{ \pm 1 \right\}^n} \exp \left( \mathrm{i} \sum_{i=1}^n x_i s_i \right) | \vct{s} \rangle \langle \vct{s} | = \sum_{\vct{s} \in \left\{ \pm 1 \right\}^n} \exp \left( \mathrm{i}\, \vct{x} \cdot \vct{s} \right) | \vct{s} \rangle \langle \vct{s}|.
\end{align}
With the same notation, we obtain a similar expression (eigenvalue decomposition, computational basis expansion) for any layer $L(\vct{x} \!\cdot\! \vct{Z})$ that can be written as a function of $\vct{x} \!\cdot\! \vct{Z}$.
\begin{align}
 L(\vct{x} \!\cdot\! \vct{Z})
 = \sum_{\vct{s} \in \left\{ \pm 1\right\}^n}  L(\vct{x} \!\cdot\! \vct{s}) | \vct{s} \rangle \langle \vct{s}|.
\end{align}
Next, we require that each $\vct{x}$ has entries $x_i=\delta d_i$ on a grid $\delta \mathbb{Z}$ with fineness $\delta >0$.
That is, the values of this inner product $\vct{x} \!\cdot\! \vct{s}=\delta\,\vct{d} \!\cdot\! \vct{s}$ can only assume discrete values $\delta(M-2g)$ with $g\in\{0,\,1,\dots,M\}$, where we used $M = \frac{\| \vct{x} \|_{\ell_1}}{\delta}=\| \vct{d} \|_{\ell_1}$ and the fact that $M-\vct{d}\cdot\vct{s}=\sum_i|d_i|(1-\text{sign}(d_i)s_i)$ is even.
For fixed $\vct{s}$, we can therefore use a discrete Fourier transform (DFT) to rewrite $L(\vct{x} \!\cdot\! \vct{s})$ as a linear combination of $(M+1)$ DFT basis functions:
\begin{align}
 L(\vct{x} \!\cdot\! \vct{s})
 &=L(\delta\,\vct{d} \!\cdot\! \vct{s}) 
 = \sum_{g=0}^M  L(\delta(M-2g)) \mathbbm{1}\left\{M-2g=\vct{d} \!\cdot\! \vct{s}\right\}\nonumber\\
&= \sum_{g=0}^M L(\delta(M-2g)) \frac{1}{M+1} \sum_{m=0}^M \exp \left(- \mathrm{i}\frac{\pi\, m}{M+1}(M-2g) \right) \exp \left( \mathrm{i}\frac{\pi\, m}{M+1} \vct{d} \cdot \vct{s} \right) \nonumber\\
&= \frac{1}{M+1} \sum_{m=0}^M \left( \sum_{g=0}^M  L(\delta(M-2g)) \exp \left( - \mathrm{i}\frac{\pi\, m}{M+1} (M-2g) \right) \right) \exp \left( \mathrm{i}\frac{\pi\, m}{M+1} \vct{d} \cdot \vct{s} \right) \nonumber\\
&= \frac{1}{M+1} \sum_{m=0}^M c_m \exp \left( \mathrm{i} \frac{\pi\, m}{M+1} \vct{d} \cdot \vct{s} \right).
\end{align}
Note that in this text we use the indicator function $\mathbbm{1}\{a=b\}$, which is $1$ if $a=b$ and $0$ else, instead of the Kronecker delta to avoid confusion with the grid fineness $\delta$. Since this works for every $\vct{s} \in \left\{ \pm 1\right\}^n$, it also works for the computational basis expansions of $L(\vct{x} \!\cdot\! \vct{Z})$. In particular:
\begin{align}
 L(\vct{x} \!\cdot\! \vct{Z}) 
 &=  \sum_{\vct{s} \in \left\{ \pm 1\right\}^n}  L(\vct{x} \!\cdot\! \vct{s}) | \vct{s} \rangle \langle \vct{s}| \nonumber\\
 &= \sum_{\vct{s} \in \left\{ \pm 1\right\}^n} \left( \frac{1}{M+1} \sum_{m=0}^M c_m \exp \left( \mathrm{i} \frac{\pi\, m}{M+1} \vct{d} \cdot \vct{s} \right) \right) | \vct{s} \rangle \langle \vct{s}| \nonumber\\
 &= \frac{1}{M+1} \sum_{m=0}^M c_m \sum_{\vct{s} \in \left\{ \pm 1 \right\}^n} \exp \left( \mathrm{i} \frac{\pi\, m}{M+1}\vct{d} \cdot \vct{s} \right) | \vct{s} \rangle \langle \vct{s}| \nonumber\\
 &= \frac{1}{M+1} \sum_{m=0}^M c_m  \exp \left( \mathrm{i} \frac{\pi\, m}{\delta(M+1)}\vct{x} \cdot \vct{Z} \right) \nonumber\\
 &= \frac{1}{M+1} \sum_{m=0}^M c_m \bigotimes_{i=1}^n \exp \left( \mathrm{i}\frac{\pi\, m}{\delta(M+1)} x_i Z_i \right)
\end{align}
The last expression is a linear combination of $M+1 = \| \vct{x} \|_{\ell_1}/\delta +1$ layers that only feature (re-scaled) single-qubit $Z$-rotations. And such layers of single-qubit gates can be efficiently tracked on a classical computer.

\subsection{Generalization of Theorem~\ref{thm: FB LCU main text}}\label{app: generalization}
Gates on quantum computers are unitary operations $U$. As a consequence, we can write gates and layers thereof as $U=\mathrm{e}^{\mathrm{i}\,wG}$, where $G$ is a Hermitian generator and $w$ is a scalar defining a family of evolutions. For this method, we will more broadly analyze unitaries that admit a form $U=L(\vct{w}_1\cdot\vct{G},\dots,\vct{w}_K\cdot\vct{G})$.
Take for example $\mathrm{e}^{\mathrm{i}\,((\vct{w}_1\cdot\vct{Z})^2+(\vct{w}_2\cdot\vct{Z})^2)}$, which relates to the discussion in Appendix~\ref{app: rank 1}. This could also still be conveniently transformed via Theorem~\ref{thm: FB LCU main text}, as we can apply it twice to $\mathrm{e}^{\mathrm{i}\,(\vct{w}_1\cdot\vct{Z})^2}\mathrm{e}^{\mathrm{i}\,(\vct{w}_2\cdot\vct{Z})^2}=L(\vct{w}_1\cdot\vct{Z})\times L(\vct{w}_2\cdot\vct{Z})$. However, expressions such as $\mathrm{e}^{\mathrm{i}\,(\vct{w}_1\cdot\vct{Z})^2\times(\vct{w}_2\cdot\vct{Z})^2}$ do not factor, which motivates a general description for $L(\vct{w}_1\cdot\vct{G},\dots,\vct{w}_K\cdot\vct{G})$.

This function takes $K$ arguments in contrast to a single argument, which we had in Theorem~\ref{thm: FB LCU main text}. Each argument must be of the form $\vct{w}_j\cdot\vct{G}=\sum_{i=1}^nw_{ji}G_i$, meaning that it is a weighted sum of generators. For these generators, we abbreviate with $G_i$ the matrix $\id\otimes\dots \otimes G_i\otimes\dots\otimes\id$ (i.e.\ the generator is acting only on a single qubit $i$). The weight vector $\vct{w}_j$ may be different for each argument $j$, but the vector of generators $\vct{G}$ has to be the same for all $j$. We further require that each $G_i$ has eigenvalues $\pm1$.
Given a layer of gates, which can be highly entangling and connected and at the same time admit a form $L(\vct{w}_1\cdot\vct{G},\dots,\vct{w}_K\cdot\vct{G})$, Fourier-based LCU gives a decomposition into a linear combination of separable layers. We formalize this in
\begin{theorem}[Fourier-based LCU for Layers of Gates]\label{thm: general FB LCU}
    Let $L(\vct{w}_1\cdot\vct{G},\dots,\vct{w}_K\cdot\vct{G})$ be a parametrized $n$-qubit layer. Let the structure of this circuit be determined by a vector $\vct{G}$ of Hermitian matrices $G_i$ with eigenvalues $\pm1$ acting only on single qubit $i$. Let the parameters be any collection of $K$ weight vectors $\vct{w}_j\in \mathbb{R}^n$ with entries $w_{ji}=\delta d_{ji}$ on a grid $\delta \,\mathbb{Z}$ with fineness $\delta>0$ and extent $|d_{ji}|\leq D$. Then,
    \begin{align}
    &L(\vct{w}_1\cdot\vct{G},\dots,\vct{w}_K\cdot\vct{G})=\sum_{m_1=0}^{M_1}\dots\sum_{m_K=0}^{M_K} c(m_1,\dots,m_K) \prod_{j=1}^K\frac{1}{M_j+1} \exp\Big({\frac{\mathrm{i}\pi m_j}{\delta(M_j+1)}\, \vct{w}_j \cdot \vct{G}}\Big) \quad \text{with}\quad M_j = \frac{\| \vct{w}_j \|_{\ell_1}}{\delta}  \nonumber\\
        &\text{and}\quad c(m_1,\dots,m_K) = \sum_{g_1=0}^{M_1}\dots\sum_{g_K=0}^{M_K}
        L(\delta (M_1\!-\!2g_1),\dots, \delta (M_K\!-\!2g_K))\exp\Big(-\mathrm{i}\pi\sum_{j=1}^K\frac{m_j (M_j-2g_j)}{M_j+1}\Big).
    \end{align}         
\end{theorem}
\begin{proof}
    We denote with $\ket{s_i}$ the eigenvectors $G_i\ket{s_i}=s_i\ket{s_i}$ with eigenvalue $s_i=\pm1$. For example, $Z_i$ would have $\ket{s_i=1}=\ket{0}$ and $\ket{s_i=-1}=\ket{1}$, or $X_i$ would have $\ket{s_i=1}=\ket{+}$ and $\ket{s_i=-1}=\ket{-}$. In turn, we can write the generators via their eigenvalue decomposition $G_i=\sum_{s_i}s_i\ket{s_i}\!\bra{s_i}$.
    The same logic holds for the tensor product $\ket{\vct{s}}=\ket{s_1}\otimes\dots\otimes\ket{s_n}$ which are the eigenstates of $\vct{w}_j\cdot\vct{G}$ as seen via  $\vct{w}_j\cdot\vct{G}\ket{\vct{s}}=\sum_i w_{ji} G_i\ket{\vct{s}}=\sum_i w_{ji} s_i\ket{\vct{s}}=\vct{w}_j\cdot\vct{s}\ket{\vct{s}}$, which implies $\vct{w}_j\cdot\vct{G}=\sum_{\vct{s}\in\{-1,1\}^n}\vct{w}_j\cdot\vct{s}\ket{\vct{s}}\bra{\vct{s}}$. 
    
    Inserting $\vct{w}_j=\delta\vct{d}_j$, we obtain this function as $L(\vct{w}_1\cdot\vct{G},\dots,\vct{w}_K\cdot\vct{G})=\sum_{\vct{s}\in\{-1,1\}^n}L(\delta\vct{d}_1\cdot\vct{s},\dots,\delta\vct{d}_K\cdot\vct{s})\ket{\vct{s}}\bra{\vct{s}}$. What is more, using $M_j=\|\vct{d}_j\|_{\ell_1}$ the inner products can only take values $-M_j\leq\vct{d}_j\cdot\vct{s}\leq M_j$ in steps of 2, since $M_j-\vct{d}_j\cdot\vct{s}=\sum_i|d_{ji}|(1-\text{sign}(d_{ji})s_i)$ is even. 
    
    For fixed $\vct{s}$, we can therefore use a discrete Fourier transform series to rewrite $L(\delta\vct{d}_1\cdot\vct{s},\dots,\delta\vct{d}_K\cdot\vct{s})$. For each of the $K$ arguments, this yields a linear combination of $(M_j+1)$ DFT basis functions:
    \begin{align}
    &L(\delta\vct{d}_1\cdot\vct{s},\dots,\delta\vct{d}_K\cdot\vct{s}) \nonumber\\
    &= \sum_{g_1=0}^{M_1}\dots \sum_{g_K=0}^{M_K}  L(\delta (M_1\!-\!2g_1),\dots, \delta (M_K\!-\!2g_K))\mathbbm{1}\{M_1-2g_1=\vct{d}_1\cdot\vct{s}\}\dots \mathbbm{1}\{M_K-2g_K=\vct{d}_K\cdot\vct{s}\} \nonumber\\
    &= \sum_{g_1=0}^{M_1}\dots \sum_{g_K=0}^{M_K}  L(\delta (M_1\!-\!2g_1),\dots, \delta (M_K\!-\!2g_K)) \prod_{j=1}^K\frac{1}{M_j+1} \sum_{m_j=0}^{M_j}\exp\left(\frac{\mathrm{i}\pi m_j}{M_j+1}\big(\vct{d}_j\cdot\vct{s}-(M_j-2g_j)\big) \right) \nonumber\\
    &= \sum_{m_1=0}^{M_1}\dots \sum_{m_K=0}^{M_K} \Big(\sum_{g_1=0}^{M_1}\dots\sum_{g_K=0}^{M_K}
        L(\delta (M_1\!-\!2g_1),\dots, \delta (M_K\!-\!2g_K))\exp\Big(-\mathrm{i}\pi\sum_{j=1}^K\frac{m_j (M_j-2g_j)}{M_j+1}\Big)\Big) \nonumber\\
    &\quad\times\prod_{j=1}^K\frac{1}{M_j+1} \exp\left(\frac{\mathrm{i}\pi m_j}{M_j+1}\,\vct{d}_j\cdot\vct{s} \right) \nonumber\\
    &=\sum_{m_1=0}^{M_1}\dots\sum_{m_K=0}^{M_K} c(m_1,\dots,m_K) \prod_{j=1}^K\frac{1}{M_j+1} \exp\Big({\frac{\mathrm{i}\pi m_j}{M_j+1}\, \vct{d}_j \cdot \vct{s}}\Big).
    \end{align}
    
    Since this works for every $\vct{s} \in \left\{ \pm 1\right\}^n$, it also works for the eigenvalue decomposition. In particular:
    \begin{align}
     L(\vct{w}_1\cdot\vct{G},\dots,\vct{w}_K\cdot\vct{G})
     &=\sum_{\vct{s}\in\{-1,1\}^n}L(\delta\vct{d}_1\cdot\vct{s},\dots,\delta\vct{d}_K\cdot\vct{s})\ket{\vct{s}}\bra{\vct{s}}\nonumber\\
     &=  \sum_{\vct{s}\in\{-1,1\}^n}\sum_{m_1=0}^{M_1}\dots\sum_{m_K=0}^{M_K} c(m_1,\dots,m_K) \prod_{j=1}^K\frac{1}{M_j+1} \exp\Big({\frac{\mathrm{i}\pi m_j}{M_j+1}\, \vct{d}_j \cdot \vct{s}}\Big)\ket{\vct{s}}\bra{\vct{s}}\nonumber\\
     &= \sum_{m_1=0}^{M_1}\dots\sum_{m_K=0}^{M_K} c(m_1,\dots,m_K) \prod_{j=1}^K\frac{1}{M_j+1}  \sum_{\vct{s}\in\{-1,1\}^n}\exp\Big({\frac{\mathrm{i}\pi m_j}{M_j+1}\, \vct{d}_j \cdot \vct{s}}\Big)\ket{\vct{s}}\bra{\vct{s}}\nonumber\\
     &= \sum_{m_1=0}^{M_1}\dots\sum_{m_K=0}^{M_K} c(m_1,\dots,m_K) \prod_{j=1}^K\frac{1}{M_j+1}  \exp\Big({\frac{\mathrm{i}\pi m_j}{\delta(M_j+1)}\, \vct{w}_j \cdot \vct{G}}\Big)\nonumber\\
     &= \sum_{m_1=0}^{M_1}\dots\sum_{m_K=0}^{M_K} c(m_1,\dots,m_K) \prod_{j=1}^K\frac{1}{M_j+1}  \bigotimes_{i=1}^n\,\exp\Big({\frac{\mathrm{i}\pi m_j}{\delta(M_j+1)}\, w_{ji} G_i}\Big).
    \end{align}
    Here, we could exchange the $\prod_{j=1}^K$ and the $\sum_{\vct{s}\in\{-1,1\}^n}$ because all terms are diagonal. Using $M_j\leq nD$, we have shown that any $L(\vct{w}_1\cdot\vct{G},\dots,\vct{w}_K\cdot\vct{G})$ can be written as a linear combination of at most $(nD+1)^K$ separable expressions.
\end{proof}

\subsection{Interpretation for Cost Hamiltonians}\label{app: rank 1}

In addition to the IQP embedding for quantum kernel methods, which served as the main motivation for this work, other circuits also adhere to the structure outlined in Theorem~\ref{thm: general FB LCU}.
In this section, we highlight this on the example of (low-depth) QAOA~\cite{Farhi_2014}.
This algorithm optimizes the expectation value $\ev{H_C}_{\ket{\vct{\gamma},\vct{\beta}}} = \ev{\vct{\gamma},\vct{\beta}|H_C|\vct{\gamma},\vct{\beta}}$, with 
\begin{align}
    \ket{\vct{\gamma},\vct{\beta}} = \prod_{l=1}^p \mathrm{e}^{-\mathrm{i} \beta_l H_M} \mathrm{e}^{-\mathrm{i}\gamma_l H_C} \ket{+}^{\otimes n}.\label{eq:qaoa_ansatz}
\end{align}
Herein, $H_C$ is a (diagonal) Hamiltonian, whose ground state corresponds to the optimum of an optimization problem, and $H_M=\sum_{i=1}^n X_i$ is the \emph{mixer} composed entirely of single-qubit operators.

For example, the \emph{number partitioning} problem seeks to partition the integers $a_1,\dots,a_n$ into two sets, such that the sums of the two sets are as close as possible.
Since $s_i = \ev{\vct{b}|Z_i|\vct{b}} \in \{\pm 1\}$, the set assignments can be modeled via the computational basis states, and the goal is to balance sums assigned to the $b_i=0$ set with the $b_i=1$ set.
This is modeled in the Hamiltonian
\begin{align}
    H_C = \Bigg(\sum_{i=1}^n a_i Z_i \Bigg)^{\!2}=(\vct{a} \cdot \vct{Z})^2,
\end{align}
for which $\ev{\vct{b}|H_C|\vct{b}}$ is exactly the squared difference of the set sums. 
Thus, its ground state corresponds to the assignment where the squared difference is minimal.
The only layer in Eq.~\eqref{eq:qaoa_ansatz} that is not immediately separable is the evolution according to the operator $H_C$.
The crucial point is that $H_C = (\vct{a} \cdot \vct{Z})^2$, where $\vct{a}$ is the vector containing the input integers. 
This is exactly the structure we exploited to apply the Fourier-based LCU to the IQP embedding circuit (Theorem~\ref{thm: FB LCU main text}).
Similarly, the special case $\vct{a} = \vct{1}$ was applied in~\cite{vazquez2026} to reduce the connectivity of penalty layers in QAOA circuits.
Thus, the cost layer decomposes into 
\begin{align}
\mathrm{e}^{-\mathrm{i}\gamma_l H_C} = \frac{1}{M+1} \sum_{m=0}^M c_m(\gamma_l)\, \mathrm{e}^{\frac{\mathrm{i}\pi m}{\delta (M+1)} \vct{a} \cdot \vct{Z}},
\end{align}
for $a_i$ on a grid $\delta \mathbb{Z}$, with $M = \lVert\vct{a}\rVert_{\ell_1}/\delta$, and Fourier coefficients $c_m(\gamma_l)$ that depend on the angle-parameter $\gamma_l$.
The resulting operator for one layer of the QAOA ansatz 
\begin{align}
    \mathrm{e}^{-\mathrm{i} \beta_l H_M} \mathrm{e}^{-\mathrm{i}\gamma_l H_C} = \frac{1}{M+1} \sum_{m=0}^M c_m(\gamma_l)\, \mathrm{e}^{-\mathrm{i} \beta_l \vct{1} \cdot \vct{X}} \mathrm{e}^{\frac{\mathrm{i}\pi m}{\delta (M+1)} \vct{a} \cdot \vct{Z}}\label{eq:qaoa_decomp}
\end{align}
is a sum where each term completely factorizes over all qubits. 
As a consequence, for $p=1$, $\ket{\vct{\gamma},\vct{\beta}}$ becomes a linear combination of $M+1$ product states and the evaluation of expectation values $\ev{\vct{\gamma},\vct{\beta}|H_C|\vct{\gamma},\vct{\beta}}$ reduces to $(M+1)^2$ terms. Each evaluates $H_C$ between two of these product states, which is efficient to compute.

This approach generalizes in two ways. 
On the one hand, we extend this to the expectation value of a $p$-layer QAOA ansatz. 
Each additional layer contributes one pair of mode sums, so the expectation value involves $(M+1)^{2p}$ terms.
This grows exponentially in $p$, but would serve as a method to classically simulate low-depth QAOA.
On the other hand, we can extend this approach to broader classes of possible problem Hamiltonians. 
We were able to reuse the decomposition from Theorem~\ref{thm: FB LCU main text} for the example above, because we could write it as a function of $\vct{a}\cdot \vct{Z}$.
This is trivially possible for rank-$1$ quadratic optimization problems, i.e., 
those whose coupling matrix in spin form $(\mtx{J})_{ij} = a_i a_j$ decomposes as $\mtx{J}= \vct{a}\vct{a}^\transp$. 
However, using the generalization of our main result in Theorem~\ref{thm: general FB LCU}, larger optimization problem classes can be tackled.
For example, consider the multi-dimensional variant of the number partitioning problem above.
Instead of partitioning $n$ integers, the task is to partition $n$ vectors $\vct{v}_i \in \mathbb{Z}^q$ into two subsets.
Herein, we aim to equalize the component-wise subset sums of these vectors.
That means, using spin variables $\vct{s} = \vct{1}-2\vct{b}$, the goal is to minimize
\begin{align}
    \left( \sum_{i=1}^n v_{ij} s_i\right)^{\!2}
\end{align}
for each component $1\leq j \leq q$.
Using $s_i = \ev{\vct{b}|Z_i|\vct{b}}$ and by summing over the components, we construct the objective Hamiltonian
\begin{align}
    H_C = \sum_{j=1}^q \left( \sum_{i=1}^n v_{ij} Z_i\right)^{\!2} = \sum_{j=1}^q \left( \vct{r}_j \cdot \vct{Z}\right)^2,
\end{align}
where we write $\vct{r}_j = (v_{1j}, \dots, v_{n j})^\transp$ for the collection of the $j$-th components of each vector.

For $q$ linearly independent $\vct{r}_j$, this operator equates to a rank-$q$ quadratic binary optimization problem.
While it does not immediately fit the form used in the main text, we can apply the generalization of our result in Theorem~\ref{thm: general FB LCU}.
In doing so, we obtain a Fourier-based LCU given by the $q$-fold sum with $\prod_{j=1}^q (M_j + 1)$ terms, where $M_j=\|\vct{r}_j\|_{\ell_1}/\delta$.
Using the same approach as above, we can extend this to a classical algorithm that evaluates expectation values of the QAOA ansatz for the $q$-dimensional number partitioning problem, provided that the $M_j$ stay reasonably small.

While the discussed augmentation of the number partitioning problem is rather modest, we want to highlight that Theorem~\ref{thm: FB LCU main text} does not restrict the class of functions it could be applied to.
Thus, we could also incorporate cost functions constructed via indicator functions (see~\cite{vazquez2026}), higher-order polynomials, absolute values, or ramp functions.
As all of these constructs can be helpful in modeling optimization problems, their efficient classical simulation in the context of QAOA is of interest.
Lastly, although our exact classical algorithm is able to evaluate the expectation values only, QAOA also requires the possibility of sampling from this circuit to extract solutions.
However, we are confident that this can be achieved by extending the Fourier-based LCU decomposition using methods similar to the sampling-based method outlined in Section~\ref{sec:classical_sampling}.

\section{Details of the Deterministic Classical Algorithm}

\subsection{Exact Approach for Discrete Features}\label{app: efficient discrete}

In this section, we present a more detailed version of Theorem~\ref{thm: exact discrete main} from the main text. There, we only presented the classical complexity (how many operations are needed). Here, we additionally present the functions underlying it. 

\begin{theorem}[Classical Complexity and Construction]~\label{thm: exact discrete app}
    Suppose that each data vector $\vct{x} \in \mathbb{R}^n$ has entries $x_i=\delta d_i$ on a grid $\delta \mathbb{Z}$ with fineness $\delta >0$ and extent $|d_i|\leq D$.
    Then, between any two such data points $\vct{x}$ and $\vct{x}'$, a quantum kernel function based on the standard 2-layer IQP embedding (Eq.~\eqref{eq: 2layersgeneral}) can be computed exactly with $\mathcal{O}(n^5D^4)$ operations on a classical computer by evaluating
    \begin{align}
    k(\vct{x}',\vct{x}) = \bigg|\tfrac{1}{(M+1)^2(M'+1)^2}\!\sum_{m_1,m_2=0}^M\sum_{m_1',m_2'=0}^{M'}c_{m_1}^*c_{m_2}^*c_{m_1'}'c_{m_2'}' \prod_{i=1}^n h(i,m_1,m_2,m_1',m_2')\bigg|^2~\label{eq: 2layersexact}
    \end{align}
with
\begin{align}
    h(i,m_1,m_2,m_1',m_2') &= \cos\!\big(\tfrac{\pi \,m_1'\, d_i'}{M'+1}\!-\!\tfrac{\pi \,m_2\, d_i}{M+1}\!+\!x_i'\!-\!x_i\big) \cos\!\big(\tfrac{\pi \,m_2'\, d_i'}{M'+1}\!-\!\tfrac{\pi \,m_1\, d_i}{M+1}\!+\!x_i'\!-\!x_i\big)\nonumber\\
    &\ \ \ +\mathrm{i}\sin\!\big(\tfrac{\pi \,m_1'\, d_i'}{M'+1}\!-\!\tfrac{\pi \,m_2\, d_i}{M+1}\!+\!x_i'\!-\!x_i\big)\cos\!\big(\tfrac{\pi \,m_2'\, d_i'}{M'+1}\!+\!\tfrac{\pi \,m_1\, d_i}{M+1}\!+\!x_i'\!+\!x_i\big).
\end{align}
\end{theorem}
\begin{proof}
    Starting from Eq.~\eqref{eq: 2layersgeneral}, we use Theorem~\ref{thm: FB LCU main text} in each $U_Z(\vct{x}) = \mathrm{e}^{\mathrm{i}\vct{x}\cdot\vct{Z}}\mathrm{e}^{\mathrm{i}(\vct{x}\cdot\vct{Z})^2}=\mathrm{e}^{\mathrm{i}\vct{x}\cdot\vct{Z}}\tfrac{1}{M+1}\sum_{m=0}^Mc_m\,\mathrm{e}^{\mathrm{i}\tfrac{\pi \,m}{\delta(M+1)}\sum_{i=1}^nx_iZ_i}$. Making these replacements, we obtain Eq.~\eqref{eq: 2layersexact}, where everything originating from $\ket{\phi(\vct{x}')}$ is marked with an apostrophe and everything from $\bra{\phi(\vct{x})}$ is complex conjugated.
    The resulting structure completely factorizes over the different qubits, leaving mainly four nested sums with $(M+1)^2(M'+1)^2\leq (nD+1)^4$ summands. Each of them includes $c_{m}$ and $h(i,m_1,m_2,m_1',m_2')$. The $c_{m}$ depend only on one of the four indices and can therefore be precomputed in time $\mathcal{O}(n^2D^2)$ and memory $\mathcal{O}(nD)$.
    The $h(i,m_1,m_2,m_1',m_2')$ are simple single-qubit expectation values (derived below) and we multiply $n$ of them. Thus, the number of required operations is $\mathcal{O}(n^5D^4)$.
\end{proof}

In the following simplification we use $H\mathrm{e}^{\mathrm{i}b Z}H=\cos (b)\, \id+\mathrm{i}\sin (b)\, X$, $\mathrm{e}^{-\mathrm{i}aZ}X=X\mathrm{e}^{\mathrm{i}aZ}$ and $\bra{+}\mathrm{e}^{\mathrm{i}cZ}\ket{+}=\cos (c)$ to obtain
\begin{align}
    \bra{+}\mathrm{e}^{-\mathrm{i}aZ}H\mathrm{e}^{\mathrm{i}bZ}H\mathrm{e}^{\mathrm{i}cZ}\ket{+} &=\cos (b)\bra{+}\mathrm{e}^{-\mathrm{i}aZ}\mathrm{e}^{\mathrm{i}cZ}\ket{+}+\mathrm{i}\sin (b)\bra{+}\mathrm{e}^{-\mathrm{i}aZ}X\mathrm{e}^{\mathrm{i}cZ}\ket{+}\nonumber\\
    &=\cos (b) \cos(c-a)+\mathrm{i}\sin (b) \cos(c+a).
\end{align}
Now, when applying Theorem~\ref{thm: FB LCU main text} to the quadratic part of all $U_Z$ in Eq.~\eqref{eq: 2layersgeneral} we are left with Eq.~\eqref{eq: 2layersexact} where we derive $h(i,m_1,m_2,m_1',m_2')$ using the expression above
\begin{align}
    h(i,m_1,m_2,m_1',m_2')&=\bra{+}\mathrm{e}^{-\mathrm{i}(\tfrac{\pi \,m_1\, d_i}{M+1}+x_i)Z_i} H\mathrm{e}^{\mathrm{i}(\tfrac{\pi \,m_1'\, d_i'}{M'+1}+x_i'-\tfrac{\pi \,m_2\, d_i}{M+1}-x_i)Z_i}H\mathrm{e}^{\mathrm{i}(\tfrac{\pi \,m_2'\, d_i'}{M'+1}+x_i')Z_i}\ket{+}\nonumber\\
    &=\cos\!\big(\tfrac{\pi \,m_1'\, d_i'}{M'+1}\!-\!\tfrac{\pi \,m_2\, d_i}{M+1}\!+\!x_i'\!-\!x_i\big) \cos\!\big(\tfrac{\pi \,m_2'\, d_i'}{M'+1}\!-\!\tfrac{\pi \,m_1\, d_i}{M+1}\!+\!x_i'\!-\!x_i\big)\nonumber\\
    &\ \ \ +\mathrm{i}\sin\!\big(\tfrac{\pi \,m_1'\, d_i'}{M'+1}\!-\!\tfrac{\pi \,m_2\, d_i}{M+1}\!+\!x_i'\!-\!x_i\big)\cos\!\big(\tfrac{\pi \,m_2'\, d_i'}{M'+1}\!+\!\tfrac{\pi \,m_1\, d_i}{M+1}\!+\!x_i'\!+\!x_i\big).
\end{align}

\subsection{Exact Approach for Rounded Features}\label{app: efficient cont}
In Corollary~\ref{cor: exact cont}, we replace four unitaries via their approximations. For the corresponding proof, we need
\begin{proposition}\label{prop: errors of unitaries}
    Let $\prod_{i=1}^{N} U_{i}=U_N\dots U_1$ and $\prod_{i=1}^{N} \tilde U_{i}=\tilde U_N\dots \tilde U_1$ be products of unitaries with $\|\tilde U_i-U_i\|_{\infty}\leq\Delta_i$, then $\|\prod_{i=1}^{N}\tilde U_{i}-\prod_{i=1}^{N} U_{i}\|_{\infty}\leq\sum_{i=1}^{N}\Delta_i$.
\end{proposition}
\begin{proof}
    We prove this property via induction. For a single unitary, the case is trivial. For the $N+1$-st we use that $\|U\|_{\infty}=1$ and the triangle inequality to arrive at:
\begin{align}
    \Big|\Big|\prod_{i=1}^{N+1}\tilde U_{i}-\prod_{i=1}^{N+1} U_{i}\Big|\Big|_{\infty} &= \Big|\Big|(\tilde U_{N+1}- U_{N+1})\prod_{i=1}^{N}\tilde U_{i}+ U_{N+1}\Big(\prod_{i=1}^N \tilde U_{i}-\prod_{i=1}^N U_{i}\Big)\Big|\Big|_{\infty}\nonumber\\
    &\leq \|(\tilde U_{N+1}- U_{N+1})\|_{\infty}\,\Big|\Big|\prod_{i=1}^{N}\tilde U_{i}\Big|\Big|_{\infty}+\|U_{N+1}\|_{\infty}\,\Big|\Big|\prod_{i=1}^N \tilde U_{i}-\prod_{i=1}^N U_{i}\Big|\Big|_{\infty}\nonumber\\
    &\leq\Delta_{N+1}+\sum_{i=1}^N\Delta_i=\sum_{i=1}^{N+1}\Delta_i.
\end{align}
\end{proof}

This section analyzes how the maximal rounding error $|\tilde x_i- x_i|\leq \delta/2$ leads to an error in the kernel function $|\tilde k-k|\leq \epsilon$. Note that we use different notation to distinguish sampling errors of $\hat k_{(T)}$ from rounding errors of $\tilde k$ and generally abbreviate $k(\vct{x}',\vct{x})=k$.
The first step of the propagation is to see how the error of $\tilde{\vct{x}}$ continues to $\tilde U_Z(\vct{x})=\mathrm{e}^{\mathrm{i}\,\left(\vct{x}\cdot\vct{Z}+(\tilde{\vct{x}}\cdot\vct{Z})^2\right)}$ (notice that $\tilde U_Z(\vct{x})\neq U_Z(\tilde{\vct{x}})$ because the linear part is not rounded) approximating $ U_Z(\vct{x}) = \mathrm{e}^{\mathrm{i}\,\left(\vct{x}\cdot\vct{Z}+(\vct{x}\cdot\vct{Z})^2\right)}$. To that end, we take the Schatten-$\infty$ norm of the difference $\|\tilde U_Z(\vct{x})- U_Z(\vct{x})\|_{\infty}$. These operators are diagonal, so we can directly look at their eigenvalues ($\mathrm{e}^{\mathrm{i}Z}\ket{b}=\mathrm{e}^{\mathrm{i}s}\ket{b}$, $b=\frac{1-s}{2}$), yielding
\begin{align}
    \|\tilde U_Z(\vct{x})-U_Z(\vct{x})\|_{\infty} &= \Big|\Big|\mathrm{e}^{\mathrm{i}\,\left({\vct{x}}\cdot\vct{Z}+(\tilde{\vct{x}}\cdot\vct{Z})^2\right)}-\mathrm{e}^{\mathrm{i}\,\left(\vct{x}\cdot\vct{Z}+(\vct{x}\cdot\vct{Z})^2\right)}\Big|\Big|_{\infty}=\underset{\vct{s}}{\max}\ \big|\mathrm{e}^{\mathrm{i}\,(\tilde{\vct{x}}\cdot\vct{s})^2}-\mathrm{e}^{\mathrm{i}\,({\vct{x}}\cdot\vct{s})^2}\big|\nonumber\\
    &\leq \underset{\vct{s}}{\max}\ \Big|(\tilde{\vct{x}}\cdot\vct{s})^2-({\vct{x}}\cdot\vct{s})^2\Big|=\underset{\vct{s}}{\max}\ \Big|\big((\tilde{\vct{x}}+{\vct{x}})\cdot\vct{s}\big)\big((\tilde{\vct{x}}-{\vct{x}})\cdot\vct{s}\big)\Big|\nonumber\\
    &\leq\|\tilde{\vct{x}}+{\vct{x}}\|_{\ell_1}\|\tilde{\vct{x}}-{\vct{x}}\|_{\ell_1}\leq(\|\tilde{\vct{x}}\|_{\ell_1}+\|{\vct{x}}\|_{\ell_1})n\tfrac{\delta}{2}\leq n^2\delta x_{\max}.
\end{align}
Here, we first canceled out the unrounded linear part. Then we used $|\mathrm{e}^{\mathrm{i}\alpha}-\mathrm{e}^{\mathrm{i}\beta}|=2\,|\!\sin\! \frac{\alpha-\beta}{2}|\leq|\alpha-\beta|$. We further used that $\underset{\vct{s}}{\max}|\vct{v}\cdot \vct{s}|= \|\vct{v}\|_{\ell_1}$, the triangle inequality, as well as $\|\tilde{\vct{x}}-{\vct{x}}\|_{\ell_1}\leq n\frac{\delta}{2}$, $\|\vct{ x}\|_{\ell_1}\leq nx_{\max}$. In almost all situations, $\|\tilde{\vct{x}}\|_{\ell_1}\leq nx_{\max}$ will also hold, but if not, $x_{\max}$ must be increased accordingly.

Bounds on operators also remain valid bounds for overlaps that include them, because of $|\!\bra{\psi}U\ket{\psi}\!|\leq\|U\|_{\infty}\implies|\!\bra{\psi}\tilde U-U\ket{\psi}\!|\leq\|\tilde U- U\|_{\infty}$.
Applying this four times, as in $A\coloneqq \bra{+}^{\otimes n}U_Z(\vct{x})^\dagger H^{\otimes n}U_Z(\vct{x})^\dagger U_Z(\vct{x}')H^{\otimes n}U_Z(\vct{x}')\ket{+}^{\otimes n}$, means that the error can be four times as high according to Proposition~\ref{prop: errors of unitaries}. Here, we denote the overlap before the absolute square as $A$, leading to $|\tilde A- A|\leq4\,n^2\delta x_{\max}$.
Lastly, to get the error for the difference of the kernel functions, we use the triangle inequality in reverse
\begin{align}
    |\tilde k-k| &= \big||\tilde A|^2-|A|^2\big| = \big|(|\tilde A|-|A|)(|\tilde A|+|A|)\big| = \big||\tilde A|-|A|\big|\,(|\tilde A|+|A|)\nonumber\\
    &\leq2\,\big||\tilde A|-|A|\big| \leq 2\,|\tilde A-A| \leq 8\,n^2\delta x_{\max},\label{eq:kk_bound}
\end{align}
where we used the fact that overlaps of quantum states have absolute values at most 1, i.e.\ $|A|\leq 1,|\tilde A|\leq 1$. Thus, we successfully derived $|\tilde k-k|\leq\epsilon=8\, n^2\delta x_{\max}$ that we presented in the main text.

\section{Shot Noise and Bernstein's Inequality}

\subsection{Canonical Formulation of Bernstein's Inequality}\label{app: bernstein}

Proposition~\ref{prop:bernstein-main-text} states a variant of the well-known Bernstein inequality with an emphasis on sample complexity.
Here, we state a standard version of this concentration bound and subsequently derive our reformulation from it.

\begin{theorem}[Bernstein inequality, see Corollary~7.31 in Ref.~\cite{Rauhut2013}]~\label{thm: bernstein app}
Let $Y_1,\ldots,Y_T$ be independent random variables with zero mean
such that $|Y_t| \leq B$ almost surely for $t \in \left[T\right]$ and some constant $B > 0$.
Furthermore assume $\mathbb{E} \left[Y_t^2\right] \leq S_t^2$
for constants $S_t>0$. Then, for all $\epsilon >0$
\begin{equation}
\mathrm{Pr}\bigg[ \bigg| \sum_{t} Y_t \bigg| \geq \epsilon\bigg] \leq 2 \exp \left( - \frac{\epsilon^2/2}{S^2 +B \epsilon/3} \right)
\end{equation}
where $S^2 = \sum_t S_t^2$.
\end{theorem}

We obtain Proposition~\ref{prop:bernstein-main-text} by considering $T$ iid copies $\hat X_t$ of a non-centered random variable $X$ and applying the Bernstein inequality to the re-weighted sum of their centered counterparts: $\hat{X}_{(T)}-\mathbb{E} \left[ X\right] = (1/T) \sum_{t=1}^T \left(\hat  X_t-\mathbb{E} \left[ \hat X_t \right] \right)=\sum_{t=1}^T Y_t$ with $Y_t=(1/T) \left(\hat X_t - \mathbb{E} \left[\hat X_t \right]\right)$. These new random variables obey $|Y_t|=(1/T)|\hat X_t - \mathbb{E}[\hat X_t]| \leq B/T$ where $B$ is a constant obeying $|\hat X_t - \mathbb{E}[\hat X_t]| \leq B$ (as stated in Proposition~\ref{prop:bernstein-main-text}). In a similar fashion, we obtain $\mathrm{Var}\left[Y_t\right]=(1/T)^2\mathbb{E}\left[\left(\hat X_t-\mathbb{E}[\hat X_t]\right)^2 \right]=(1/T)^2 \mathrm{Var}\left[X\right]$. So, a variance bound of $\sigma^2$ on each $\hat X_t$ produces an individual variance bound of $\sigma^2/T^2$ for each $S_t^2$ and a total variance bound of $S^2=\sum_{t=1}^T S_t^2 =\sigma^2/T$.
Inserting these constants into the display of Theorem~\ref{thm: bernstein app} produces
\begin{equation}
\mathrm{Pr} \left[ \left| \frac{1}{T}\sum_{t=1}^T\hat X_t - \mathbb{E} \left[ X\right] \right| \geq \epsilon \right] 
\leq 2 \exp \left( - \frac{\epsilon^2/2}{\sigma^2/T+(B/T)\epsilon/3} \right) \quad \text{for all $\epsilon >0$.}
\end{equation}
The sample complexity bound for $T$ in Proposition~\ref{prop:bernstein-main-text} now follows from choosing the smallest $T$ such that the right-hand side of this display is bounded by the confidence level $\eta$.

\subsection{Proof of Corollary~\ref{cor:squared-modulus-convergence}}\label{app: proof cor}
In the following, we prove Corollary~\ref{cor:squared-modulus-convergence} presented in the main text.
\begin{proof}
    Bernstein's inequality in Proposition~\ref{prop:bernstein-main-text} (Theorem~\ref{thm: bernstein app}) requires real numbers, so we need to split the complex random variables $\hat{C}_t$ into real and imaginary parts.
    Let $\alpha=\text{Re}\,\mathbb{E}[C]$ be estimated by $\hat \alpha_{(T)}=\text{Re}\,\hat C_{(T)}$. Let $\delta_\alpha$ be the error in our estimate $\hat \alpha_{(T)}$ when averaging over only $T$ independent draws, such that $\hat \alpha_{(T)} = \alpha + \delta_\alpha$. And analogously, let the estimate for the imaginary part be $\hat \beta_{(T)}=\beta+\delta_\beta$ for $\beta=\text{Im}\,\mathbb{E}[C]$.
    We are interested in the error $\big| | \hat{C}_{(T)}|^2 - |\mathbb{E}[C]|^2\big|$, which takes the form
    \begin{align}
        \big| | \hat{C}_{(T)}|^2 - |\mathbb{E}[C]|^2\big|&=|\hat \alpha_{(T)}^2+\hat\beta_{(T)}^2-\alpha^2-\beta^2|=|2\alpha\delta_\alpha+2\beta\delta_\beta+\delta_\alpha^2+\delta_\beta^2|\nonumber\\
        &\leq2|\alpha\|\delta_\alpha|+2|\beta\|\delta_\beta|+\delta_\alpha^2+\delta_\beta^2.
    \end{align}
    This bound is maximal when both $\delta_\alpha$ and $\delta_\beta$ take their maximal values, which we denote with $\xi$ ($|\delta_\alpha|\leq \xi$, $|\delta_\beta|\leq\xi$ and $\delta_\alpha^2\leq \xi^2$, $\delta_\beta^2\leq\xi^2$). Then we apply Proposition~\ref{prop:bernstein-main-text} to derive the required $T$ such that each of the two errors exceeds $\xi$ only with probability $\eta/2$.
    The union bound then tells us that the probability that neither of them exceeds $\xi$ is at least $1-\eta$.
    Thus, we choose to express $\big| | \hat{C}_{(T)}|^2 - |\mathbb{E}[C]|^2\big|\leq\epsilon$ (with probability at least $1-\eta$) as
    \begin{align}
       \big| | \hat{C}_{(T)}|^2 - |\mathbb{E}[C]|^2\big|\leq2\xi(|\alpha|+|\beta|)+2\xi^2\leq2^{3/2}\xi |\mathbb{E}[C]| +2\xi^2=\epsilon.
    \end{align}
    Here we used that $(|\alpha|+|\beta|)^2-2|\mathbb{E}[C]|^2=2|\alpha\|\beta|-\alpha^2-\beta^2=-(|\alpha|-|\beta|)^2\leq0$ implies $|\alpha|+|\beta|\leq\sqrt{2}|\mathbb{E}[C]|$. We can further solve the quadratic formula for $\xi=(\sqrt{|\mathbb{E}[C]|^2+\epsilon}-|\mathbb{E}[C]|)/{\sqrt 2}={\epsilon}/(\sqrt{2(|\mathbb{E}[C]|^2+\epsilon)}+\sqrt{2}|\mathbb{E}[C]|)$ considering the positive root. Now we can insert this expression into Proposition~\ref{prop:bernstein-main-text} and arrive at
    \begin{align}
        T &\geq \bigg(\frac{2\sigma^2}{\xi^2}+\frac{2B}{3\xi}\bigg)\log\frac{2}{\eta/2}= \Big(\frac{4\sigma^2}{\epsilon^2}\big(\sqrt{|\mathbb{E}[C]|^2+\epsilon}+|\mathbb{E}[C]|\big)^2+\frac{2^{3/2}B}{3\epsilon}(\sqrt{|\mathbb{E}[C]|^2+\epsilon}+|\mathbb{E}[C]|)\Big)\log\frac{4}{\eta}.
    \end{align}
    Now, we use $|\mathbb{E}[C]|\leq\sqrt{|\mathbb{E}[C]|^2+\epsilon}$, which gives a worse (larger) bound on $T$ but can be written more compactly
    \begin{align}
        T &\geq \bigg(\frac{16\sigma^2(|\mathbb{E}[C]|^2+\epsilon)}{\epsilon^2}+\frac{2^{5/2}B\sqrt{|\mathbb{E}[C]|^2+\epsilon}}{3\epsilon}\bigg)\log\frac{4}{\eta}.
    \end{align}
    Therefore, every $T$ above this bound guarantees $\big| | \hat{C}_{(T)}|^2 - |\mathbb{E}[C]|^2\big|\leq \epsilon$ with probability at least $1-\eta$.
\end{proof}

\subsection{Na\"{i}ve Approach to One Layer}\label{app: one naive}
The classical sampling approach for one layer of the IQP embedding (Eq.~\eqref{eq: real imag}) estimates the kernel function value as $\left| \hat{o}_{(T)}\right|^2$ using
\begin{align}
    \hat{o}_{(T)} &= \frac{1}{T}\sum_{t=1}^T
\mathrm{e}^{\mathrm{i}\,\left(\vct{x}'\cdot\hat{\vct{s}}_t+(\vct{x}'\cdot\hat{\vct{s}}_t)^2-\vct{x}\cdot\hat{\vct{s}}_t-(\vct{x}\cdot\hat{\vct{s}}_t)^2\right)}.
\end{align}
Herein, $T$ samples $\hat{\vct{s}}_t \overset{\textit{iid}}{\sim} \mathrm{Unif}\left\{ \pm 1 \right\}^n$ are used, and we bound the number of required samples for a desired maximal error $\epsilon$ using Corollary~\ref{cor:squared-modulus-convergence} in the following.
For the used random variable 
\begin{align}
    C = \mathrm{e}^{\mathrm{i}\,\left(\vct{x}'\cdot\vct{s}+(\vct{x}'\cdot\vct{s})^2-\vct{x}\cdot\vct{s}-(\vct{x}\cdot\vct{s})^2\right)},
\end{align}
we know $|\mathbb{E}[C]| = \left| \langle \phi (\vct{x})|\phi(\vct{x}')\rangle \right| =\sqrt{k} \leq 1$.
Since $C$ lies on the complex unit circle, we have $|C| = 1$, and we bound the a priori deviation with the triangle inequality as $\left| C - \mathbb{E}[C]\right| \leq |C| + |\mathbb{E}[C]| \leq 2$.
Its variance is $\mathrm{Var}\left[C\right] = \mathbb{E}[|C|^2] - |\mathbb{E}[C]|^2 \leq 1 - k$.
Finally, applying Corollary~\ref{cor:squared-modulus-convergence}
leads to $T\geq\Big(\frac{16(1-k)(k+\epsilon)}{\epsilon^2}+\frac{2^{7/2}\sqrt{k+\epsilon}}{3\epsilon}\Big)\log\frac{4}{\eta}=\Big(\frac{16(1-k)k}{\epsilon^2}+\frac{2^{7/2}\sqrt{k+\epsilon}+48(1-k)}{3\epsilon}\Big)\log\frac{4}{\eta}$.

\subsection{Na\"{i}ve Approach to Two Layers}\label{app: two naive}
Here, we rewrite the kernel function corresponding to the two-layer IQP embedding as an average over complex numbers. We call this approach na\"{i}ve, because the only step is to denote $U_Z(\vct{x})=\sum_{\vct{b}}\ket{\vct{b}}\!\bra{\vct{b}}\mathrm{e}^{\mathrm{i}\,\left(\vct{x}\cdot\vct{s}+(\vct{x}\cdot\vct{s})^2\right)}$ in the diagonal form (again, the relation between basis state and $Z$-eigenvalues is $\vct{s}=\vct{1}-2\vct{b}$). For one layer, this leads to reasonable $B$ and $\sigma^2$, but we will show that it breaks for $N_L\geq2$ layers.
To that end, we write
\begin{align}
    k(\vct{x}',\vct{x}) =&\big|\!\bra{+}^{\otimes n}U_Z(\vct{x})^\dagger H^{\otimes n}U_Z(\vct{x})^\dagger U_Z(\vct{x}')H^{\otimes n}U_Z(\vct{x}')\ket{+}^{\otimes n}\!\big|^2\nonumber\\
    =&\Big|\Big(\sum_{\vct{b}}\langle+\dots+\ket{\vct{b}}\mathrm{e}^{-\mathrm{i}\,\left(\vct{x}\cdot\vct{s}+(\vct{x}\cdot\vct{s})^2\right)}\bra{\vct{b}}\Big)H^{\otimes n}\Big(\sum_{\vct{b}'}\ket{\vct{b}'}\mathrm{e}^{\mathrm{i}\,\left(\vct{x}'\cdot\vct{s}'+(\vct{x}'\cdot\vct{s}')^2-\vct{x}\cdot\vct{s}'-(\vct{x}\cdot\vct{s}')^2\right)}\bra{\vct{b}'}\Big)\nonumber\\
    &\times H^{\otimes n}\Big(\sum_{\vct{b}''}\ket{\vct{b}''}\mathrm{e}^{\mathrm{i}\,\left(\vct{x}'\cdot\vct{s}''+(\vct{x}'\cdot\vct{s}'')^2\right)}\bra{\vct{b}''}+\dots +\rangle\Big)\Big|^2\nonumber\\
    =&\Big|\frac{1}{2^{n}}\sum_{\vct{b},\vct{b}',\vct{b}''}\mathrm{e}^{\mathrm{i}\,\left(\vct{x}'\cdot\vct{s}'+(\vct{x}'\cdot\vct{s}')^2+\vct{x}'\cdot\vct{s}''+(\vct{x}'\cdot\vct{s}'')^2-\vct{x}\cdot\vct{s}'-(\vct{x}\cdot\vct{s}')^2-\vct{x}\cdot\vct{s}-(\vct{x}\cdot\vct{s})^2\right)}\bra{\vct{b}}H^{\otimes n}\ket{\vct{b}'}\bra{\vct{b}'}H^{\otimes n}\ket{\vct{b}''}\Big|^2\nonumber\\
    =&\Big|\frac{1}{2^{3n}}\sum_{\vct{b},\vct{b}',\vct{b}''}2^n\mathrm{e}^{\mathrm{i}\,\left(\vct{x}'\cdot\vct{s}'+(\vct{x}'\cdot\vct{s}')^2+\vct{x}'\cdot\vct{s}''+(\vct{x}'\cdot\vct{s}'')^2-\vct{x}\cdot\vct{s}'-(\vct{x}\cdot\vct{s}')^2-\vct{x}\cdot\vct{s}-(\vct{x}\cdot\vct{s})^2\right)}(-1)^{\vct{b}\cdot \vct{b}'+\vct{b}'\cdot \vct{b}''}\Big|^2,
\end{align}
where we used $\bra{\vct{b}}H^{\otimes n}\ket{\vct{b}'}={2^{-n/2}}\,(-1)^{\vct{b}\cdot \vct{b}'}$ of Hadamard operations.
So it is possible to rewrite the kernel function as the squared modulus of an average of $2^{3n}$ terms that are each efficiently computable. The problem is that each term in this average has modulus $2^n$, which carries through to $B$ and $\sigma^2$, requiring exponentially many samples by Corollary~\ref{cor:squared-modulus-convergence}.

\section{Details of the Stochastic Classical Algorithm}

\subsection{Projected Kernel Function}\label{app: efficient proj}

For a fully classical calculation of the projected kernel function (Eq.~\eqref{eq: projected}), we require an algorithm for computing 
\begin{align}
    \sum_{i=1}^n\big|\big|\rho_i(\vct{x})-\rho_i(\vct{x}')\big|\big|_F^2.
\end{align}
In the following, we describe an algorithm for this task based on a bit-wise factorization of the partial traces $\rho_i(\vct{x})$.
Before doing so, we derive the required reformulations of the main text.
We start from Eq.~\eqref{eq:phix_def} to express the innermost qubit-wise overlaps using the notation $t_{im}\coloneqq \frac{\pi \,m\, x_i}{\delta(M+1)}$
\begin{align}
    \bra{b_i}H\mathrm{e}^{\mathrm{i}\left(t_{im}+x_i\right)Z_i}\ket{+} &= \frac{1}{2} \left(\left(\bra{0} + (-1)^{b_i}\bra{1}\right)\mathrm{e}^{\mathrm{i}\left(t_{im}+x_i\right) Z_i}\left(\ket{0} + \ket{1}\right)\right)\nonumber\\
    &=\frac{1}{2} \left(\mathrm{e}^{\mathrm{i}\left(t_{im}+x_i\right)} + (-1)^{b_i}\mathrm{e}^{-\mathrm{i}\left(t_{im}+x_i\right)}\right)\label{eq:A_im_exp_form}
\end{align}
via case-distinction on $b_i$ to arrive at the definition of $A_{im}(b_i)$ from the main text (Eq.~\eqref{eq:A_imdef}):
\begin{align}
    A_{im}(b_i) &=\begin{cases}
        \cos\!\big(t_{im}+x_i\big) &\text{ if }b_i=0\\
        \mathrm{i}\sin\!\big(t_{im}+x_i\big) &\text{ if }b_i=1.
    \end{cases}
\end{align}
We continue from Eq.~\eqref{eq: overlap}, which we restate for convenience:
\begin{align}\label{eq:b_phi}
\braket{\vct{b}}{\phi(\vct{x})}=\mathrm{e}^{\mathrm{i}\,\left(\vct{x}\cdot\vct{s}+(\vct{x}\cdot\vct{s})^2\right)}\tfrac{1}{M+1}\sum_{m=0}^Mc_{m}\prod_{i=1}^nA_{im}(b_i).
\end{align}
For the calculation of the value of the projected kernel, we require an explicit expression for $\rho_i(\vct{x})$, the partial trace over all subsystems except the individual qubit $i$.
The individual matrix elements of this operator are given as 
\begin{align}\label{eq:partial_trace_elements}
    \rho_i^{(b_i,b_i')}(\vct{x}) = \bra{b_i} \Tr_{\neq i} [\rho(\vct{x}) ] \ket{b_i'} = \sum_{\vct{a} \in \{0,1\}^{n-1}} \bra{\vct{{b}}} \rho(\vct{x}) \ket{\vct{{b}'}},
\end{align}
with $b_i, b_i' \in \{0,1\}$, where we write $\vct{b} = \left(\vct{a}_{1:i-1}, b_i, \vct{a}_{i:n-1} \right)$ and $\vct{b}' = \left(\vct{a}_{1:i-1}, b_i', \vct{a}_{i:n-1} \right)$ for the $n$-bit strings obtained by extending $\vct{a}$ by the bits $b_i$ and $b_i'$ on the $i$-th position.
Furthermore, we write $b_j$ and $b'_j$, $1\leq j \leq n$ for their $j$-th entries.

Evaluating Eq.~\eqref{eq:partial_trace_elements} classically would amount to the sum of $2^{n-1}$ terms.
Our goal in the following is instead to factorize the innermost product into independent factors to then use $\sum_{\vct{a}}\prod_{j\neq i} f_j(b_j) = \prod_{j\neq i} (f_j(0) + f_j(1))$. Using Eq.~\eqref{eq:b_phi}, the summands above can be written as 
\begin{align}
    \bra{\vct{{b}}} \rho(\vct{x}) \ket{\vct{{b}'}} &= \braket{\vct{{b}}}{\phi(\vct{x})}\braket{\phi(\vct{x})}{\vct{b}'} \nonumber\\
    &= \tfrac{1}{(M+1)^2}\mathrm{e}^{\mathrm{i}\,\left(\vct{x}\cdot\vct{s}+(\vct{x}\cdot\vct{s})^2\right)}\mathrm{e}^{-\mathrm{i}\left(\vct{x}\cdot\vct{s}'+(\vct{x}\cdot\vct{s}')^2\right)}\sum_{m,m'=0}^Mc_{m}c_{m'}^* \prod_{j=1}^n A_{jm}(b_j) A_{jm'}^*(b_j') \nonumber\\
    &=\tfrac{1}{(M+1)^2}\mathrm{e}^{\mathrm{i}\,\left(\vct{x}\cdot\vct{s}+(\vct{x}\cdot\vct{s})^2\right)}\mathrm{e}^{-\mathrm{i}\left(\vct{x}\cdot\vct{s}'+(\vct{x}\cdot\vct{s}')^2\right)}\sum_{m,m'=0}^Mc_{m}c_{m'}^*A_{im}(b_i)A_{im'}^*(b_{i}')\prod_{j\neq i}A_{jm}(b_j)A_{jm'}^*(b_j),
\end{align}
where we denote the corresponding spin variables as $\vct{s}=\vct{1}-2\vct{b}$ and $\vct{s}'=\vct{1}-2\vct{b}'$.
The third line follows since $b_j = b_j'$ for all $j \neq i$.
This expression does not yet factorize over the bits, due to the terms $(\vct{x}\cdot\vct{s})^2$ and $(\vct{x}\cdot\vct{s}')^2$. The situation changes when we set $s_i=s_{i}'$, because then the phases cancel. However, also when those are opposite, i.e.~$s_i=-s_{i}'$ we can simplify
\begin{align}
    \vct{x}\cdot\vct{s}+(\vct{x}\cdot\vct{s})^2-(\vct{x}\cdot\vct{s}')^2-\vct{x}\cdot\vct{s}' &= \sum_{j}x_js_j+\Big(\sum_{j}x_js_j\Big)^2-\sum_{j\neq i}x_js_j+x_is_i-\Big(\sum_{j\neq i}x_js_j-x_is_i\Big)^2\nonumber\\
    &= 2\,x_is_i+4\,x_is_i\Big(\sum_{j\neq i}x_js_j\Big),
\end{align}
which is linear in $s_j$ enabling factorization. 
With this we denote $\rho_i^{(b_i, b_i')}(\vct{x})$ entry-wise over all combinations of $b_i, b_i' \in \{0,1\}$. 
To do this, we also make use of the following simplification from Eq.~\eqref{eq:A_imdef} with $t_{jm}$ as defined above:
\begin{align}
    A_{jm}(0)A_{jm'}^*(0)+A_{jm}(1)A_{jm'}^*(1)&=\cos (t_{jm}+x_j)\cos (t_{jm'}+x_j) - \mathrm{i}^2\sin (t_{jm}+x_j)\sin (t_{jm'}+x_j)\nonumber\\
    &=\cos(t_{jm}+x_j-t_{jm'}-x_j)=\cos(t_{jm}-t_{jm'}).
\end{align}
Let $b_i = b_i'=0$, then we have
\begin{align}
    \rho_i^{(0,0)}(\vct{x}) &= \tfrac{1}{(M+1)^2} \sum_{\vct{a} \in \{0,1\}^{n-1}}\sum_{m,m'=0}^Mc_{m}c_{m'}^*A_{im}(0)A_{im'}^*(0)\prod_{j\neq i}A_{jm}(b_j)A_{jm'}^*(b_j)\nonumber\\
    &= \tfrac{1}{(M+1)^2} \sum_{m,m'=0}^Mc_{m}c_{m'}^*A_{im}(0)A_{im'}^*(0)\sum_{\vct{a} \in \{0,1\}^{n-1}}\prod_{j\neq i}A_{jm}(b_j)A_{jm'}^*(b_j)\nonumber\\
    &= \tfrac{1}{(M+1)^2} \sum_{m,m'=0}^Mc_{m}c_{m'}^*A_{im}(0)A_{im'}^*(0)\prod_{j\neq i} \left( A_{jm}(0)A_{jm'}^*(0)+A_{jm}(1)A_{jm'}^*(1)\right)\nonumber\\
    &= \tfrac{1}{(M+1)^2}\sum_{m,m'=0}^Mc_{m}c_{m'}^*A_{im}(0)A_{im'}^*(0)\prod_{j\neq i}\cos(t_{jm}-t_{jm'}),
\end{align}
where the third equality follows from the factorization.
For $b_i = 0, b_i'=1$, we have to include the phase:
\begin{align}
    \mathrm{e}^{\mathrm{i}\,\left(\vct{x}\cdot\vct{s}+(\vct{x}\cdot\vct{s})^2\right)}\mathrm{e}^{-\mathrm{i}\left(\vct{x}\cdot\vct{s}'+(\vct{x}\cdot\vct{s}')^2\right)} = \mathrm{e}^{\mathrm{i}2\,x_is_i}\mathrm{e}^{\mathrm{i}4\,x_is_i\left(\sum_{j\neq i}x_js_j\right)} = \mathrm{e}^{\mathrm{i}2\,x_i}
    \prod_{j\neq i} \mathrm{e}^{\mathrm{i}4x_ix_js_j},
\end{align}
where we also use $s_i = 1$ for $b_i=0$,
giving
\begin{align}
    \rho_i^{(0,1)}(\vct{x}) &= \tfrac{1}{(M+1)^2} \sum_{\vct{a} \in \{0,1\}^{n-1}}  \mathrm{e}^{\mathrm{i}2\,x_i}
    \left(\prod_{j\neq i} \mathrm{e}^{\mathrm{i}4x_ix_js_j}\right) \sum_{m,m'=0}^Mc_{m}c_{m'}^*A_{im}(0)A_{im'}^*(1)\prod_{j\neq i}A_{jm}(b_j)A_{jm'}^*(b_j)\nonumber\\
    &= \tfrac{1}{(M+1)^2} \sum_{\vct{a} \in \{0,1\}^{n-1}}  \mathrm{e}^{\mathrm{i}2\,x_i}
    \sum_{m,m'=0}^Mc_{m}c_{m'}^*A_{im}(0)A_{im'}^*(1)\prod_{j\neq i} \mathrm{e}^{\mathrm{i}4x_ix_js_j}A_{jm}(b_j)A_{jm'}^*(b_j)\nonumber\\
    &= \tfrac{1}{(M+1)^2} \mathrm{e}^{\mathrm{i}2\,x_i}
    \sum_{m,m'=0}^Mc_{m}c_{m'}^*A_{im}(0)A_{im'}^*(1)\sum_{\vct{a} \in \{0,1\}^{n-1}}\prod_{j\neq i} \mathrm{e}^{\mathrm{i}4x_ix_js_j}A_{jm}(b_j)A_{jm'}^*(b_j)\nonumber\\
    &= \tfrac{1}{(M+1)^2}\sum_{m,m'=0}^Mc_{m}c_{m'}^*\mathrm{e}^{\mathrm{i}\,2x_i}A_{im}(0)A_{im'}^*(1)\prod_{j\neq i}\Big(A_{jm}(0)A_{jm'}^*(0)\mathrm{e}^{\mathrm{i}\,4x_ix_j}+A_{jm}(1)A_{jm'}^*(1)\mathrm{e}^{-\mathrm{i}4x_ix_j}\Big)
\end{align}
The last two matrix elements follow by using that $\rho_i(\vct{x})$ is a Hermitian operator of unit trace:
\begin{align}
    \rho_i^{(1,1)}(\vct{x})&=1-\rho_i^{(0,0)}(\vct{x})\\
    \rho_i^{(1,0)}(\vct{x})&=\rho_i^{(0,1)}(\vct{x})^*.
\end{align}
These reduced states are now used in the computation of the projected kernel function Eq.~\eqref{eq: projected}, which mainly rests on evaluating 
\begin{align}
    \sum_{i=1}^n\big|\big|\rho_i(\vct{x})-\rho_i(\vct{x}')\big|\big|_F^2=\sum_{i=1}^n\Big(&\big|\rho_i^{(0,0)}(\vct{x})-\rho_i^{(0,0)}(\vct{x}')\big|^2+\big|\rho_i^{(1,1)}(\vct{x})-\rho_i^{(1,1)}(\vct{x}')\big|^2\nonumber\\
    +&\big|\rho_i^{(0,1)}(\vct{x})-\rho_i^{(0,1)}(\vct{x}')\big|^2+\big|\rho_i^{(1,0)}(\vct{x})-\rho_i^{(1,0)}(\vct{x}')\big|^2\Big)\nonumber\\
    =\sum_{i=1}^n\Big(&2\,\big(\rho_i^{(0,0)}(\vct{x})-\rho_i^{(0,0)}(\vct{x}')\big)^2+2\big|\rho_i^{(0,1)}(\vct{x})-\rho_i^{(0,1)}(\vct{x}')\big|^2\Big).\label{eq:proj_kernel_rewrite}
\end{align}

Each of the matrix elements described above is calculated as a double-sum over the modes, each containing a product over $n-1$ factors. 
Since each $A_{jm}(b)$ can be calculated in constant time (see Eq.~\eqref{eq:A_imdef}), the runtime of evaluating one matrix element of $\rho_i(\vct{x})$ is in $\mathcal{O}(M^2n)$. 
Each summand in Eq.~\eqref{eq:proj_kernel_rewrite} requires evaluating a constant number of matrix elements.
Evaluating the kernel function is a sum of $n$ such distances of partial traces, so with $M\leq n D$ we have $\mathcal{O}(n^4D^2)$. Therefore, this construction proves Proposition~\ref{prop: projected}.

Here, we assumed discrete features and neglected any rounding errors. We do not present a thorough analysis for continuous features, but are confident that the approach remains polynomial in $n$ and $D$. To derive the exact polynomial, in future work, a similar analysis to the one we did for the exact approach to the fidelity kernel function in Appendix~\ref{app: efficient cont} may be done for the projected kernel function.

We note that the matrix entries need to be computed only once and can be reused. In QKMs, the kernel function is not only evaluated once, but for all pairwise data points. Assuming $N_P$ data points, the cost therefore is $\mathcal{O}(N_Pn^4D^2+N_P^2n)$ instead of $\mathcal{O}(N_P^2n^4D^2)$ without that recycling.

\subsection{Sampling Modes}\label{app: sampling modes}
Here, we argue why sampling bit strings, as explained in the main text, may be more efficient than simply sampling modes $m_1,m_2,m_1',m_2'$ uniformly in Eq.~\eqref{eq: 2layersexact}. To view this through the lens of Corollary~\ref{cor:squared-modulus-convergence}, we require $\sigma^2$ and $B$, which are the variance and range of the terms we want to average, i.e., $c_{m_1}^*c_{m_2}^*c_{m_1'}'c_{m_2'}'\prod_{i=1}^n h(i,m_1,m_2,m_1',m_2')$.

Recall that $c_{m}$ are the Fourier coefficients of $L(\vct{x}\cdot\vct{s})$ and we know $|L(\vct{x}\!\cdot\!\vct{s})|=|\mathrm{e}^{\mathrm{i}\,(\vct{x}\cdot\vct{s})^2}|=1$.
Following the derivation in Appendix~\ref{app: FB LCU}, we express the argument via the set of discrete values it can take: $\vct{x}\cdot\vct{s} = \delta(M-2g)$, $0 \leq g \leq M$.
Thus, $|L(\delta(M-2g))|^2=L(\delta(M-2g))L^*(\delta(M-2g))=1$ holds for all $g$ and we expand
\begin{align}
    1&=\frac{1}{M+1}\sum_{g=0}^ML(\delta(M-2g))L^*(\delta(M-2g))\nonumber\\
    &=\frac{1}{(M+1)^2}\sum_{m,m'=0}^Mc_mc_{m'}^*\,\frac{1}{M+1}\mathrm{e}^{\mathrm{i} \pi\,\frac{M}{M+1}(m-m')}\underbrace{\sum_{g=0}^M\mathrm{e}^{-2\pi\mathrm{i}\,\frac{g}{M+1}(m-m')}}_{(M+1)\mathbbm{1}\{m=m'\}}\nonumber\\
    &=\frac{1}{(M+1)^2}\sum_{m,m'=0}^Mc_mc_{m'}^*\mathbbm{1}\{m=m'\}\nonumber\\
    &=\frac{1}{(M+1)^2}\sum_{m=0}^M|c_m|^2.
\end{align}
From this, we can first see that $|c_m|\in[0,M+1]$. 
The remaining factor $h(i,m_1,m_2,m_1',m_2')$ is an overlap of quantum states, with absolute value in $[0,1]$. So, assuming the worst case, we bound it by 1.
Thus, when referring to our random variable as $C=c_{m_1}^*c_{m_2}^*c_{m_1'}'c_{m_2'}'\prod_{i=1}^n h(i,m_1,m_2,m_1',m_2')$ as in Corollary~\ref{cor:squared-modulus-convergence}, we can bound the deviation from the expectation value $\left| C - \mathbb{E}[C]\right| \leq \left| C \right| + \mathbb{E}[\left|C\right|] \leq 2(M+1)^2(M'+1)^2 =: B$. 
For the variance, we again bound $\left| h(i,m_1,m_2,m_1',m_2')\right| \leq 1$ and focus on $c_{m_1}^*c_{m_2}^*c_{m_1'}'c_{m_2'}'$. For that, we take $\sum_{m=0}^M|c_m|^2=(M+1)^2$ from above and in combination with $\mathrm{Var}\left[C\right] = \mathbb{E}[|C|^2] - |\mathbb{E}[C]|^2 \leq\mathbb{E}[|C|^2]$, this yields
\begin{align}
    \sigma^2&\leq\frac{1}{(M+1)^2(M'+1)^2}\!\sum_{m_1,m_2=0}^M\sum_{m_1',m_2'=0}^{M'}|c_{m_1}^*c_{m_2}^*c_{m_1'}'c_{m_2'}'|^2\nonumber\\
    &=\frac{1}{(M+1)^2(M'+1)^2}\!\sum_{m_1=0}^M|c_{m_1}|^2\sum_{m_2=0}^M|c_{m_2}|^2\sum_{m_{1}'=0}^{M'}|c_{m_{1}'}'|^2\sum_{m_{2}'=0}^{M'}|c_{m_{2}'}'|^2=(M+1)^2(M'+1)^2.
\end{align}
Lastly, we use $M\leq n D$, $M'\leq n D$. Therefore, we arrive at $B=\mathcal{O}(n^4D^4)$ and $\sigma^2=\mathcal{O}(n^4D^4)$.
Substituting these variables into Corollary~\ref{cor:squared-modulus-convergence}, together with the $\mathcal{O}(n)$ operations per sample, we obtain $\mathcal{O}(n^5D^4\epsilon^{-2}\log(1/\eta))$ operations to compute the kernel value, which does not improve on the exact algorithm's $\mathcal{O}(n^5D^4)$. However, there may be situations where sampling the modes works well. This is not a proof of a minimal runtime, but a statement about the worst case.

\subsection{Details of Section~\ref{sec:classical_sampling}}\label{app: efficient sampling}
\subsubsection{Range and Variance}\label{app: range and variance}
In this section, we derive the sample complexity for the importance sampling algorithm in the main text.
This process estimates the kernel function value as $|\hat{o}_{(T)}|^2$ with 
\begin{align}
    \hat{o}_{(T)} = \frac{1}{T} \sum_{t=1}^T \frac{1}{p(\hat{\vct{b}}_t)}\langle \phi (\vct{x})|\hat{\vct{b}}_t \rangle \! \langle \hat{\vct{b}}_t| \phi (\vct{x}')\rangle,\label{eq:importance_estimator}
\end{align}
where each bit string $\hat{\vct{b}}_t$ is sampled from $p(\vct{b})=\frac{1}{2}\big(\big|\!\braket{\vct{b}}{\phi(\vct{x})}\!\big|^2 + \big|\!\braket{\vct{b}}{\phi(\vct{x}')}\!\big|^2 \big)$ (Eq.~\eqref{eq:importance-sampling-distribution}).
Thus, the random variable in the application of Corollary~\ref{cor:squared-modulus-convergence} is 
\begin{align}
    C = \frac{1}{p(\vct{b})}\braket{\phi(\vct{x})}{\vct{b}}\!\braket{\vct{b}}{\phi(\vct{x}')}\label{eq:importance_sample}
\end{align}
with $\vct{b} \sim p$. 
We have $\mathbb{E}[C] = \braket{\phi(\vct{x})}{\phi(\vct{x}')}$, so $\left|\mathbb{E}[C]\right|^2 = k$ and $\hat{o}_{(T)}$ is the empirical mean of $C$.
As noted in the main text, it follows from the AM-GM inequality that
\begin{align}
    p(\vct{b}) = \frac{1}{2}\big(\big|\!\braket{\vct{b}}{\phi(\vct{x})}\!\big|^2 + \big|\!\braket{\vct{b}}{\phi(\vct{x}')}\!\big|^2 \big) \geq \sqrt{\big|\!\braket{\vct{b}}{\phi(\vct{x})}\!\big|^2\big|\!\braket{\vct{b}}{\phi(\vct{x}')}\!\big|^2} = \left|\braket{\phi(\vct{x})}{\vct{b}}\!\braket{\vct{b}}{\phi(\vct{x}')}\right|,
\end{align}
and after rearranging
\begin{align}
    \left|\frac{1}{p(\vct{b})}\braket{\phi(\vct{x})}{\vct{b}}\!\braket{\vct{b}}{\phi(\vct{x}')} \right| = \frac{\left|\braket{\phi(\vct{x})}{\vct{b}}\!\braket{\vct{b}}{\phi(\vct{x}')}\right|}{p(\vct{b})} \leq 1.\label{eq:absCbound}
\end{align}
As preparation for applying Corollary~\ref{cor:squared-modulus-convergence}, we bound the deviations $\left| C - \mathbb{E}[C]\right| \leq |C| + |\mathbb{E}[C]| \leq |C| + \mathbb{E}[|C|] \leq 2$ using the triangle inequality with Eq.~\eqref{eq:absCbound} as the upper bound for our random variable.
With $\mathbb{E}[|C|^2]\leq 1$ and $\left|\mathbb{E}[C]\right|^2 = k$, the variance is $\mathrm{Var}\left[C\right] = \mathbb{E}[|C|^2] - |\mathbb{E}[C]|^2 \leq 1 - k$, where $k$ is the value of the kernel function, and we use the bound in Eq.~\eqref{eq:absCbound} for the first expectation value.
In total, we arrive at the same bounds for $B$ and $\sigma^2$ as in the single layer case (Appendix~\ref{app: one naive}), therefore
\begin{align}
    T\geq\bigg(\frac{16(1-k)k}{\epsilon^2}+\frac{2^{7/2}\sqrt{k+\epsilon}+48(1-k)}{3\epsilon}\bigg)\log\frac{4}{\eta}.\label{eq: shots sampling}
\end{align}

\subsubsection{Drawing Samples}\label{app:drawing_algorithm}

Having derived a quadratic (in the reciprocal error $1/\epsilon$) bound for the required number of samples, we now also show that the sampling process itself is efficient. 
For orientation, we summarize the overall process before presenting the steps in detail.
We first show that it is possible to sample bit strings $\vct{b}$ from the distribution $p(\vct{b})$ without having to precompute the whole (exponential-sized) histogram. 
For this, we reduce the sampling process to the task of drawing from the marginal distributions of subsets of $\vct{b}$'s bits. 
Since a reduced density operator exactly represents this marginal distribution, we reuse the results from Appendix~\ref{app: efficient proj} for this purpose.
Although possible in polynomial time in $n$ and $D$, evaluating the marginals is still an expensive operation.
For this reason, we provide two recurrence relations that enable us to decompose their calculation into overlapping subproblems which are solved by tabulation~\cite{Bellman1966}.
With this, we arrive at a time complexity of $\mathcal{O}(n^2D)$ for drawing one sample.

\paragraph*{Drawing individual bits:}
Computing $ p(\vct{b})=\frac{1}{2}(|\!\braket{\vct{b}}{\phi(\vct{x})}\!|^2 + |\!\braket{\vct{b}}{\phi(\vct{x}')}\!|^2)$ requires mainly two evaluations of $\braket{\vct{b}}{\phi(\vct{x})}=\mathrm{e}^{\mathrm{i}\,(\vct{x}\cdot\vct{s}+(\vct{x}\cdot\vct{s})^2)}\tfrac{1}{M+1}\sum_{m=0}^Mc_{m}\prod_{i=1}^nA_{im}(b_i)$, which, as outlined in Section~\ref{sec: projected}, can be done efficiently. However, precomputing it for all $\vct{b} \in \{0,1\}^n$ to parametrize a sampling algorithm is infeasible.
In the following, we explain how we can still sample efficiently from this distribution.
We start by sampling a single bit with a $50/50$ chance. If we get 0, we go with $\tilde p(\vct{b})=|\!\braket{\vct{b}}{\phi(\vct{x})}\!|^2$ and if we get 1 we continue with $\tilde p(\vct{b})=|\!\braket{\vct{b}}{\phi(\vct{x}')}\!|^2$. 
The sampling procedure is identical regardless of the outcome, so we assume w.l.o.g. that we sample from $\tilde p(\vct{b})=|\!\braket{\vct{b}}{\phi(\vct{x})}\!|^2$ in the remainder of this section.
By the chain rule for probabilities,
\begin{align}
    \tilde p(\vct{b}) = \tilde p(b_1)\, \tilde p(b_2|b_1) \dots \tilde p(b_n|b_{1},\dots, b_{n-1}).\label{eq chain}
\end{align}
Thus, to sample a bit string it suffices to sample each bit one after the other according to the conditional probability given by its already fixed predecessors $b_{1},\dots, b_{l-1}$:
\begin{align}
    \tilde p(b_l|b_1,\dots, b_{l-1})=\frac{\tilde p(b_1,\dots, b_{l-1}, b_l)}{\tilde p(b_1,\dots, b_{l-1})}.\label{eq:conditional_probl_b_l}
\end{align}
The partial trace of a density operator represents exactly the marginal distribution of a subsystem (see e.g.~Section~4.3 in~\cite{Wilde_2017}), which we require here:
\begin{align}
    \tilde{p}(b_1,\dots, b_l) &= \sum_{b_{l+1},\dots, b_n \in \{0,1\}} \tilde{p}(b_1,\dots, b_n)\nonumber\\
    &= \sum_{b_{l+1},\dots, b_n \in \{0,1\}} \left| \left(\bra{b_1,\dots, b_l} \otimes \bra{b_{l+1},\dots, b_n}\right) \ket{\phi(\vct{x})}\right|^2\nonumber\\
    &= \bra{b_1,\dots, b_l} \left( \sum_{b_{l+1},\dots, b_n \in \{0,1\}} \left(\id^{\otimes l} \otimes \bra{b_{l+1},\dots, b_n}\right) \ket{\phi(\vct{x})} \bra{\phi(\vct{x})}\left(\id^{\otimes l} \otimes \ket{b_{l+1},\dots, b_n}\right)\right)\ket{b_1,\dots, b_l}\nonumber\\
    &= \bra{b_1,\dots, b_l}\Tr_{i>l}[\rho(\vct{x})]\ket{b_1,\dots, b_l}.
\end{align}
For
$l=1$ and $b_1=0$, we have already derived this function as $\rho_1^{(0,0)}(\vct{x})$ in Appendix~\ref{app: efficient proj} (using $t_{jm}= \frac{\pi \,m\, x_j}{\delta(M+1)}$).
Following the same steps, but instead tracing out $n-l$ qubits and projecting the remaining $l$ qubits gives
\begin{align}
    \tilde p(b_1,\dots, b_l)=\tfrac{1}{(M+1)^2}\sum_{m,m'=0}^Mc_{m}c_{m'}^*\prod_{j\leq l}A_{jm}(b_j)A_{jm'}^*(b_j)\prod_{j>l}\cos(t_{jm}-t_{jm'}).
\end{align}

\paragraph*{Evaluating the marginal probability:}Unfortunately, with $M\leq nD$, evaluating this double sum takes $\mathcal{O}(n^3D^2)$ operations and thus exceeds the $\mathcal{O}(n^2D)$ we are aiming for. 
Therefore, we introduce one more concept to reduce it to $\mathcal{O}(nD)$ (for each of the $n$ bits). We will do this via further rewriting towards a recursive structure that allows us to evaluate these marginal probabilities recursively, while saving and reusing intermediate results. To get there, let's realize that $\cos(t_{jm}-t_{jm'})=\frac{1}{2}\sum_{r_j\in\{\pm 1\}}\mathrm{e}^{\mathrm{i}\,r_j t_{jm}}\mathrm{e}^{-\mathrm{i}r_j t_{jm'}}$, where we introduced a sign parameter $r_j$.
After inserting the definition $t_{jm}=\frac{\pi\,m\, x_j}{\delta\,(M+1)} = \frac{\pi\,m\,d_j}{M+1}$ we get
\begin{align}
    \prod_{j>l}\cos(t_{jm}-t_{jm'})&=\prod_{j>l}\tfrac{1}{2}\sum_{r_j\in\{\pm 1\}}\mathrm{e}^{\mathrm{i}\,\frac{\pi d_j r_j}{M+1} m}\mathrm{e}^{-\mathrm{i}\frac{\pi d_j r_j}{M+1} m'},
\end{align}
which, after expanding the product, is a sum over all combinations of the signs $(r_{l+1},\dots,r_n) \in \{\pm 1\}^{n-l}$:
\begin{align}    
    \prod_{j>l}\cos(t_{jm}-t_{jm'}) &= \sum_{(r_{l+1},\dots,r_n) \in \{\pm 1\}^{n-l}}  \frac{1}{2^{n-l}} \prod_{j>l} \mathrm{e}^{\mathrm{i}\,\frac{\pi d_j r_j}{M+1} m}\mathrm{e}^{-\mathrm{i}\frac{\pi d_j r_j}{M+1} m'}\nonumber\\
    &= \sum_{(r_{l+1},\dots,r_n) \in \{\pm 1\}^{n-l}} \frac{1}{2^{n-l}} \mathrm{e}^{\mathrm{i} \frac{\pi m}{M+1}\, \sum_{j>l} d_j r_j}\mathrm{e}^{-\mathrm{i} \frac{\pi m'}{M+1} \sum_{j>l} d_j r_j}.\label{eq:sign_combis}
\end{align}
We now introduce the shorthand $\nu \coloneqq \sum_{j>l} d_j r_j$. 
For $\nu$, we know that it can only take values in $\nu \in \{-M,\dots,M\}$. 
Thus, instead of summing over all sign combinations as in Eq.~\eqref{eq:sign_combis}, we express this sum as a sum over at most $2M+1$ distinct values of $\nu$.
However, since some tuples $(r_{l+1}, \dots, r_n)$ produce the same $\nu$, we must weight the summands by this multiplicity.
To this end, we introduce a weight $R_l(\nu) = 1/2^{n-l} \times \text{multiplicity}(\nu)$ (whose explicit formula we will discuss shortly):
\begin{align}    
    \prod_{j>l}\cos(t_{jm}-t_{jm'}) &= \sum_{\nu}R_l(\nu)\mathrm{e}^{\mathrm{i}\,\frac{\pi\nu}{M+1} m}\mathrm{e}^{-\mathrm{i}\frac{\pi\nu}{M+1} m'}.
\end{align}
With this, we can separate the $m$-dependent and the $m'$-dependent parts. Because they are complex conjugates of each other, we can simplify the expression via an absolute square
\begin{align}
    \tilde p(b_1,\dots, b_l)&=\sum_{\nu}R_l(\nu)\Big[\tfrac{1}{M+1}\sum_{m=0}^Mc_{m}\mathrm{e}^{\mathrm{i}\,\frac{\pi\nu}{M+1} m}\prod_{j\leq l}A_{jm}(b_j)\Big]\Big[\tfrac{1}{M+1}\sum_{m'=0}^Mc_{m'}^*\mathrm{e}^{-\mathrm{i}\frac{\pi\nu}{M+1} m'}\prod_{j\leq l}A_{jm'}^*(b_j)\Big]\nonumber\\
    &=\sum_{\nu}R_l(\nu)\Big|\tfrac{1}{M+1}\sum_{m=0}^Mc_{m}\mathrm{e}^{\mathrm{i}\,\frac{\pi\nu}{M+1} m}\prod_{j\leq l}A_{jm}(b_j)\Big|^2=\sum_{\nu}R_l(\nu)\big|T_l(\nu)\big|^2.\label{eq:R_T_def}
\end{align}

Since $R_l(\nu)$ includes the normalization factor, it can be viewed as the probability that the sum $\sum_{j>l}^nd_jr_j$ takes a certain value $\nu\in\{-M,\dots, M\}$ over all $r_j$ combinations.
Further, it is a vector of length $2M+1$ that can be computed beforehand for all $l$ recursively. We start with the trivial case of the empty sum, which can only have the value $0$.
Thus, $R_n(0) = 1$ and $R_n(\nu) = 0$ for all other $\nu$.
To obtain a recurrence relation for $R_{l-1}(\nu)$, we split up the sum $\sum_{j>{l-1}}^nd_jr_j = d_l r_l + \sum_{j>{l}}^nd_jr_j$.
Thus, for $l-1$, the sum can attain a specific value $\nu$ only if the sum at $l$ either had the value $\nu - d_l$ or $\nu + d_l$. Therefore,
\begin{align}
    R_{l-1}(\nu)=\frac{1}{2}[R_l(\nu-d_l)+R_l(\nu+d_l)].\label{eq: R recursion}
\end{align}
Using this formula, all $R_l(\nu)$ can be precomputed by computing and saving all values $R_l(\nu)$ for all $\nu$, before proceeding with $l-1$. 

$T_l(\nu)$ is also a vector of length $2M+1$, which we calculate using a bottom-up recurrence.
For $l=0$, the product in its definition in Eq.~\eqref{eq:R_T_def} is empty and $\nu \in \{-M,-M+2,\dots,M\}$ enables us to write it using Theorem~\ref{thm: FB LCU main text} as
\begin{align}
    T_0(\nu)=\frac{1}{M+1}\sum_{m=0}^Mc_{m}\mathrm{e}^{\mathrm{i}\,\frac{\pi\nu}{M+1} m}
    =\frac{1}{M+1}\sum_{m=0}^Mc_{m}\mathrm{e}^{\mathrm{i}\,\frac{\pi\delta\nu}{\delta(M+1)} m}
    = L(\delta \nu)
    = \mathrm{e}^{\mathrm{i}(\delta \nu)^2}.
\end{align}
For $T_{l}(\nu)$, we can separate the product and insert Eq.~\eqref{eq:A_im_exp_form} with $\left(\frac{\pi m}{\delta(M+1)}+1\right)x_j = \frac{\pi m d_j}{M+1} + x_j$ to treat the isolated factor
\begin{align}
    T_{l}(\nu) &= \tfrac{1}{M+1}\sum_{m=0}^Mc_{m}\mathrm{e}^{\mathrm{i}\,\frac{\pi\nu}{M+1} m}\prod_{j\leq l}A_{jm}(b_j)\nonumber\\
    &= \tfrac{1}{M+1}\sum_{m=0}^Mc_{m}\mathrm{e}^{\mathrm{i}\,\frac{\pi\nu}{M+1} m} A_{lm}(b_l)\prod_{j\leq {l-1}}A_{jm}(b_j)\nonumber\\
    &=  \tfrac{1}{M+1}\sum_{m=0}^Mc_{m}\mathrm{e}^{\mathrm{i}\,\frac{\pi\nu}{M+1} m} \frac{1}{2} \left[\mathrm{e}^{\mathrm{i}\left(\frac{\pi m d_l}{M+1} + x_l\right)} + (-1)^{b_l}\mathrm{e}^{-\mathrm{i}\left(\frac{\pi m d_l}{M+1} + x_l\right)}\right]\prod_{j\leq l-1}A_{jm}(b_j)\nonumber\\
    &= \frac{1}{2} \left[ \mathrm{e}^{\mathrm{i}x_l}\tfrac{1}{M+1}\sum_{m=0}^Mc_{m}\mathrm{e}^{\mathrm{i}\,\frac{\pi m (\nu + d_l)}{M+1}}\prod_{j\leq l-1}A_{jm}(b_j) + (-1)^{b_l} \mathrm{e}^{\mathrm{-i}x_l}\tfrac{1}{M+1}\sum_{m=0}^Mc_{m}\mathrm{e}^{\mathrm{i}\,\frac{\pi m (\nu - d_l)}{M+1}}\prod_{j\leq l-1}A_{jm}(b_j) \right]\nonumber\\
    &= \frac{1}{2} \left[ \mathrm{e}^{\mathrm{i}x_l} T_{l-1}(\nu + d_l) + (-1)^{b_l}  \mathrm{e}^{\mathrm{-i}x_l} T_{l-1}(\nu - d_l) \right].\label{eq: T recursion}
\end{align}
We see that $T_l(\nu)$ depends on all previously drawn bits $b_1,\dots, b_l$. In contrast to $R_l(\nu)$ (which does not have this dependence), we need to interleave these recursive steps with sampling the bits.
Note that, although we use the Fourier coefficients $c_m$ in the derivation, they are not needed for the recursive calculation.
In total, using both recurrence relations, we can compute the marginal probabilities in Eq.~\eqref{eq:R_T_def}.
From these, we can construct the conditional probabilities for each bit (Eq.~\eqref{eq:conditional_probl_b_l}), which allows us to draw bit strings $\vct{b}$ for the importance sampling process.
Finally, note that during the sampling process, $T_n(0)$ has been computed. 
This equals $\braket{\vct{b}}{\phi(\vct{x})}$ (see Eq.~\eqref{eq:b_phi}) up to a phase factor which can be calculated in linear time:
\begin{align}
    \mathrm{e}^{\mathrm{i}\,\left(\vct{x}\cdot\vct{s}+(\vct{x}\cdot\vct{s})^2\right)} T_n(0) = 
    \mathrm{e}^{\mathrm{i}\,\left(\vct{x}\cdot\vct{s}+(\vct{x}\cdot\vct{s})^2\right)}\tfrac{1}{M+1}\sum_{m=0}^Mc_{m}\prod_{i=1}^nA_{im}(b_i) = \braket{\vct{b}}{\phi(\vct{x})}.
\end{align}
We sketch the algorithm for sampling a bit string and (at the same time) computing the overlap in Algorithm~\ref{alg:sample_process}.
This algorithm can also be used to obtain $\braket{\vct{b}}{\phi(\vct{x}')}$ afterwards by executing it for the already drawn $\vct{b}$ and skipping the sampling steps.

\begin{figure}
\begin{algorithm}[H]
\DontPrintSemicolon
  \caption{Interleaved sampling process used in the importance sampling estimator in Eq.~\eqref{eq:importance_estimator}.}
  \label{alg:sample_process}
\KwIn{precomputed weight table $R_l$, input feature vector $\vct{x}$, grid fineness $\delta$}
\KwOut{sampled bit string $\vct{b}$, overlap $\braket{\vct{b}}{\phi(\vct{x})}$}
initialize $T_0(\nu) = \mathrm{e}^{\mathrm{i}(\delta \nu)^2}$ for all $\nu \in\{-M,\dots,M\}$\;
\For{$l\gets 1$ \KwTo $n$}{
    $P\gets\sum_\nu R_{l-1}(\nu) \left|T_{l-1}(\nu) \right|^2$\tcp*{$l-1$ bit marginal probability (denominator in Eq.~\eqref{eq:conditional_probl_b_l})}
    $N_0 \gets 0$\;
    \For(\tcp*[f]{$b_l=0$ marginal probability (numerator in Eq.~\eqref{eq:conditional_probl_b_l})}){$\nu \in \{-M,\dots,M\}$}{
        $T^{(0)}_l(\nu) \gets \frac{1}{2} \left[ \mathrm{e}^{\mathrm{i}x_l} T_{l-1}(\nu + d_l) + \mathrm{e}^{-\mathrm{i}x_l} T_{l-1}(\nu - d_l) \right]$\;
        $N_0 \gets N_0 + R_l(\nu)\left| T^{(0)}_l(\nu)\right|^2$\;
    }
    draw $b_l \gets 0$ with probability $N_0 / P$, else $b_l \gets 1$\;
    \For(\tcp*[f]{update stored $T_l(\nu)$ based on drawn $b_l$ for next iteration}){$\nu \in \{-M,\dots,M\}$}{
    $T_l(\nu) \gets \frac{1}{2} \left[ \mathrm{e}^{\mathrm{i}x_l} T_{l-1}(\nu + d_l) + (-1)^{b_l} \mathrm{e}^{-\mathrm{i}x_l} T_{l-1}(\nu - d_l) \right]$\;
}
}
\Return $\vct{b}$ and $\mathrm{e}^{\mathrm{i}\,\left(\vct{x}\cdot\vct{s}+(\vct{x}\cdot\vct{s})^2\right)} T_n(0)$\;
\end{algorithm}
\end{figure}

Let's revisit the cost of this sampling approach and highlight the expensive steps. First, with $M\leq nD$ for the grid extent $D$ the full table $R_l(\nu)$ for all $l$ and $\nu$ has $\mathcal{O}(n^2D)$ entries, each of which is computed in constant time using the cached values. 
Similarly, Algorithm~\ref{alg:sample_process} builds another table with $\mathcal{O}(n^2D)$ entries, where each is computed in constant time. 
Further, the phase calculation in its last step is done in $\mathcal{O}(n)$ time.
It has to be executed twice to construct both overlaps, from which the sample required for the estimator in Eq.~\eqref{eq:importance_estimator} is obtained in constant time.
Overall, we arrive at a time and space complexity of $\mathcal{O}(n^2D)$.

\subsubsection{Continuous Features}
Just like with the exact classical approach, we can use this method not only for discrete features but also for continuous features, once we round them. By doing so, we introduce errors, which we will analyze in this section.

In the sampling approach, only one $U_Z(\vct{x})$ is replaced using Theorem~\ref{thm: FB LCU main text} and therefore needs rounding $\vct{x}\rightarrow \tilde{\vct{x}}$. However, like in the exact approach, we only round the squared part, the linear one remains exact. So when looking at the error we make in the encoded states, we don't need the full
$\ket{\phi(\vct{x})}=U_Z(\vct{x})H^{\otimes n}U_Z(\vct{x})\ket{+}^{\otimes n}$, but only $\Delta^2 =\big\Vert\big(\mathrm{e}^{\mathrm{i}\,(\tilde{\vct{x}}\cdot\vct{Z})^2}-\mathrm{e}^{\mathrm{i}\,(\vct{x}\cdot\vct{Z})^2}\big)\ket{+}^{\otimes n}\big\Vert_{\ell_2}^2$, the other terms do not affect this norm. Here, $\ket{+}^{\otimes n}$ is the equal superposition of all basis states, which are the eigenstates of the $U_Z$ and therefore $\Delta^2 = \big\Vert2^{-n/2}\sum_{\vct{b}}\big(\mathrm{e}^{\mathrm{i}\,(\tilde{\vct{x}}\cdot\vct{s})^2}-\mathrm{e}^{\mathrm{i}\,(\vct{x}\cdot\vct{s})^2}\big)\ket{\vct b}\big\Vert_{\ell_2}^2=2^{-n}\sum_{\vct{s}}\big|\mathrm{e}^{\mathrm{i}\,(\tilde{\vct{x}}\cdot\vct{s})^2}-\mathrm{e}^{\mathrm{i}\,(\vct{x}\cdot\vct{s})^2}\big|^2$ using the definition of the Euclidean norm. Next, we use $|\mathrm{e}^{\mathrm{i}\,\alpha}-\mathrm{e}^{\mathrm{i}\,\beta}|\leq|\alpha-\beta|$ and define $\vartheta_i=\tilde x_i-x_i$ and $\kappa_i=\tilde x_i+ x_i$ for 
\begin{align}
    \Delta^2 &\leq 2^{-n}\sum_{\vct{s}}|(\tilde{\vct{x}}\cdot\vct{s})^2-(\vct{x}\cdot\vct{s})^2|^2=2^{-n}\sum_{\vct{s}}|(\vct{\vartheta}\cdot\vct{s})(\vct{\kappa}\cdot\vct{s})|^2=2^{-n}\sum_{\vct{s}}(\vct{\vartheta}\cdot\vct{s})^2(\vct{\kappa}\cdot\vct{s})^2\nonumber\\
    &= 2^{-n}\sum_{\vct{s}}\sum_i\vartheta_is_i\sum_j\vartheta_js_j\sum_k\kappa_ks_k\sum_l\kappa_ls_l=\sum_{i,j}\vartheta_i\vartheta_j\sum_{k,l}\kappa_k\kappa_l\;2^{-n}\sum_{\vct{s}}s_is_js_ks_l.
\end{align}
The rightmost factor $2^{-n}\sum_{\vct{s}}s_is_js_ks_l$ is the average of terms that are just as often $+1$ as $-1$ and therefore become 0. The only exceptions are $i=j\land k=l$, $i=k\land j=l$ and $i=l\land j=k$, in which case this term is $1$. 
For these cases we have 
\begin{align}
&\sum_{i}\vartheta_i\vartheta_i\sum_{k}\kappa_k\kappa_k = \| \vct{\vartheta} \|_{\ell_2}^2 \|\vct{\kappa}\|_{\ell_2}^2,&\text{(case 1)}\\
&\sum_{i}\vartheta_i\kappa_i\sum_{j}\vartheta_j\kappa_j = (\vct{\vartheta}\cdot\vct{\kappa})^2 \leq\| \vct{\vartheta} \|_{\ell_2}^2 \|\vct{\kappa}\|_{\ell_2}^2,&\text{(case 2 and 3)}
\end{align}
where we use the Cauchy-Schwarz inequality ($(\vct{\vartheta}\cdot\vct{\kappa})^2\leq\|\vct{\vartheta}\|_{\ell_2}^2\|\vct{\kappa}\|_{\ell_2}^2$).
Even though the cases are not mutually exclusive, we can use their sum as an upper bound to show 
\begin{align}
    \Delta^2 \leq 3\|\vct{\vartheta}\|_{\ell_2}^2\|\vct{\kappa}\|_{\ell_2}^2=3\|\tilde{\vct{x}}-\vct x\|_{\ell_2}^2\,\|\tilde{\vct{x}}+\vct x\|_{\ell_2}^2.
\end{align}
Using $|\tilde x_i-x_i|\leq \delta/2$ and $|\tilde x_i+ x_i|\leq 2x_{\max}$ ($|\tilde x_i|\leq x_{\max}$ will usually hold, but if not, $x_{\max}$ must be increased accordingly), we obtain the error bound $\Delta^2 \leq3n^2\delta^2x_{\max}^2$.
Hence, the error between the state $\ket*{\tilde\phi(\vct{ x})}$ when the two-qubit rotations in the rightmost $U_Z(\vct{x})$ are rounded and its exact counterpart obeys
\begin{align}
    \left\|\ket*{\tilde\phi(\vct{ x})}-\ket{\phi(\vct{x})}\right\|_{\ell_2}\leq\sqrt3n\delta x_{\max}. \label{eq:statewise_bound}
\end{align}

From the rounding error analysis for the deterministic algorithm in Appendix~\ref{app: efficient cont} we take $|\tilde k-k| \leq 2\,|\tilde A- A|$ where $A=\braket{\phi(\vct{x})}{\phi(\vct{x}')}$ and $\tilde A=\braket*{\tilde\phi(\vct{ x})}{\tilde\phi(\vct{ x}')}$ (Eq.~\eqref{eq:kk_bound}). We further bound this term by reducing it to Eq.~\eqref{eq:statewise_bound} via the triangle inequality and the Cauchy-Schwarz inequality
\begin{align}
    |\tilde k-k| &\leq 2\,\left|\braket*{\tilde\phi(\vct{ x})}{\tilde\phi(\vct{ x}')}-\braket{\phi(\vct{x})}{\phi(\vct{x}')}\right|=2\,\left|(\bra*{\tilde\phi(\vct{ x})}-\bra{\phi(\vct{x})})\ket*{\tilde\phi(\vct{ x}')}+\bra{\phi(\vct{ x})}(\ket*{\tilde\phi(\vct{ x}')}-\ket{\phi(\vct{x}')})\right|\nonumber\\
    &\leq 2\,\left\|\bra*{\tilde\phi(\vct{ x})}-\bra{\phi(\vct{x})}\right\|_{\ell_2}\;\Big\|\ket*{\tilde\phi(\vct{ x}')}\Big\|_{\ell_2}+2\left\|\bra{\phi(\vct{ x})}\right\|_{\ell_2}\;\left\|\ket*{\tilde\phi(\vct{ x}')}-\ket{\phi(\vct{x}')}\right\|_{\ell_2}\nonumber\\
    &\leq 4\sqrt3n\delta x_{\max}.
\end{align}

Notice that there are two types of errors now for the kernel function. One comes from rounding and one from sampling. Assuming we give both the same magnitude, we need to ensure that they individually stay below $\epsilon/2$ so they sum up to at most $\epsilon$. From the above, that gives us the condition $4\sqrt3n\delta x_{\max}=\epsilon/2\implies\delta=\frac{\epsilon}{8\sqrt{3}nx_{\max}}$. 
That means we can further bound the resulting grid extent $D\leq\delta^{-1}x_{\max} \in \mathcal{O}(nx_{\max}^2\epsilon^{-1})$. Combined with the cost per iteration $\mathcal{O}(n^2D)$ derived in the previous section, we arrive at a time-complexity for sampling with rounded features of $\mathcal{O}(n^3x_{\max}^2\epsilon^{-1})$.

The total runtime is this cost per iteration multiplied by the number of iterations. For the number of iterations, we only need to replace $\epsilon$ by $\epsilon/2$ in Eq.~\eqref{eq: shots sampling}, which is $T\geq\Big(\frac{64(1-k)k}{\epsilon^2}+\frac{2^{9/2}\sqrt{k+\epsilon/2}+96(1-k)}{3\epsilon}\Big)\log\frac{4}{\eta}$. In total, that gives a complexity of $\mathcal{O}\big(n^3x_{\max}^2\big(\frac{k(1-k)}{\epsilon^3}+\frac{1-k+\sqrt{k+\epsilon/2}}{\epsilon^2}\big)\log\frac{1}{\eta}\big)$ and proves Corollary~\ref{cor: sample cont}.

\section{Numerical Details}\label{app:numerics}

\subsection{Classical Runtime Benchmark}

Based on its popularity~\cite{bowles2024, Shaydulin_2022, Shastry_2023, Kyriienko_2022}, we use the implementation of the IQP embedding from the \textit{PennyLane} framework~\cite{bergholm2022} as the reference for obtaining statevector simulations of the kernel function.
Note that \textit{PennyLane}'s implementation differs slightly from the convention presented in Eq.~\eqref{eq:diagonal_operators} as well as from other implementations~\cite{javadiabhari2024} by a factor of two.
It implements:
\begin{align}
    U_Z(\vct{x}) = \mathrm{e}^{-\frac{\mathrm{i}}{2}\,\left(\sum_{i=1}^nx_iZ_i+\sum_{i<j = 1}^nx_ix_jZ_iZ_j\right)}
\end{align}
where we have discussed in Section~\ref{sec: further embeddings} how the adaptations can be considered.
In addition to the adaptation to the circuit convention, some of the steps performed in the classical sampling-based algorithm can be adapted to improve numerical stability with floating-point computations. 
These include replacing the multiplication of sampling probabilities with the logarithm of these probabilities or rescaling intermediate results in the recursive steps. 

Both the exact classical approach and the classical sampling algorithm were implemented in C++.
The most compute-intensive parts of both classical algorithms described in this work can be trivially parallelized.
In the exact algorithm, this is the evaluation of the quadruple sum, and in the sampling-based algorithm, the calculation of the individual samples is done in parallel.
We do this on the CPU
using \textit{OpenMP}~\cite{Dagum_1998} with $20$ threads, but we want to emphasize that the structure of these algorithms also enables parallelization on GPUs.
The timing experiments (Figure~\ref{fig: 1}~(B)) were executed using 20 threads for both implementations, and the ground truth for error evaluations (Figure~\ref{fig:shots_required}) is evaluated using \textit{PennyLane}'s statevector simulation.

\begin{figure}
    \centering
    \includegraphics[width=0.7\linewidth]{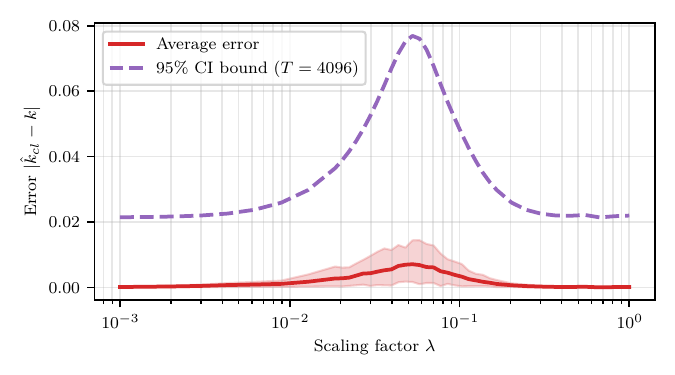}
    \caption{Average error between the classical sampling algorithm and exact statevector simulation for the kernel function evaluation using $4096$ samples each.
    We use a scaling factor $\lambda$ and rescale $\vct{x} \to \lambda\vct{x}$ to counteract the decay of kernel values.
    The average is calculated over the kernel function values $k=k(\vct{x}', \vct{x})$ of $100$ pairs of vectors $\vct{x}, \vct{x}'$ of dimension $n=20$ containing integer features from $[0,9]$.
    Even with the rescaling of input features, the error stays well below the predicted bounds.}
    \label{fig:lambda_error}
\end{figure}

In addition to the error evaluation performed in the main text, we also evaluate the effect of the kernel function value on the error in this section.
This experiment is motivated by the variance dependence in Bernstein's inequality.
Furthermore, introducing a hyperparameter $\lambda$ and rescaling $\vct{x} \to \lambda \vct{x}$ was shown to counteract the decay of kernel function values near zero for large $n$~\cite{Shaydulin_2022}.
Decreasing $\lambda$ increases the average $k$ and the bandwidth, the characteristic distance between encoded feature vectors over which $k$ decays. 
The effect of this bandwidth parameter on the classical sampling algorithm is evaluated in Figure~\ref{fig:lambda_error}.
In a critical region, the rescaling of the input vectors causes the kernel function values to concentrate around $k=0.5$. 
Although this effect is desired (it counteracts exponential concentration of kernel function values), it also causes an increase in variance and, as a result, an increase in error for our importance sampling algorithm.
However, the plot also shows that the error in this region is well below the derived bounds and that the classical evaluation of the kernel function is robust under rescaling.

For a small number of samples $T$, we also account for the following: While $\hat{o}_{(T)}$ is an unbiased estimator of the overlap, the estimate of the kernel function $|\hat{o}_{(T)}|^2$ is biased. This was already accounted for in the error bound presented in Appendix~\ref{app: range and variance}, along whose lines we write $\mathbb{E}[|\hat{o}_{(T)}|^2]=|\mathbb{E}[\hat{o}_{(T)}]|^2+\mathrm{Var}\left[\hat{o}_{(T)}\right]=k+\mathrm{Var}\left[C\right]/T$. Therefore, we subtract the observed variance of the mean $\sum_t|\hat{C}_{t}-\hat{o}_{(T)}|^2/(T(T-1))$ with $\hat{C}_{t}$ being a realization of Eq.~\eqref{eq:importance_sample}. This term accounts for this bias, which diminishes with $T$ because the samples are independent.

\subsection{Quantum Circuit Runs}

The execution times for the kernel evaluation on the quantum computer were obtained by directly executing Eq.~\eqref{eq: 2layersgeneral} on \textit{IBM Quantum}~\cite{IBMQuantum_2026} computers.
That means we run the IQP embedding circuit for some random $\vct{x}'$ and append the adjoint embedding for $\vct{x}$ before measuring. 
In practice, the frequency of the all-zero output is then used to obtain an estimate of Eq.~\eqref{eq: 2layersgeneral}.
We obtain $1024$ shots for this process for each $n$.
From this data, we extrapolate the total runtime from the QPU-only time of these runs and the required number of shots according to Bernstein's inequality.
To query the QPU-only execution time, we use the time reported by \textit{IBM Quantum} (\texttt{circuits\_execution\_time\_ns}).
For all time measurements, we used the \texttt{ibm\_fez} device.

\begin{figure}
    \centering
    \includegraphics[width=0.7\linewidth]{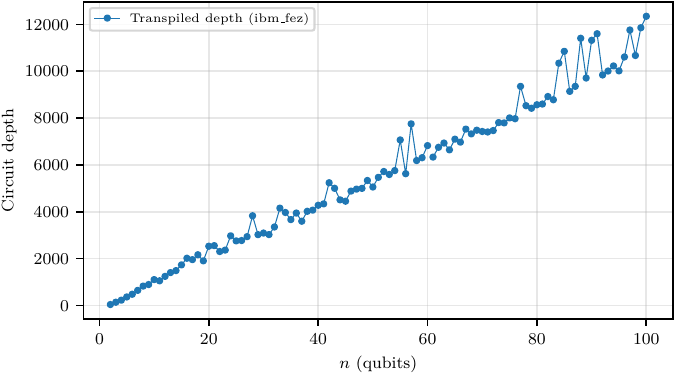}
    \caption{Linear growth of the circuit depth with the number of qubits $n$ for the IQP embedding circuits used to evaluate the runtimes in Figure~\ref{fig: 1}~(B).}
    \label{fig:circuit_depths}
\end{figure}

By rearranging the two-qubit interactions in the IQP embedding circuit, a linear-depth quantum algorithm can be obtained.
The measured execution time for this circuit in Figure~\ref{fig: 1}~(B) includes the constant overhead required for circuit execution on the device, such as qubit initialization time and per-shot delays~\cite{Qiskit_2026_initialization}.
For the small $n$ we were able to execute the quantum kernel evaluation for, this linear circuit depth is overshadowed by constant initialization overheads in the measured execution times.
Thus, as a check for consistency, we plot the circuit depths in Figure~\ref{fig:circuit_depths}.
We note, however, that although the circuit depth is linear, it still contains $\mathcal{O}(n^2)$ elementary gates. 
Thus, the overall algorithm that prepares the circuit and executes it on the device remains quadratic.

\subsection{Datasets}

We compare the error when evaluating the kernel function of our classical sampling algorithm to the error of the kernel evaluation via a shot-based classical simulation.
Because of the high dimensionality of existing benchmark sets, they are usually preprocessed using classical methods, and we aim to employ the same methods in our studies.
For all feature selection and reduction tasks, we use \textit{scikit-learn}~\cite{Scikit_2011}, and we set $\delta=0.02$ as the rounding precision for non-integer features in our sampling algorithm.
To obtain the error values in Table~\ref{tab:comparison}, we compare the estimated kernel value of both methods to the exact kernel value obtained via statevector simulation. 
While this evaluation could be done efficiently over all pairs of samples using our classical sampler, obtaining the ground truth using simulation (for instances up to $n=28$) is the limiting factor.
For this reason, the table reports the average error over $200$ pairs chosen randomly from the dataset. 
The kernel function results are compared using the same number of shots in the classical sampling algorithm and the simulator.
Furthermore, we set the shot number $T$ and the number of features $n$ to those that were used in the referenced works. 
For cases where we were not able to find the exact number of shots used from the references, or where the kernel values were obtained by exact statevector simulation, we fall back to $1024$ shots for our tests.
In the following, the datasets and the preprocessing that is performed are listed.

\begin{itemize}
\item\emph{MNIST}: The MNIST dataset~\cite{Lecun_1998} contains images of handwritten digits and is one of the most widely known collections of machine learning training samples. Following~\cite{bowles2024}, we focus on images of $3$'s and $5$'s.
After standardization, the samples are projected onto their largest $n=20$ principal components. 

\item\emph{Fashion MNIST}: The dataset contains a collection of  $28 \times 28$ greyscale images of items of clothing~\cite{Xiao_2017}.
The dataset is used in related work as a benchmark for binary classification of the classes ``dresses'' vs. ``shirts''~\cite{Shaydulin_2022, Huang2021}.
Following~\cite{Shaydulin_2022}, we standardize the data and scale it down to $n=28$ using PCA.

\item\emph{Kuzushiji MNIST}: A dataset containing cursive Japanese writing designed as a drop-in replacement for the MNIST handwriting dataset~\cite{Clanuwat_2018}. 
It contains $28 \times 28$ pixel greyscale images, and we compare standardized samples from the classes $1$ and $4$.
Their dimension is reduced to $n=22$ using PCA.

\item\emph{Supernova classification (PLAsTiCC)}: This dataset contains astronomical time series data for classification tasks~\cite{Plasticc_2018}.
It was used in related work to benchmark binary classification between types of supernovae~\cite{Shaydulin_2022, Peters_2021}.
Similar to them, we focus on the most prominent classes used (classes $42$ and $90$ in the dataset).
In our experiments, we reuse the already preprocessed dataset provided in~\cite{Shaydulin_2022} and apply PCA to reduce the sample dimension to $n=22$.

\item\emph{Hidden manifold, Two curves, Linearly Separable}: These datasets are part of a benchmark library proposed in~\cite{bowles2024}. 
They contain synthetic data inspired by theoretical studies on machine learning model performance. 
To generate these datasets, we use the provided implementations from~\cite{bowles2024} for $n=20$ qubits.

\item\emph{Checkerboard, Two moons}:
Both datasets are two-dimensional, with one containing alternating classes arranged in a checkerboard pattern~\cite{Hubregtsen_2022} and the other containing two classes arranged as interleaving half-circles~\cite{Shastry_2023}.
The checkerboard dataset was generated using the existing implementation from~\cite{Hubregtsen_2022} and the moons were generated using the built-in functionality in \textit{scikit-learn}~\cite{Scikit_2011}.

\item\emph{Credit card fraud detection}:
This dataset contains labeled credit card transactions that were pre-transformed to contain $28$ features~\cite{ULBcredit_2018}. 
Following the anomaly detection study in~\cite{Germain_2026}, we use the non-fraud samples, standardize them, and apply PCA to reduce their dimension to $n=20$.
\end{itemize}

\end{document}